\documentclass{amsart}

\makeatletter

\newcommand{\affiliation}[1]{\gdef\@affiliation{#1}}
\newcommand{\@affiliation}{}

\newlength{\authoraffilsep}
\def\@setauthors{%
  \begingroup
  \def\thanks{\protect\thanks@warning}%
  \trivlist
  \centering
  \@topsep30\p@\relax
  \advance\@topsep by -\baselineskip
  \item\relax
  \author@andify\authors

  {\normalfont\fontfamily{ptm}\selectfont
   \small\bfseries\itshape
   \authors\par}

  \vspace{\authoraffilsep}

  {\normalfont\fontfamily{ptm}\selectfont
   \footnotesize\bfseries\itshape
   \@affiliation\par}

  \endtrivlist
  \endgroup
}

\makeatother

\title[Riemann--Hilbert Analysis of the 2mch system on the Half-Line]
{Riemann--Hilbert Analysis of the two-component Modified Camassa--Holm System on the Half-Line}

\author[Ge, and Zhang]{%
  Jingjing Ge\textsuperscript{a},
  Yi Zhang\textsuperscript{*a}
\footnote{%
\begin{tabular}[t]{@{}l@{}l@{}}
    * & Corresponding author\\
      & E-mail address: zy2836@163.com (Yi Zhang)
  \end{tabular}%
}
}

\affiliation{%
  \textsuperscript{a}School of Mathematical Sciences,
  Zhejiang Normal University, Jinhua 321004, China
}

\date{}

\email{gejingjing98@163.com}
\email{zy2836@163.com (Yi Zhang)}

\subjclass[2000]{}

\usepackage{booktabs}
\usepackage{amsthm}

\usepackage{amsmath}
\usepackage{relsize}
\usepackage{bigints}
\usepackage{graphicx}
\usepackage{url}
\usepackage{color}
\usepackage{rotating}

\countdef\x=23
\countdef\y=24
\countdef\z=25
\countdef\t=26

\def\tbox(#1,#2)#3{
\x=#1 \y=#2
\multiply\x by 12
\multiply\y by 12
\z=\x \t=\y
\advance\z by 12
\advance\t by 12
\psline(\x,\y)(\x,\t)(\z,\t)(\z,\y)(\x,\y)
\advance\x by 6
\advance\y by 6
\rput(\x,\y){{\bf #3}}}

  \usepackage{paralist}
  \usepackage{graphics} 
  \usepackage{epsfig} 
\usepackage{graphicx}
\usepackage{epstopdf}
\usepackage{subfigure}
\usepackage{array}

\usepackage{float}
\usepackage{caption}
\usepackage{CJK}

\usepackage{amssymb}
\usepackage{graphicx}
\usepackage{epstopdf}
\usepackage{amscd}
\usepackage{appendix}
\usepackage{graphics}
\usepackage{tikz}
\usepackage{pgfplots}
\pgfplotsset{
  compat=newest,
  colormap={bluesurf}{color(0cm)=(blue!10); color(1cm)=(blue!80!black)},
  colormap={yellowsurf}{color(0cm)=(yellow!15); color(1cm)=(orange!90!black)}
}
\usepackage{mathdots}
\def\proof{\par{\it Proof}. \ignorespaces}
\def\endproof{{\ \vbox{\hrule\hbox{%
     \vrule height1.3ex\hskip0.8ex\vrule}\hrule }}\par}

\theoremstyle{definition}

\theoremstyle{remark}

\numberwithin{equation}{section}

\let\trueint=\int
\let\truesum=\sum
\def\int{\mathop{\textstyle\trueint}\limits}
\def\sum{\mathop{\textstyle\truesum}\limits}
\let\<=\langle
\let\>=\rangle

\def\RR{{\mathcal R}}

\def\t{\mathbf{t}}
\def\0{\mathbf{0}}

\pgfplotsset{
  colormap={bluesurf}{
    rgb255=(225,240,255);
    rgb255=(105,165,240);
    rgb255=(25,75,185)     
  },
  colormap={goldsurf}{
    rgb255=(255,250,235);
    rgb255=(255,205,110);
    rgb255=(235,120,20)    
  }
}

\usetikzlibrary{arrows,decorations.markings}
\usepackage{amsmath,amssymb}

\usepackage{amsmath, amsthm, amssymb, amsbsy,amsfonts,amscd}
\usepackage[mathscr]{eucal}
\usepackage{epsfig}
\usepackage{young}
\newtheorem{theorem}{Theorem}[section]

\newtheorem{definition}[theorem]{Definition}
\newtheorem{proposition}[theorem]{Proposition}

\newtheorem{remark}[theorem]{Remark}

\usepackage{amsfonts}
\usepackage{amssymb}
\usepackage{amsmath}

\newcommand{\ii}{\mathrm{i}}
\newcommand{\ee}{\mathrm{e}}
\newcommand{\dd}{\,\mathrm{d}}
\newcommand{\sighat}{\widehat{\sigma}}
\newcommand{\DD}{\mathcal{D}}
\newcommand{\cC}{\mathcal{C}}

\DeclareMathOperator{\CC}{\mathcal C}

\DeclareMathOperator{\diag}{diag}
\DeclareMathOperator{\im}{im}
\DeclareMathOperator{\re}{Re}
\DeclareMathOperator{\Res}{Res}

\newcommand{\thmrefer}[1]{\renewcommand\thetheorem
  {\protect\ref{#1}}\addtocounter{theorem}{-1}}

\begin{document}
\begin{abstract}
The initial-boundary value problem for the integrable two-component modified Camassa--Holm system on the half-line with nonzero constant background conditions is investigated. Unlike the Cauchy problem on the whole line, boundary traces on the half-line cannot all be prescribed independently, and the asymmetry of the two-component Lax pair prevents a purely spectral-dependent diagonalization near infinity. To address these difficulties, we employ the Fokas unified transform method and formulate the inverse problem as a matrix Riemann--Hilbert factorization problem. By introducing a uniformizing spectral parameter, an intermediate determinant-one diagonal gauge transformation near infinity, and a regrouped Lax formulation without the spatial-temporal gauge near zero, we analyze the analyticity, symmetry, and singularity structures of the Jost eigenfunctions and scattering coefficients. Compatibility between the initial and boundary data is characterized in spectral terms by global relations derived at the two singular points of the Lax pair. Using a reciprocal space-time coordinate generated by the conserved geometric-mean momentum density, we construct the parameterized master Riemann--Hilbert problem. Under joint momentum positivity, internal compatibility, and solvability assumptions, we establish a parametric representation and unique characterization of the solution via the dressing method in reciprocal variables, while showing how admissible boundary data modify the soliton content through coupled discrete-spectrum zeros. These results extend the Riemann--Hilbert framework from scalar to coupled Camassa--Holm-type systems on the half-line.
\end{abstract}
\maketitle
\ \ \ \ \ \ \noindent{ Keywords:} {Two-component modified Camassa--Holm system; Initial-boundary value problem; Riemann--Hilbert problem; Fokas method; Global relation.}

\tableofcontents

\section{Introduction}

Dispersive evolution equations featuring nonlinear terms emerge canonically as effective asymptotic models in physical regimes where wave dispersion offsets nonlinear steepening, with prominent manifestations in fluid dynamics, nonlinear optics, plasma physics, and ultracold quantum gases such as Bose--Einstein condensates. A prototypical integrable model of this class is the Camassa-Holm (CH) equation~\cite{CH1993}
\begin{equation}\label{eq:1.1}
u_t - u_{xxt} + 3uu_x - 2u_x u_{xx} - u u_{xxx} = 0,
\end{equation}
which, in terms of the momentum $m := u - u_{xx}$ takes the equivalent nonlocal conservation form
\begin{equation}\label{eq:1.2}
m_t + (um)_x + u_x m = 0.
\end{equation}
Since its introduction, the CH equation has attracted sustained interest for its rich geometric and analytical structure: it arises as a model for the unidirectional propagation of shallow-water waves over a flat bottom, is bi-Hamiltonian and admits a Lax pair, possesses peakon solutions, and its Cauchy problem is locally well posed, with solutions global for some initial data and breaking in finite time for others \cite{CE1998}. Regarding half-line initial-boundary value (IBV) settings, a Riemann--Hilbert (RH) factorization scheme for the CH model was formulated in \cite{BS2008}, while \cite{BS2009} subsequently determined the large-time asymptotics of the resulting solutions.

Inspired by the rich mathematical properties of the CH model, substantial effort has been devoted to discovering and analyzing integrable generalizations of CH type with higher-degree nonlinearities. Applying the perturbative symmetry method, Novikov \cite{Novikov2009} carried out a classification of integrable models governed by $(1 - \partial_x^2)u_t = F(u, u_x, u_{xx}, u_{xxx}, \dots)$, in which $F$ denotes a differential polynomial in $u$ and its $x$-derivatives that is homogeneous of degree two or three. Within this class of models, a prominent representative featuring cubic-order nonlinearity is the modified Camassa--Holm (mCH) equation
\begin{equation}\label{eq:1.3}
m_t + \bigl((u^2 - u_x^2)m\bigr)_x = 0,
\end{equation}
which was independently proposed by Fokas~\cite{Fokas1995} as well as by Olver and Rosenau, and subsequently re-derived together with an associated $2\times 2$ matrix Lax pair by Qiao~\cite{Qiao2006}. From a physical standpoint,~\eqref{eq:1.3} was recently obtained from the Euler equations by Chen, Hu, and Liu~\cite{CHL2022} as an asymptotic model for moderate-amplitude, unidirectional shallow-water waves. In a complementary scaling regime, a short-wavelength asymptotic reduction maps the mCH equation to the short pulse equation \cite{SW2004} to characterize high-intensity, ultrashort infrared pulses in silica optical media. Alongside these physical derivations, both analytical and integrable aspects of~\eqref{eq:1.3} have witnessed substantial advances. Key developments include local well-posedness and wave-breaking conditions~\cite{GLOQ2013,CLQZ2015}, global weak solutions constructed in Lagrangian coordinates~\cite{GL2018}, the orbital stability of peakons~\cite{QLL2013}, the Hamilton structure and Liouville integrability governing multipeakon dynamics~\cite{CS2016,CS2017,CS2018,AK2018}, as well as B\"acklund transformations admitting nonlinear superposition principles~\cite{WLM2020}.

Whenever physical phenomena involve wave--current coupling or two mutually interacting wave modes, scalar evolution equations prove inadequate, motivating the development of integrable two-component counterparts of CH-type equations. A prominent representative in the quadratic regime is the two-component Camassa--Holm system (2CH)~\cite{CLZ2006,CI2008}, characterized by a quadratic coupling between the fluid velocity and a scalar density field. By way of analogy, adapting cubic CH-type models to multi-component frameworks led Song, Qu, and Qiao~\cite{SQQ2011} to formulate an integrable two-component modified Camassa--Holm (2mCH) system:
\begin{equation}\label{eq:1.4}
\begin{aligned}
&m_t + \bigl((u - u_x)(v + v_x)m\bigr)_x = 0,\\
&n_t + \bigl((u - u_x)(v + v_x)n\bigr)_x = 0,
\end{aligned}
\end{equation}
where $m := u - u_{xx}$ and $n := v - v_{xx}$. The system reduces to the scalar mCH equation \eqref{eq:1.3} upon setting $v = u$, i.e. $n = m$. From an integrable-systems perspective, the 2mCH system~\eqref{eq:1.4} admits a $2 \times 2$ Lax pair and is linked to the Wadati--Konno--Ichikawa integrable hierarchy via a tri-Hamiltonian duality~\cite{TL2012}.

When implementing the inverse scattering transform (IST) for CH-type models on a zero background, a primary difficulty arises from the absence of a continuous spectrum in the underlying spatial spectral problem, whose spectrum is purely discrete and corresponds to peakons. By contrast, shifting to a nonvanishing constant background produces a continuous spectrum on the real axis of the spectral plane, enabling an RH treatment~\cite{Zhou1989,DZ1993,TO2015} of the inverse problem---a strategy exemplified by the Degasperis--Procesi equation~\cite{BS2013}. For the scalar mCH model~\eqref{eq:1.3} subject to such nonvanishing asymptotics, recent developments include establishing an RH formulation for the whole-line Cauchy problem~\cite{BKS2020}, obtaining large-time asymptotic expansions via the nonlinear steepest descent of Deift and Zhou~\cite{BKS2022}, and addressing Cauchy problems with step-like initial profiles~\cite{KST2023}. By jointly analyzing both linear equations in the underlying Lax pair, the unified transform approach of Fokas~\cite{Fokas2002,Fokas2008} generalizes the classical IST methodology to half-line IBV settings. This methodology has been effectively applied to the CH equation~\cite{BS2008,BS2009}, the Ostrovsky--Vakhnenko equation~\cite{BS2015}, most recently, the scalar mCH equation on the half-line~\cite{KS2026}. The half-line IBV problem for the coupled 2mCH system~\eqref{eq:1.4} on a nonvanishing background remains unaddressed, and its asymmetric two-component coupling introduces significant analytical subtleties absent from the scalar case.

To formulate the nonzero-background IBV problem for~\eqref{eq:1.4} with $(u,v) \to (1,1)$ as $x \to +\infty$, we follow~\cite{BKS2020,KS2026} and introduce the shifted wave fields $(\tilde{u}, \tilde{v})$ via
\begin{equation}\label{eq:1.5}
u(x,t) = \tilde{u}(x-t,t) + 1, \qquad v(x,t) = \tilde{v}(x-t,t) + 1,
\end{equation}
in terms of which the 2mCH system~\eqref{eq:1.4} becomes
\begin{subequations}\label{eq:1.6}
\begin{align}
&\tilde{m}_t + (\tilde{\omega}\tilde{m})_x = 0, \qquad \tilde{n}_t + (\tilde{\omega}\tilde{n})_x = 0, \label{eq:1.6a}\\
&\tilde{m} = \tilde{u} - \tilde{u}_{xx} + 1, \qquad \tilde{n} = \tilde{v} - \tilde{v}_{xx} + 1, \label{eq:1.6b}\\
&\tilde{\omega} = (\tilde{u} - \tilde{u}_x + 1)(\tilde{v} + \tilde{v}_x + 1) - 1. \label{eq:1.6c}
\end{align}
\end{subequations}
We consider the IBV problem for~\eqref{eq:1.6} on the half-line $x \ge 0$, $0 \le t \le T < \infty$, with the boundary conditions
\begin{subequations}\label{eq:1.7}
\begin{align}
\tilde{u}(0,t) &= v_0(t), & \tilde{u}_x(0,t) &= v_1(t), & \tilde{u}_{xx}(0,t) &= v_2(t), \label{eq:1.7a}\\
\tilde{v}(0,t) &= w_0(t), & \tilde{v}_x(0,t) &= w_1(t), & \tilde{v}_{xx}(0,t) &= w_2(t), \qquad 0 \le t \le T < \infty, \label{eq:1.7b}
\end{align}
\end{subequations}
and the initial conditions
\begin{subequations}\label{eq:1.8}
\begin{align}
\tilde{u}(x,0) &= \tilde{u}_0(x),\ \ \ \ \ \ \tilde{v}(x,0) = \tilde{v}_0(x),\ \ \ \ \ x \ge 0, \label{eq:1.8a}\\
\tilde{m}(x,0) &= \tilde{m}_0(x),\ \ \ \ \ \ \tilde{n}(x,0) = \tilde{n}_0(x),\ \ \ \ \ x \ge 0, \label{eq:1.8b}
\end{align}
\end{subequations}
where $\tilde{u}_0(x), \tilde{v}_0(x) \to 0$ rapidly as $x \to \infty$, and $\tilde{m}_0(x) := \tilde{u}_0(x) - \tilde{u}_{0xx}(x) + 1$, $\tilde{n}_0(x) := \tilde{v}_0(x) - \tilde{v}_{0xx}(x) + 1$. We additionally assume that:
\begin{enumerate}
\item $\tilde{m}_0(x) > 0$ and $\tilde{n}_0(x) > 0$ for all $x \ge 0$;
\item $v_0(t) - v_2(t) + 1 > 0$ and $w_0(t) - w_2(t) + 1 > 0$ (so that $\tilde{m}(0,t) > 0$ and $\tilde{n}(0,t) > 0$) for all $t \ge 0$; \item $\tilde{u}_0(0) = v_0(0)$ and $\tilde{v}_0(0) = w_0(0)$.
\end{enumerate}

This work develops a rigorous inverse scattering theory and a matrix RH characterization for the IBVP of the 2mCH system on a nonzero background. The motivation is twofold. First, a nonzero constant background at infinity is essential: on a vanishing background the Lax operator has purely discrete spectrum, so no RH jump problem on continuous contours can be formulated. Second, in the shifted frame the boundary line $x = 0$ represents a wave maker moving at unit speed $x = t$ into a quiescent medium, and the wave packets it generates call for a dedicated half-line spectral framework. As for the scalar CH and mCH equations~\cite{CE1998,KST2023}, joint positivity of the initial and boundary momenta preserves $\tilde{m}(x, t) > 0$ and $\tilde{n}(x, t) > 0$ throughout the existence domain, which guarantees the analyticity of the Jost solutions. Under the moving-frame transformation \eqref{eq:1.5}, the boundary $x = 0$ for $(\tilde{u}, \tilde{v})$ becomes the characteristic line $x = t$ in the original variables $(u, v)$, along which the data take the form
\[
u(t,t) = v_0(t)+1, \quad u_x(t,t) = v_1(t), \quad u_{xx}(t,t) = v_2(t),
\]
\[
v(t,t) = w_0(t)+1, \quad v_x(t,t) = w_1(t), \quad v_{xx}(t,t) = w_2(t),
\]
while the initial condition \eqref{eq:1.8} reads $u(x, 0) = \tilde{u}_0(x) + 1 \to 1$ and $v(x, 0) = \tilde{v}_0(x) + 1 \to 1$ as $x \to \infty$. Thus, solving the half-line IBVP \eqref{eq:1.6}--\eqref{eq:1.8} is equivalent to studying an IBVP for \eqref{eq:1.4} with data prescribed along the moving line $x = t$, that is, a moving wave maker on the constant background $(1, 1)$. Following~\cite{BS2008,KS2026}, the analyticity of the Jost solutions depends crucially on the sign of the boundary flux $\tilde{\omega}(0, t)$. The main body of the paper therefore treats the case $\tilde{\omega}(0, t) \le 0$, while the complementary case $\tilde{\omega}(0, t) \ge 0$ is deferred to Appendix. If $\tilde{\omega}(0, t)$ changes sign, the same procedure applies iteratively on time intervals $[T_j, T_{j+1}]$ on which $\tilde{\omega}(0, t)$ has a definite sign.

Despite recent progress on the half-line problem for scalar CH-type equations, the extension of the Fokas method to the coupled 2mCH system remains open, owing to the breakdown of Lax-pair symmetry caused by cross-component coupling. The present work fills this gap. Our main contributions are summarized as follows:
\begin{enumerate}
\item \emph{Asymmetric gauge regularization, geometric-mean conservation, and closed global relations:}

To overcome the breakdown of off-diagonal antisymmetry in the spatial Lax operator of the 2mCH system, we introduce a determinant-one $(x,t)$-dependent diagonal gauge $G(x,t) = \operatorname{diag}\bigl((\tilde{n}/\tilde{m})^{1/4}, (\tilde{m}/\tilde{n})^{1/4}\bigr)$ near $\lambda = \infty$, under which the geometric-mean momentum density $\tilde{\rho} = \sqrt{\tilde{m}\tilde{n}}$ obeys the exact conservation law $\tilde{\rho}_t + (\tilde{\omega}\tilde{\rho})_x = 0$ and generates the reciprocal coordinate and phase factors. Near $\lambda = 0$, we omit $G(x,t)$ to preserve the vanishing of the auxiliary potential, which reintroduces a non-trivial left factor $L(x,t,\mu) = D(\lambda)G(x,t)D(\lambda)^{-1}$ in the connection formulas; nevertheless, by proving that $L(0,T,\mu)$ reduces at leading order to the diagonal matrix $G(0,T)$ as $\mu \to \mathrm{i}$, we keep the global relations explicitly closed in terms of the primary spectral data.

\item \emph{Boundary-derivative elimination, two-component recovery, and soliton modulation:}

Using the gauge identity $G_t G^{-1} = -\tilde{\omega}\tilde{r}_1\sigma_3$, we convert spatial derivatives in the boundary potential into pure time derivatives, eliminating third-order spatial boundary derivatives, and combine the asymptotic expansions at $\mu = \infty$ and $\mu = \mathrm{i}$ to reconstruct both wave fields $(\tilde{u},\tilde{v})$ and both momenta $(\tilde{m},\tilde{n})$. Moreover, we show that the half-line discrete spectrum is governed by the zeros of the combined spectral function $d(\mu) = a(\mu)A^*(\mu) - b(\mu)B^*(\mu)$ rather than by $a(\mu)$ alone, thereby revealing how admissible boundary data modulate the velocities and amplitudes of the emergent solitons.
\end{enumerate}

The rest of this article is structured in the following manner. Section~2 transforms the underlying Lax system in the neighborhoods of $\lambda = \infty$ as well as $\lambda = 0$, investigates analyticity for the Jost solutions along with the associated spectral data, and obtains the corresponding global relations. Section~3 examines forward spectral problems in $x$ and $t$ on the boundary lines $t = 0$ and $x = 0$. In Section~4, we formulate the inverse spectral mappings via the parameterized RH problems $\mathbf{RH}^{(x)}$ and $\mathbf{RH}^{(t)}$ to reconstruct the initial and boundary data. In Section~5, we construct the master RH problem $\mathbf{RH}^{(xt)}$ in reciprocal variables $(y,t)$ and express the solution parametrically for $\tilde{\omega}(0,t) \le 0$. In Section~6, we reformulate the 2mCH system in $(y,t)$ variables and apply the dressing method to show that solutions of an abstract $(y,t)$-RH problem yield local 2mCH solutions. Section~7 uniquely characterizes the initial-boundary value solution via $\mathbf{RH}^{(xt)}$ and illustrates the boundary modulation of two-component solitons. Section~8 concludes the paper with a discussion of the solvability and positivity assumptions, whereas Appendix briefly addresses the complementary case $\tilde{\omega}(0,t) \ge 0$.

\noindent\textbf{Notation.} In what follows, we denote by $\sigma_1, \sigma_2, \sigma_3$ the usual Pauli matrices, namely $\sigma_1 := \begin{pmatrix} 0 & 1 \\ 1 & 0 \end{pmatrix}$, $\sigma_2 := \begin{pmatrix} 0 & -\mathrm{i} \\ \mathrm{i} & 0 \end{pmatrix}$, and $\sigma_3 := \begin{pmatrix} 1 & 0 \\ 0 & -1 \end{pmatrix}$; we also set $\mathrm{e}^{\widehat{\sigma}A}B := \mathrm{e}^{\sigma_3 A}B\mathrm{e}^{-\sigma_3 A}$ (with $\mathrm{e}^{p\widehat{\sigma}}A := \mathrm{e}^{p\sigma_3}A\mathrm{e}^{-p\sigma_3}$), $\mathcal{C}^+ := \{\lambda \in \mathcal{C} \mid \mathrm{im}(\lambda) > 0\}$, $\mathcal{C}^- := \{\lambda \in \mathcal{C} \mid \mathrm{im}(\lambda) < 0\}$, and $A \triangle B = (A \setminus B) \cup (B \setminus A)$. The Schwarz conjugate of a function $f$ on $\mathcal{C}$ is given by $f^*(k) := \overline{f(\bar{k})}$.

\section{Analytic Eigenfunctions and Scattering Functions}

The 2mCH system \eqref{eq:1.6} arises from the zero-curvature relation $U_t - V_x + [U,V] = 0$ associated with the linear Lax system
\begin{subequations}\label{eq:2.1}
\begin{align}
    \hat{\Phi}_x &= U\hat{\Phi},\label{eq:2.1a} \\
    \hat{\Phi}_t &= V\hat{\Phi},\label{eq:2.1b}
\end{align}
\end{subequations}
whose matrix coefficients $U \equiv U(x,t,\lambda)$ and $V \equiv V(x,t,\lambda)$ are given explicitly by
\begin{subequations}\label{eq:2.2}
\begin{align}
    U &= \frac{1}{2}
    \begin{pmatrix}
        -1 & \lambda \tilde{m} \\
        -\lambda \tilde{n} & 1
    \end{pmatrix},\label{eq:2.2a} \\
    V &=
    \begin{pmatrix}
        \lambda^{-2} + \dfrac{\tilde{\omega}}{2} & -\lambda^{-1}(\tilde{u} - \tilde{u}_x + 1) - \dfrac{\lambda \tilde{\omega} \tilde{m}}{2} \\[8pt]
        \lambda^{-1}(\tilde{v} + \tilde{v}_x + 1) + \dfrac{\lambda \tilde{\omega} \tilde{n}}{2} & -\lambda^{-2} - \dfrac{\tilde{\omega}}{2}
    \end{pmatrix}.\label{eq:2.2b}
\end{align}
\end{subequations}
Setting $\tilde{v} \equiv \tilde{u}$ reduces \eqref{eq:2.1}--\eqref{eq:2.2} directly to the Lax representation corresponding to the scalar mCH model. Because both $U$ and $V$ have zero trace, any matrix solution to \eqref{eq:2.1} maintains a constant determinant with respect to $x$ and $t$. Since the matrices $U$ and $V$ possess singularities at $\lambda=0$ and $\lambda=\infty$ in the extended complex $\lambda$-plane, particular care must be taken when specifying the asymptotic behavior of solutions at these points. However, as $\lambda\to 0$, the matrix $U$ becomes independent of $\tilde{u}$ and $\tilde{v}$, which is a feature shared by many CH-type systems. This property suggests that the limit $\lambda\to 0$ can be employed to recover the solutions to the nonlinear system via the associated RH problem. Suppose that $(\tilde{u}(x,t),\tilde{v}(x,t))$ is a solution of the 2mCH system in the domain $(x,t)\in(0,\infty)\times(0,T)$ such that $\tilde{u}(x,t),\tilde{v}(x,t)\to 0$ as $x\to\infty$ for all $t$, while $\tilde{m}(x,0)>0$, $\tilde{n}(x,0)>0$, $\tilde{m}(0,t)>0$, $\tilde{n}(0,t)>0$, and $\tilde{\omega}(0,t)\le 0$. These positivity conditions on $\tilde{m}$ and $\tilde{n}$ ensure that $\tilde{m}(x,t)>0$ and $\tilde{n}(x,t)>0$ for all $x\ge 0$ and $0\le t\le T$. Under these assumptions, we examine how the corresponding solutions to the Lax system behave analytically across the complex spectral plane, with the aim of establishing a relation among them that can be formulated as a factorization RH problem.

\subsection{Eigenfunctions near $\lambda = \infty$}

In contrast to the scalar mCH equation, for the 2mCH system with $\tilde{m}\neq\tilde{n}$, the leading $O(\lambda)$ off-diagonal terms in $U$ and $V$ possess $(x,t)$-dependent eigenvectors. In order to diagonalize these leading terms for all $(x,t)$ and control the large $\lambda$ behavior, we introduce the $(x,t)$-dependent diagonal gauge matrix
\[
G(x,t) := \begin{pmatrix}
\left(\dfrac{\tilde{n}(x,t)}{\tilde{m}(x,t)}\right)^{1/4} & 0 \\[8pt]
0 & \left(\dfrac{\tilde{m}(x,t)}{\tilde{n}(x,t)}\right)^{1/4}
\end{pmatrix},\ \ \ \ \ \ G(x,t)\to I\ \ \text{as}\ \ x\to\infty,
\]
together with the spectral-dependent matrix
\[
D(\lambda) := \begin{pmatrix}
1 & -\dfrac{\lambda}{1+\sqrt{1-\lambda^2}} \\[8pt]
-\dfrac{\lambda}{1+\sqrt{1-\lambda^2}} & 1
\end{pmatrix},
\]
where the square root is chosen so that $\sqrt{1-\lambda^2} \sim \ii\lambda$ as $\lambda\to\infty$, and define
\[
\tilde{\Phi}_\infty(x,t,\lambda) := D(\lambda)G(x,t)\hat{\Phi}(x,t,\lambda).
\]
For brevity, we denote the geometric mean momentum and auxiliary functions by
\[
\tilde{\rho}(x,t) := \sqrt{\tilde{m}(x,t)\tilde{n}(x,t)} > 0, \qquad
\tilde{r}_1(x,t) := \frac{1}{4}\left(\frac{\tilde{n}_x(x,t)}{\tilde{n}(x,t)} - \frac{\tilde{m}_x(x,t)}{\tilde{m}(x,t)}\right),
\]
\[
\tilde{u}_+(x,t) := \frac{1}{2}\left((\tilde{u}-\tilde{u}_x+1)\sqrt{\frac{\tilde{n}}{\tilde{m}}} + (\tilde{v}+\tilde{v}_x+1)\sqrt{\frac{\tilde{m}}{\tilde{n}}}\right) - 1,
\]
\[
\tilde{u}_-(x,t) := \frac{1}{2}\left((\tilde{v}+\tilde{v}_x+1)\sqrt{\frac{\tilde{m}}{\tilde{n}}} - (\tilde{u}-\tilde{u}_x+1)\sqrt{\frac{\tilde{n}}{\tilde{m}}}\right).
\]
Notice that by the 2mCH system, $G_x G^{-1} = \tilde{r}_1\sigma_3$ and $G_t G^{-1} = -\tilde{\omega}\tilde{r}_1\sigma_3$, while $\tilde{\rho}$ satisfies the conservation law $\tilde{\rho}_t + (\tilde{\omega}\tilde{\rho})_x = 0$. Consequently, the transformation $\hat{\Phi} \mapsto \tilde{\Phi}_\infty$ turns \eqref{eq:2.1} into
\begin{subequations}\label{eq:2.3}
\begin{align}
&\tilde{\Phi}_{\infty x} + \frac{\tilde{\rho}\sqrt{1-\lambda^2}}{2}\sigma_3\tilde{\Phi}_\infty = U_\infty \tilde{\Phi}_\infty, \label{eq:2.3a}\\
&\tilde{\Phi}_{\infty t} + \sqrt{1-\lambda^2}\left(-\frac{1}{2}\tilde{\rho}\tilde{\omega} - \frac{1}{\lambda^2}\right)\sigma_3\tilde{\Phi}_\infty = V_\infty \tilde{\Phi}_\infty, \label{eq:2.3b}
\end{align}
\end{subequations}
where $U_\infty \equiv U_\infty(x,t,\lambda)$ and $V_\infty \equiv V_\infty(x,t,\lambda)$ are given by
\begin{subequations}\label{eq:2.4}
\begin{align}
U_\infty &= \frac{\lambda(\tilde{\rho} - 1 + 2\tilde{r}_1)}{2\sqrt{1-\lambda^2}}\begin{pmatrix} 0 & 1 \\ -1 & 0 \end{pmatrix} + \frac{\tilde{\rho} - 1 + 2\tilde{r}_1}{2\sqrt{1-\lambda^2}}\sigma_3, \label{eq:2.4a}
\end{align}
and
\begin{align}
V_\infty &= \frac{1}{2\sqrt{1-\lambda^2}}\left(\lambda\tilde{\omega}(\tilde{\rho} - 1 + 2\tilde{r}_1) + \frac{2\tilde{u}_+}{\lambda}\right)\begin{pmatrix} 0 & -1 \\ 1 & 0 \end{pmatrix} + \frac{\tilde{u}_-}{\lambda}\begin{pmatrix} 0 & 1 \\ 1 & 0 \end{pmatrix} \nonumber\\
&\quad - \frac{1}{\sqrt{1-\lambda^2}}\left(\tilde{u}_+ + \frac{1}{2}(\tilde{\rho} - 1 + 2\tilde{r}_1)\tilde{\omega}\right)\sigma_3. \label{eq:2.4b}
\end{align}
\end{subequations}

Define $Q$ by
\[
Q(x,t,\lambda) := \hat{p}(x,t,\lambda)\sigma_3,
\]
with
\[
\hat{p}(x,t,\lambda) := \sqrt{1-\lambda^2}\left(\frac{1}{2}\int_0^x \tilde{\rho}(\xi,t)\dd\xi - \frac{1}{2}\int_0^t (\tilde{\rho}\tilde{\omega})(0,\tau)\dd\tau - \frac{t}{\lambda^2}\right).
\]
Then, using $\tilde{\rho}_t = -(\tilde{\rho}\tilde{\omega})_x$, we have
\begin{equation*}
    \hat{p}_x = \frac{\tilde{\rho}\sqrt{1-\lambda^2}}{2}, \qquad
    \hat{p}_t = \sqrt{1-\lambda^2}\left(-\frac{1}{2}\tilde{\rho}\tilde{\omega} - \frac{1}{\lambda^2}\right), \qquad
    \hat{p}(0,0,\lambda) = 0,
\end{equation*}
whereby system \eqref{eq:2.3} can be recast as
\begin{subequations}\label{eq:2.5}
\begin{align}
    \tilde{\Phi}_{\infty x} + Q_x \tilde{\Phi}_\infty &= U_\infty \tilde{\Phi}_\infty,\label{eq:2.5a}\\
    \tilde{\Phi}_{\infty t} + Q_t \tilde{\Phi}_\infty &= V_\infty \tilde{\Phi}_\infty,\label{eq:2.5b}
\end{align}
\end{subequations}
a form well suited for governing the behavior of its solutions at large $\lambda$.
\begin{remark}
From the conservation identity $\tilde{\rho}_t + (\tilde{\omega}\tilde{\rho})_x = 0$, it follows directly that
\begin{equation*}\label{remark1}
    \nu(t) = \nu(0) - \eta(t),
\end{equation*}
in which the functions $\nu$ and $\eta$ are defined by
\begin{equation*}
    \nu(t) := \int_0^\infty (\tilde{\rho} - 1)(\xi, t)\,\mathrm{d}\xi, \qquad
    \eta(t) := -\int_0^t (\tilde{\rho}\tilde{\omega})(0, \tau)\,\mathrm{d}\tau.
\end{equation*}
\end{remark}

\begin{figure}[htbp]
\centering
\begin{tikzpicture}[scale=1.0,>=stealth]
\begin{scope}[xshift=0cm]
  \draw[->] (0,0) -- (2.6,0) node[below] {$y$};
  \draw[->] (0,0) -- (0,2.5) node[left] {$\tau$};
  \node[below] at (0,0) {$0$};
  \node[left] at (0,2.1) {$T$};
  \node[left] at (0,1.2) {$t$};
  \node[below] at (1.7,0) {$x$};
  \draw[thick,decoration={markings, mark=at position 0.5 with {\arrow{>}}},postaction={decorate}] (0,2.1) -- (0,1.2);
  \draw[thick,decoration={markings, mark=at position 0.5 with {\arrow{>}}},postaction={decorate}] (0,1.2) -- (1.7,1.2);
  \draw[dashed] (1.7,1.2) -- (1.7,0);
  \fill (0,2.1) circle (1.3pt);
  \fill (1.7,1.2) circle (1.3pt);
\end{scope}
\begin{scope}[xshift=4.5cm]
  \draw[->] (0,0) -- (2.6,0) node[below] {$y$};
  \draw[->] (0,0) -- (0,2.5) node[left] {$\tau$};
  \node[below] at (0,0) {$0$};
  \node[left] at (0,2.1) {$T$};
  \node[left] at (0,1.2) {$t$};
  \node[below] at (1.7,0) {$x$};
  \draw[thick,decoration={markings, mark=at position 0.5 with {\arrow{>}}},postaction={decorate}] (0,0) -- (0,1.2);
  \draw[thick,decoration={markings, mark=at position 0.5 with {\arrow{>}}},postaction={decorate}] (0,1.2) -- (1.7,1.2);
  \draw[dashed] (1.7,1.2) -- (1.7,0);
  \fill (0,0) circle (1.3pt);
  \fill (1.7,1.2) circle (1.3pt);
\end{scope}
\begin{scope}[xshift=9.0cm]
  \draw[->] (0,0) -- (2.6,0) node[below] {$y$};
  \draw[->] (0,0) -- (0,2.5) node[left] {$\tau$};
  \node[below] at (0,0) {$0$};
  \node[left] at (0,2.1) {$T$};
  \node[left] at (0,1.2) {$t$};
  \node[below] at (1.5,0) {$x$};
  \draw[thick,decoration={markings, mark=at position 0.5 with {\arrow{>}}},postaction={decorate}] (2.5,1.2) -- (1.5,1.2);
  \draw[dashed] (0,1.2) -- (1.5,1.2);
  \draw[dashed] (1.5,1.2) -- (1.5,0);
  \fill (1.5,1.2) circle (1.3pt);
\end{scope}
\end{tikzpicture}
\caption{Paths of integration for $\hat{\Phi}_{01}$, $\hat{\Phi}_{02}$, and $\hat{\Phi}_{03}$ ($\hat{\Phi}_{\infty 1}$, $\hat{\Phi}_{\infty 2}$, and $\hat{\Phi}_{\infty 3}$).}
\label{fig:paths}
\end{figure}
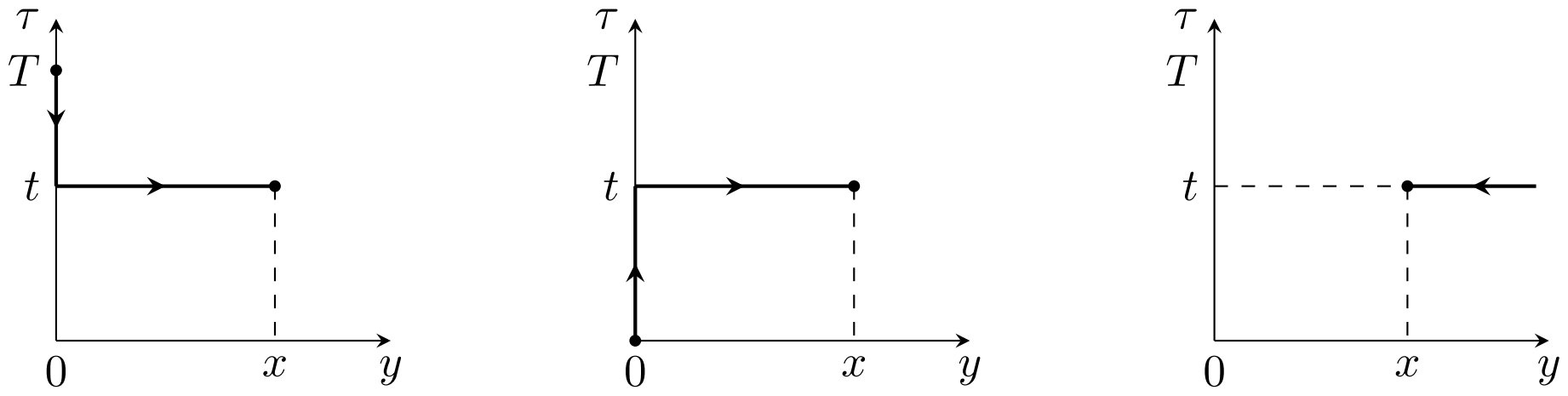

We define three solutions $\tilde{\Phi}_{\infty j}$ ($j = 1, 2, 3$) of system \eqref{eq:2.5} in terms of the integral-equation solutions $\hat{\Phi}_{\infty j}$, each specified by its initial integration point. Specifically, $\tilde{\Phi}_{\infty j}(x,t,\lambda) = \hat{\Phi}_{\infty j}(x,t,\lambda)\mathrm{e}^{-\hat{p}(x,t,\lambda)\sigma_3}$, in which $\hat{\Phi}_{\infty j}$ ($j = 1, 2, 3$) satisfy the integral relation
\begin{equation}\label{eq:2.6}
    \hat{\Phi}_\infty(x,t,\lambda) = I + \int_{(x^*,t^*)}^{(x,t)} \mathrm{e}^{(\hat{p}(y,\tau,\lambda) - \hat{p}(x,t,\lambda))\widehat{\sigma}}\bigl(U_\infty\hat{\Phi}_\infty\,\mathrm{d}y + V_\infty\hat{\Phi}_\infty\,\mathrm{d}\tau\bigr)(y,\tau,\lambda),
\end{equation}
Here, the base point $(x^*, t^*)$ is chosen as $(0,T)$, $(0,0)$, and $(+\infty, t)$, respectively, along the integration contours depicted in Figure~~\ref{fig:paths}. By virtue of the zero-curvature compatibility between the Lax equations, these integrals remain independent of the choice of integration paths. More precisely,
\begin{align}
\hat{\Phi}_{\infty 1}(x,t,\lambda) &= I + \int_0^x \ee^{-\frac{\sqrt{1-\lambda^2}}{2}\int_y^x \tilde{\rho}(\xi,t)\dd\xi\,\sighat}(U_\infty\hat{\Phi}_{\infty 1})(y,t,\lambda)\dd y \nonumber\\
&\quad - \ee^{-\frac{\sqrt{1-\lambda^2}}{2}\int_0^x \tilde{\rho}(\xi,t)\dd\xi\,\sighat} \int_t^T \ee^{\left(-\frac{\sqrt{1-\lambda^2}}{2}\int_t^\tau (\tilde{\rho}\tilde{\omega})(0,s)\dd s - \frac{\sqrt{1-\lambda^2}}{\lambda^2}(\tau-t)\right)\sighat}(V_\infty\hat{\Phi}_{\infty 1})(0,\tau,\lambda)\dd\tau, \label{eq:2.7}\\[6pt]
\hat{\Phi}_{\infty 2}(x,t,\lambda) &= I + \int_0^x \ee^{-\frac{\sqrt{1-\lambda^2}}{2}\int_y^x \tilde{\rho}(\xi,t)\dd\xi\,\sighat}(U_\infty\hat{\Phi}_{\infty 2})(y,t,\lambda)\dd y \nonumber\\
&\quad + \ee^{-\frac{\sqrt{1-\lambda^2}}{2}\int_0^x \tilde{\rho}(\xi,t)\dd\xi\,\sighat} \int_0^t \ee^{\left(-\frac{\sqrt{1-\lambda^2}}{2}\int_t^\tau (\tilde{\rho}\tilde{\omega})(0,s)\dd s - \frac{\sqrt{1-\lambda^2}}{\lambda^2}(\tau-t)\right)\sighat}(V_\infty\hat{\Phi}_{\infty 2})(0,\tau,\lambda)\dd\tau, \label{eq:2.8}\\[6pt]
\hat{\Phi}_{\infty 3}(x,t,\lambda) &= I - \int_x^{+\infty} \ee^{\frac{\sqrt{1-\lambda^2}}{2}\int_x^y \tilde{\rho}(\xi,t)\dd\xi\,\sighat}(U_\infty\hat{\Phi}_{\infty 3})(y,t,\lambda)\dd y. \label{eq:2.9}
\end{align}

To rationalize both $\lambda$ and $\sqrt{1-\lambda^2}$ simultaneously, we define a uniformizing spectral variable $\mu$ via
\begin{equation*}
    \lambda = -\frac{1}{2}\left(\mu + \frac{1}{\mu}\right), \qquad
    k = \frac{1}{4}\left(\mu - \frac{1}{\mu}\right),
\end{equation*}
yielding $\sqrt{1-\lambda^2} = 2\mathrm{i}k$. Specifically, when expressed via $\mu$, $\hat{p}$ takes the form
\begin{equation}\label{eq:2.10}
    \hat{p}(x,t,\mu) = \frac{\mathrm{i}(\mu^2 - 1)}{2\mu}\left(\frac{1}{2}\int_0^x \tilde{\rho}(\xi,t)\,\mathrm{d}\xi - \frac{1}{2}\int_0^t (\tilde{\rho}\tilde{\omega})(0,\tau)\,\mathrm{d}\tau - \frac{4\mu^2}{(\mu^2 + 1)^2}t\right).
\end{equation}

\begin{figure}[htbp]
\centering
\begin{tikzpicture}[scale=1.1, >=stealth]
  \definecolor{colorCm}{RGB}{206, 230, 255} 
  \definecolor{colorDp}{RGB}{254, 222, 194} 
  \definecolor{colorDm}{RGB}{216, 240, 224} 
  \definecolor{colorCp}{RGB}{255, 250, 206}

  \begin{scope}[xshift=0cm]

    \fill[colorCm] (-2.8,0) rectangle (2.8,1.8);
    \fill[colorCp] (-2.8,-1.8) rectangle (2.8,0);

    \begin{scope}
      \clip (-2.8,0) rectangle (2.8,1.8);
      \clip (-0.75,0) circle (1.06);
      \fill[colorDp] (-2.8,0) rectangle (2.8,1.8);
      \fill[colorCm] (0.75,0) circle (1.06);
    \end{scope}
    \begin{scope}
      \clip (-2.8,0) rectangle (2.8,1.8);
      \clip (0.75,0) circle (1.06);
      \fill[colorDp] (-2.8,0) rectangle (2.8,1.8);
      \fill[colorCm] (-0.75,0) circle (1.06); 
    \end{scope}

    \begin{scope}
      \clip (-2.8,-1.8) rectangle (2.8,0);
      \clip (-0.75,0) circle (1.06);
      \fill[colorDm] (-2.8,-1.8) rectangle (2.8,0);
      \fill[colorCp] (0.75,0) circle (1.06); 
    \end{scope}
    \begin{scope}
      \clip (-2.8,-1.8) rectangle (2.8,0);
      \clip (0.75,0) circle (1.06);
      \fill[colorDm] (-2.8,-1.8) rectangle (2.8,0);
      \fill[colorCp] (-0.75,0) circle (1.06); 
    \end{scope}

    \draw[thick] (-2.4,0) -- (2.4,0);
    \draw[thick] (-0.75,0) circle (1.06);
    \draw[thick] (0.75,0) circle (1.06);
    \fill[red] (0,0.75) circle (1.5pt) node[above right=-1.5pt, font=\small, text=red] {$\ii$};
    \node[font=\normalsize] at (0,1.35) {$-$};
    \node[font=\normalsize] at (-1.35,0.48) {$+$};
    \node[font=\normalsize] at (1.35,0.48) {$+$};
    \node[font=\normalsize] at (0,0.35) {$-$};

    \node[font=\normalsize] at (0,-0.35) {$+$};
    \node[font=\normalsize] at (-1.35,-0.48) {$-$};
    \node[font=\normalsize] at (1.35,-0.48) {$-$};
    \node[font=\normalsize] at (0,-1.35) {$+$};
    \node[below, font=\normalsize] at (0,-2.0) {$\operatorname{sgn}\operatorname{Im}\dfrac{\mu(\mu^2-1)}{(\mu^2+1)^2}$};
  \end{scope}

  \begin{scope}[xshift=7.2cm]
    \fill[colorCm] (-2.8,0) rectangle (2.8,1.8);
    \fill[colorCp] (-2.8,-1.8) rectangle (2.8,0);
    \draw[thick] (-2.4,0) -- (2.4,0);
    \node[font=\normalsize] at (0,0.85) {$+$};
    \node[font=\normalsize] at (0,-0.85) {$-$};
    \node[below, font=\normalsize] at (0,-2.0) {$\operatorname{sgn}\operatorname{Im}\dfrac{\mu^2-1}{\mu}$};
  \end{scope}

  \begin{scope}[yshift=-3.75cm, xshift=0.65cm]
    \fill[colorCm, draw=black] (0,0) rectangle (0.5,0.26);
    \node[right, font=\footnotesize] at (0.52,0.13) {$\mathcal{C}_-$};

    \fill[colorDp, draw=black] (1.5,0) rectangle (2.0,0.26);
    \node[right, font=\footnotesize] at (2.02,0.13) {$\mathcal{D}_+$};

    \fill[colorDm, draw=black] (3.0,0) rectangle (3.5,0.26);
    \node[right, font=\footnotesize] at (3.52,0.13) {$\mathcal{D}_-$};

    \fill[colorCp, draw=black] (4.5,0) rectangle (5.0,0.26);
    \node[right, font=\footnotesize] at (5.02,0.13) {$\mathcal{C}_+$};
  \end{scope}
\end{tikzpicture}
\caption{Signature tables for $\hat{p}(x,t,\mu)$ with the domain coloring corresponding to $\mathcal{C}_-$, $\mathcal{D}_+$, $\mathcal{D}_-$, and $\mathcal{C}_+$.}
\label{fig:signature_tables}
\end{figure}
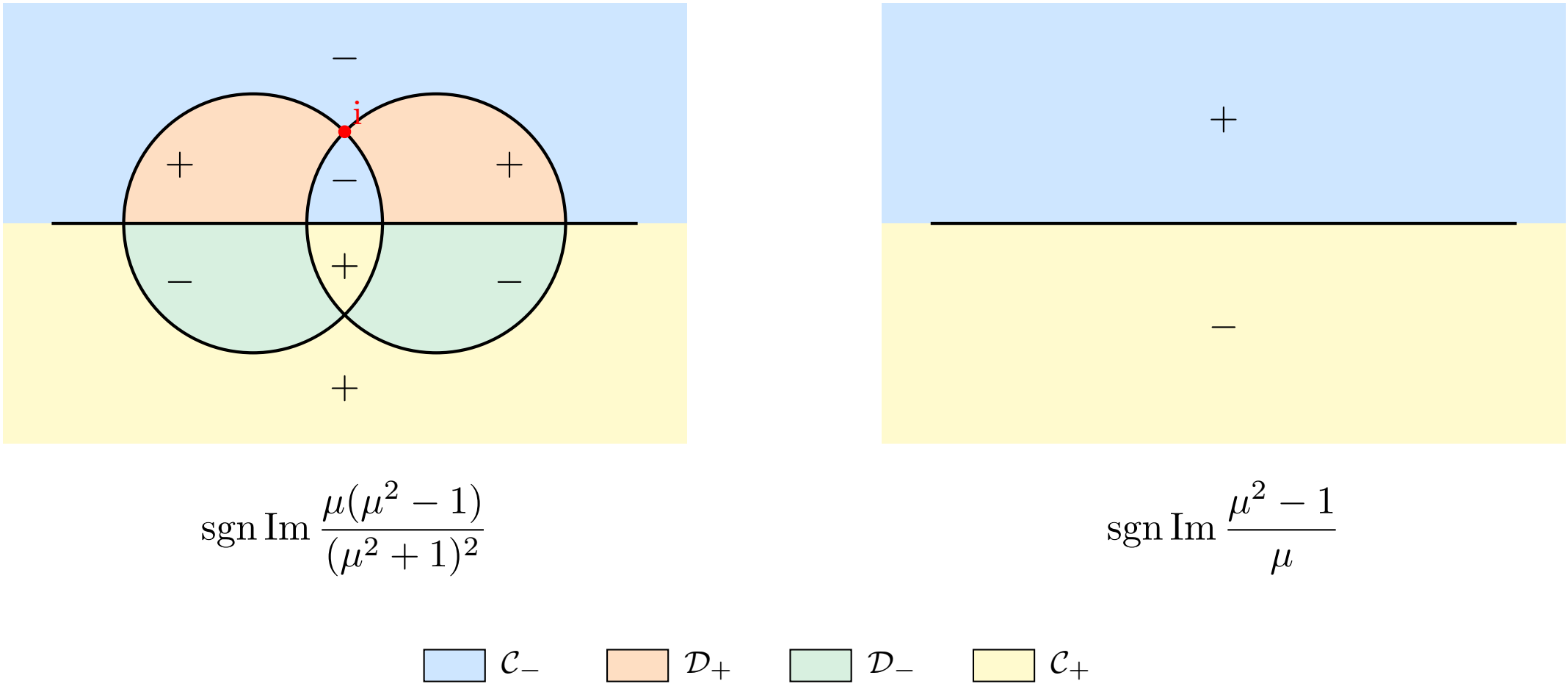

In the complex $\mu$-plane, the domains where the exponentials are bounded are delimited by the curves depicted in Figure~\ref{fig:signature_tables}. For $\hat{\Phi}_{\infty 1}$ and $\hat{\Phi}_{\infty 2}$ to preserve identical analyticity throughout the quadrant $x \ge 0$, $t \ge 0$, the product $(\tilde{\rho}\tilde{\omega})(0,t)$ must maintain a constant sign over $t$. In this respect, the cases
\begin{itemize}
    \item[(1)] $\tilde{\omega}(0,t) \le 0$ for all $0 \le t < T$;
    \item[(2)] $\tilde{\omega}(0,t) \ge 0$ for all $0 \le t < T$
\end{itemize}
are distinguished by the analytic properties of $\hat{\Phi}_{\infty 1}$ and $\hat{\Phi}_{\infty 2}$. In what follows, our attention focuses on the regime $\tilde{\omega}(0,t) \le 0$, whereas the counterpart $\tilde{\omega}(0,t) \ge 0$ is treated in the Appendix.

\noindent\textbf{Notation.} We introduce the following notations for various domains of the complex plane:
\begin{itemize}
\item $\DD_+ := \Bigl(\bigl(\{|\mu+1|<\sqrt{2}\}\setminus\{|\mu-1|<\sqrt{2}\}\bigr) \cup \bigl(\{|\mu-1|<\sqrt{2}\}\setminus\{|\mu+1|<\sqrt{2}\}\bigr)\Bigr) \cap \CC^+$;
\item $\cC_- := \CC^+ \setminus \DD_+$;
\item $\DD_- := \Bigl(\bigl(\{|\mu+1|<\sqrt{2}\}\setminus\{|\mu-1|<\sqrt{2}\}\bigr) \cup \bigl(\{|\mu-1|<\sqrt{2}\}\setminus\{|\mu+1|<\sqrt{2}\}\bigr)\Bigr) \cap \CC^-$;
\item $\cC_+ := \CC^- \setminus \DD_-$.
\end{itemize}

For any $2 \times 2$ matrix $A$, we write $A = (A^{(1)} \ A^{(2)})$ to specify its first and second column vectors, respectively. Based on this convention and under the condition $\tilde{\omega}(0,t) \le 0$, expanding the corresponding Neumann series leads to the following analytical and asymptotic characteristics of $\hat{\Phi}_{\infty i}^{(j)}(x,t,\mu)$:

\begin{enumerate}
    \item[(1)] The vector function $\hat{\Phi}_{\infty 1}^{(1)}(x,t,\mu)$ exhibits holomorphicity over $\mathcal{C} \setminus \{\pm 1, \pm \mathrm{i}\}$ and extends continuously onto the boundary away from the isolated points $\mu \in \{\pm 1, \pm \mathrm{i}\}$. In addition, for $\mu \in \mathcal{C}^-$ tending to infinity, it admits the asymptotic expansion $\hat{\Phi}_{\infty 1}^{(1)}(0,t,\mu) = \begin{pmatrix} 1 \\ 0 \end{pmatrix} + O(\mu^{-1})$.

    \item[(2)] The second column $\hat{\Phi}_{\infty 1}^{(2)}(x,t,\mu)$ is holomorphic in $\mathcal{C} \setminus \{\pm 1, \pm \mathrm{i}\}$ and admits a continuous extension to the boundary away from $\mu \in \{\pm 1, \pm \mathrm{i}\}$. Furthermore, when $\mu \to \infty$ inside $\mathcal{C}^+$, it satisfies $\hat{\Phi}_{\infty 1}^{(2)}(0,t,\mu) = \begin{pmatrix} 0 \\ 1 \end{pmatrix} + O(\mu^{-1})$.

    \item[(3)] Holomorphicity holds for $\hat{\Phi}_{\infty 2}^{(1)}(x,t,\mu)$ throughout $\mathcal{C} \setminus \{\pm 1, \pm \mathrm{i}\}$, while at $t=0$, $\hat{\Phi}_{\infty 2}^{(1)}(x,0,\mu)$ remains holomorphic on the larger domain $\mathcal{C} \setminus \{\pm 1\}$. Additionally, in the asymptotic regime $\mu \to \infty$ with $\mu \in \mathcal{C}^+$, one has $\hat{\Phi}_{\infty 2}^{(1)}(x,t,\mu) = \begin{pmatrix} 1 \\ 0 \end{pmatrix} + O(\mu^{-1})$.

    \item[(4)] On the domain $\mathcal{C} \setminus \{\pm 1, \pm \mathrm{i}\}$, the function $\hat{\Phi}_{\infty 2}^{(2)}(x,t,\mu)$ is holomorphic, and when evaluated at $t=0$, $\hat{\Phi}_{\infty 2}^{(2)}(x,0,\mu)$ is holomorphic throughout $\mathcal{C} \setminus \{\pm 1\}$. Besides, as $\mu$ goes to infinity inside $\mathcal{C}^-$, one obtains $\hat{\Phi}_{\infty 2}^{(2)}(x,t,\mu) = \begin{pmatrix} 0 \\ 1 \end{pmatrix} + O(\mu^{-1})$.

    \item[(5)] Inside $\mathcal{C}^- \setminus \{-\mathrm{i}\}$, $\hat{\Phi}_{\infty 3}^{(1)}(x,t,\mu)$ is holomorphic and possesses a continuous boundary limit everywhere outside the singular set $\{\pm 1, -\mathrm{i}\}$. In the $\mu \to \infty$, it behaves as $\hat{\Phi}_{\infty 3}^{(1)}(x,t,\mu) = \begin{pmatrix} 1 \\ 0 \end{pmatrix} + O(\mu^{-1})$.

    \item[(6)] Within the region $\mathcal{C}^+ \setminus \{\mathrm{i}\}$, $\hat{\Phi}_{\infty 3}^{(2)}(x,t,\mu)$ is holomorphic and extends continuously to the boundary with the exception of $\mu \in \{\pm 1, \mathrm{i}\}$. As $\mu$ tends to $\infty$, the asymptotic relation $\hat{\Phi}_{\infty 3}^{(2)}(x,t,\mu) = \begin{pmatrix} 0 \\ 1 \end{pmatrix} + O(\mu^{-1})$ holds.
    \item[(7)] In the corresponding half-planes,
\begin{subequations}\label{eq:2.11}
\begin{align}
\hat{\Phi}_{\infty j} &= \frac{\ii}{2(\mu-1)}\alpha_j(x,t)\begin{pmatrix} -1 & 1 \\ -1 & 1 \end{pmatrix} + O(1), \qquad \mu\to 1, \label{eq:2.11a}\\
\hat{\Phi}_{\infty j} &= -\frac{\ii}{2(\mu+1)}\alpha_j(x,t)\begin{pmatrix} 1 & 1 \\ -1 & -1 \end{pmatrix} + O(1), \qquad \mu\to -1, \label{eq:2.11b}
\end{align}
\end{subequations}
with some real-valued functions $\alpha_j(x,t)$.
\end{enumerate}

In addition, using the shorthand notations $U_\infty(\mu) \equiv U_\infty(x,t,\mu)$ and $V_\infty(\mu) \equiv V_\infty(x,t,\mu)$, one observes that both matrix functions obey the following symmetry relations:
\begin{subequations}\label{eq:2.12}
\begin{align}
    \sigma_1 U_\infty(\mu) \sigma_1 &= U_\infty(1/\mu), & \sigma_2 U_\infty(\mu) \sigma_2 &= U_\infty(-\mu), & \sigma_1 \overline{U_\infty(\mu)} \sigma_1 &= U_\infty(\bar{\mu}),  \label{eq:2.12a} \\
    \sigma_1 V_\infty(\mu) \sigma_1 &= V_\infty(1/\mu), & \sigma_2 V_\infty(\mu) \sigma_2 &= V_\infty(-\mu), & \sigma_1 \overline{V_\infty(\mu)} \sigma_1 &= V_\infty(\bar{\mu}). \label{eq:2.12b}
\end{align}
\end{subequations}
Meanwhile, the scalar quantity $\hat{p}(\mu) \equiv \hat{p}(x,t,\mu)$ fulfills the invariance identities
\begin{equation}\label{eq:2.13}
    \hat{p}(1/\mu) = \hat{p}(-\mu) = -\hat{p}(\mu) = \hat{p}^*(\mu).
\end{equation}
Consequently, the eigenfunctions $\hat{\Phi}_{\infty j}$ inherit the exact same symmetry structure as presented in~\eqref{eq:2.12a}, namely,
\begin{equation}\label{eq:2.14}
    \sigma_1 \hat{\Phi}_{\infty j}(\mu) \sigma_1 = \hat{\Phi}_{\infty j}(1/\mu), \qquad \sigma_2 \hat{\Phi}_{\infty j}(\mu) \sigma_2 = \hat{\Phi}_{\infty j}(-\mu), \qquad \sigma_1 \overline{\hat{\Phi}_{\infty j}(\mu)} \sigma_1 = \hat{\Phi}_{\infty j}(\bar{\mu}).
\end{equation}
Because the coefficient matrices appearing in~\eqref{eq:2.4} all have zero trace, the determinant satisfies $\det(\hat{\Phi}_{\infty j}) \equiv 1$.

\subsection{Eigenfunctions near $\lambda = 0$}

For the 2mCH system, to control the behavior of the eigenfunctions at $\lambda=0$ ($\mu=\pm\ii$), we do not apply the $(x,t)$-dependent gauge matrix $G(x,t)$ (note that in~\eqref{eq:2.2a}, $U$ is already diagonal and independent of $\tilde{u}$ and $\tilde{v}$ at $\lambda=0$). Instead, we introduce
\[
\tilde{\Phi}_0(x,t,\lambda) := D(\lambda)\hat{\Phi}(x,t,\lambda)
\]
and regroup the terms in the transformed Lax pair equations so that the spatial coefficient matrix vanishes identically at $\mu=\pm\ii$.

Namely, writing $\lambda = -\frac{\mu^2+1}{2\mu}$ and $\sqrt{1-\lambda^2} = \frac{\ii(\mu^2-1)}{2\mu}$, and denoting $\tilde{\sigma}(x,t) := \frac{\tilde{m}(x,t)+\tilde{n}(x,t)}{2}$, $\tilde{\delta}(x,t) := \frac{\tilde{m}(x,t)-\tilde{n}(x,t)}{2}$, we rewrite the $x$-equation of \eqref{eq:2.1} for $\tilde{\Phi}_0$ as follows:
\begin{subequations}\label{eq:2.15}
\begin{equation}\label{eq:2.15a}
\tilde{\Phi}_{0x} + \frac{\ii(\mu^2-1)}{4\mu}\sigma_3\tilde{\Phi}_0 = U_0\tilde{\Phi}_0,
\end{equation}
where
\begin{align}\label{eq:2.15b}
U_0(x,t,\mu) &:= \frac{\ii(\mu^2+1)(\tilde{\sigma}-1)}{2(\mu^2-1)}\begin{pmatrix} 0 & 1 \\ -1 & 0 \end{pmatrix} - \left(\frac{\ii\mu(\tilde{\sigma}-1)}{\mu^2-1} + \frac{\ii(\mu^2-1)\tilde{\sigma}}{4\mu} - \frac{\ii(\mu^2-1)}{4\mu}\right)\sigma_3 \nonumber\\
&\quad - \frac{(\mu^2+1)\tilde{\delta}}{4\mu}\begin{pmatrix} 0 & 1 \\ 1 & 0 \end{pmatrix},
\end{align}
so that $U_0(x,t,\pm\ii) \equiv 0$. Accordingly, denoting
\[
\tilde{u}_0^+ := \frac{\tilde{u}-\tilde{u}_x+\tilde{v}+\tilde{v}_x}{2}, \qquad \tilde{u}_0^- := \frac{\tilde{v}+\tilde{v}_x-\tilde{u}+\tilde{u}_x}{2},
\]
the $t$-equation becomes
\begin{equation}\label{eq:2.15c}
\tilde{\Phi}_{0t} - \frac{2\ii(\mu^2-1)\mu}{(\mu^2+1)^2}\sigma_3\tilde{\Phi}_0 = V_0\tilde{\Phi}_0,
\end{equation}
where
\begin{align}\label{eq:2.15d}
V_0(x,t,\mu) &:= \frac{\ii(\mu^2-1)}{4\mu}\tilde{\omega}\tilde{\sigma}\sigma_3 + \frac{1}{2\sqrt{1-\lambda^2}}\left(\lambda\tilde{\omega}(\tilde{\sigma}-1) + \frac{2\tilde{u}_0^+}{\lambda}\right)\begin{pmatrix} 0 & -1 \\ 1 & 0 \end{pmatrix} \nonumber\\
&\quad + \left(\frac{\tilde{u}_0^-}{\lambda} - \frac{\lambda\tilde{\omega}\tilde{\delta}}{2}\right)\begin{pmatrix} 0 & 1 \\ 1 & 0 \end{pmatrix} - \frac{1}{\sqrt{1-\lambda^2}}\left(\tilde{u}_0^+ + \frac{1}{2}(\tilde{\sigma}-1)\tilde{\omega}\right)\sigma_3.
\end{align}
\end{subequations}

Introduce
\[
\hat{p}_0(x,t,\mu) := \frac{\ii(\mu^2-1)}{2\mu}\left(\frac{1}{2}x - \frac{4\mu^2}{(\mu^2+1)^2}t\right)
\]
and $Q_0 := \hat{p}_0\sigma_3$. Analogously to $\tilde{\Phi}_{\infty j}(x,t,\mu)$, we now construct the solutions $\tilde{\Phi}_{0j}(x,t,\mu)$ ($j \in \{1,2,3\}$) to system \eqref{eq:2.15} via the transformation $\tilde{\Phi}_{0j}(x,t,\mu) := \hat{\Phi}_{0j}(x,t,\mu)\exp\bigl(-\hat{p}_0(x,t,\mu)\sigma_3\bigr)$, where each $\hat{\Phi}_{0j}(x,t,\mu)$ is determined by the integral relations below:
\begin{equation}
\begin{aligned}
    \hat{\Phi}_{01}(x,t,\mu) = I &+ \int_0^x \exp\left(\frac{\mathrm{i}(\mu^2-1)}{4\mu}(y-x)\widehat{\sigma}\right) U_0(y,t,\mu)\hat{\Phi}_{01}(y,t,\mu)\,\mathrm{d}y \\
    &- \exp\left(-\frac{\mathrm{i}(\mu^2-1)}{4\mu}x\widehat{\sigma}\right) \int_t^T \exp\left(\frac{2\mathrm{i}\mu(\mu^2-1)}{(\mu^2+1)^2}(t-\tau)\widehat{\sigma}\right) V_0(0,\tau,\mu)\hat{\Phi}_{01}(0,\tau,\mu)\,\mathrm{d}\tau,
\end{aligned} \label{eq:2.16}
\end{equation}
\begin{equation}
\begin{aligned}
    \hat{\Phi}_{02}(x,t,\mu) = I &+ \int_0^x \exp\left(\frac{\mathrm{i}(\mu^2-1)}{4\mu}(y-x)\widehat{\sigma}\right) U_0(y,t,\mu)\hat{\Phi}_{02}(y,t,\mu)\,\mathrm{d}y \\
    &+ \exp\left(-\frac{\mathrm{i}(\mu^2-1)}{4\mu}x\widehat{\sigma}\right) \int_0^t \exp\left(-\frac{2\mathrm{i}\mu(\mu^2-1)}{(\mu^2+1)^2}(\tau-t)\widehat{\sigma}\right) V_0(0,\tau,\mu)\hat{\Phi}_{02}(0,\tau,\mu)\,\mathrm{d}\tau,
\end{aligned} \label{eq:2.17}
\end{equation}
\begin{equation}
    \hat{\Phi}_{03}(x,t,\mu) = I - \int_x^{\infty} \exp\left(-\frac{\mathrm{i}(\mu^2-1)}{4\mu}(x-y)\widehat{\sigma}\right) U_0(y,t,\mu)\hat{\Phi}_{03}(y,t,\mu)\,\mathrm{d}y. \label{eq:2.18}
\end{equation}
Observe that the characteristics of $\hat{\Phi}_{0j}(x,t,\mu)$ remain unaffected by the sign of $\tilde{\omega}(0,t)$:
\begin{enumerate}
\item $\hat{\Phi}_{01}^{(1)}(x,t,\mu)$ is analytic in $\CC\setminus\{\pm 1,\pm\ii\}$. Moreover, $\hat{\Phi}_{01}^{(1)}(x,t,\mu) = \begin{pmatrix} 1 \\ 0 \end{pmatrix} + O(\mu\pm\ii)$ as $\mu\to\mp\ii$ in $\DD_+\cup\cC_+$.
\item $\hat{\Phi}_{01}^{(2)}(x,t,\mu)$ is analytic in $\CC\setminus\{\pm 1,\pm\ii\}$. Moreover, $\hat{\Phi}_{01}^{(2)}(x,t,\mu) = \begin{pmatrix} 0 \\ 1 \end{pmatrix} + O(\mu\pm\ii)$ as $\mu\to\mp\ii$ in $\DD_-\cup\cC_-$.
\item $\hat{\Phi}_{02}^{(1)}(x,t,\mu)$ is analytic in $\CC\setminus\{\pm 1,\pm\ii\}$ and $\hat{\Phi}_{02}^{(1)}(x,0,\mu)$ is analytic in $\CC\setminus\{\pm 1\}$. Moreover, $\hat{\Phi}_{02}^{(1)}(x,t,\mu) = \begin{pmatrix} 1 \\ 0 \end{pmatrix} + O(\mu\pm\ii)$ as $\mu\to\mp\ii$ in $\DD_-\cup\cC_-$.
\item $\hat{\Phi}_{02}^{(2)}(x,t,\mu)$ is analytic in $\CC\setminus\{\pm 1,\pm\ii\}$ and $\hat{\Phi}_{02}^{(2)}(x,0,\mu)$ is analytic in $\CC\setminus\{\pm 1\}$. Moreover, $\hat{\Phi}_{02}^{(2)}(x,t,\mu) = \begin{pmatrix} 0 \\ 1 \end{pmatrix} + O(\mu\pm\ii)$ as $\mu\to\mp\ii$ in $\DD_+\cup\cC_+$.
\item $\hat{\Phi}_{03}^{(1)}(x,t,\mu)$ is analytic in $\CC^-$ and continuous up to the boundary except at $\mu=\pm 1$. Moreover, $\hat{\Phi}_{03}^{(1)}(x,t,\mu) = \begin{pmatrix} 1 \\ 0 \end{pmatrix} + O(\mu+\ii)$ as $\mu\to -\ii$.
\item $\hat{\Phi}_{03}^{(2)}(x,t,\mu)$ is analytic in $\CC^+$ and continuous up to the boundary except at $\mu=\pm 1$. Moreover, $\hat{\Phi}_{03}^{(2)}(x,t,\mu) = \begin{pmatrix} 0 \\ 1 \end{pmatrix} + O(\mu-\ii)$ as $\mu\to \ii$.
\end{enumerate}
Since $U_0(x,t,\mu)$ and $V_0(x,t,\mu)$ satisfy the symmetries~\eqref{eq:2.12} and $\hat{p}_0(x,t,\mu)$ satisfies~\eqref{eq:2.13}, it follows that $\hat{\Phi}_{0j}(x,t,\mu)$ satisfy the symmetries~\eqref{eq:2.14} and that $\det\hat{\Phi}_{0j}\equiv 1$.

\subsection{Scattering Functions}

Because all eigenfunctions $\hat{\Phi}_{\infty j}$ solve the common system~\eqref{eq:2.3}, they are connected throughout their overlapping regions of definition by $(x,t)$-independent matrices:
\begin{subequations}\label{eq:2.19}
\begin{align}
\hat{\Phi}_{\infty 3}(x,t,\mu) &= \hat{\Phi}_{\infty 2}(x,t,\mu)\ee^{-\hat{p}(x,t,\mu)\sigma_3}s(\mu)\ee^{\hat{p}(x,t,\mu)\sigma_3}, \qquad \mu\in\CC^+,\ \RR\setminus\{\pm 1\}, \label{eq:2.19a}\\
\hat{\Phi}_{\infty 1}(x,t,\mu) &= \hat{\Phi}_{\infty 2}(x,t,\mu)\ee^{-\hat{p}(x,t,\mu)\sigma_3}S(\mu)\ee^{\hat{p}(x,t,\mu)\sigma_3}. \label{eq:2.19b}
\end{align}
\end{subequations}
Owing to the symmetry properties possessed by $U_\infty$ and $V_\infty$, the spectral matrices $s(\mu)$ and $S(\mu)$ admit the representations
\begin{equation}\label{eq:2.20}
s(\mu) = \hat{\Phi}_{\infty 3}(0,0,\mu) = \begin{pmatrix} a^*(\mu) & b(\mu) \\ b^*(\mu) & a(\mu) \end{pmatrix}, \qquad \mu\in\CC^+
\end{equation}
and
\begin{equation}\label{eq:2.21}
S(\mu) = \hat{\Phi}_{\infty 1}(0,0,\mu) = \begin{pmatrix} A^*(\mu) & B(\mu) \\ B^*(\mu) & A(\mu) \end{pmatrix},
\end{equation}
for appropriate scalar functions $a(\mu)$, $b(\mu)$, $A(\mu)$, and $B(\mu)$. Specifically, $a(\mu)$ and $b(\mu)$ are well-defined and holomorphic on $\mathcal{C}^+$, whereas $A(\mu)$ and $B(\mu)$ exhibit holomorphicity over $\mathcal{C} \setminus \{\pm 1, \pm \mathrm{i}\}$. By the same token, wherever they are simultaneously defined, the eigenfunctions $\hat{\Phi}_{0j}$ are linked via matrices that do not depend on $x$ or $t$:
\begin{subequations}\label{eq:2.22}
\begin{align}
\hat{\Phi}_{03}(x,t,\mu) &= \hat{\Phi}_{02}(x,t,\mu)\ee^{-\hat{p}_0(x,t,\mu)\sigma_3}\tilde{s}(\mu)\ee^{\hat{p}_0(x,t,\mu)\sigma_3}, \qquad \mu\in\CC^+,\ \RR\setminus\{\pm 1\}, \label{eq:2.22a}\\
\hat{\Phi}_{01}(x,t,\mu) &= \hat{\Phi}_{02}(x,t,\mu)\ee^{-\hat{p}_0(x,t,\mu)\sigma_3}\tilde{S}(\mu)\ee^{\hat{p}_0(x,t,\mu)\sigma_3}. \label{eq:2.22b}
\end{align}
\end{subequations}
Correspondingly, the symmetry structures of $U_0$ and $V_0$ yield
\begin{equation}\label{eq:2.23}
\tilde{s}(\mu) = \hat{\Phi}_{03}(0,0,\mu) = \begin{pmatrix} \tilde{a}^*(\mu) & \tilde{b}(\mu) \\ \tilde{b}^*(\mu) & \tilde{a}(\mu) \end{pmatrix},
\end{equation}
and
\begin{equation}\label{eq:2.24}
\tilde{S}(\mu) = \hat{\Phi}_{01}(0,0,\mu) = \begin{pmatrix} \tilde{A}^*(\mu) & \tilde{B}(\mu) \\ \tilde{B}^*(\mu) & \tilde{A}(\mu) \end{pmatrix},
\end{equation}
with some $\tilde{a}(\mu)$, $\tilde{b}(\mu)$, $\tilde{A}(\mu)$, and $\tilde{B}(\mu)$.

Observe that the integral equations satisfied by $\hat{\Phi}_{01}(0,t,\mu)$ and $\hat{\Phi}_{\infty 1}(0,t,\mu)$ depend exclusively on the boundary data $\{v_j(t), w_j(t)\}_{j=0}^2$. Consequently, evaluating the solution to~\eqref{eq:2.7} at $x=0$ determines the direct $t$-spectral map
\[
\{v_j(t), w_j(t)\}_{j=0}^2 \to \{A(\mu), B(\mu)\}.
\]
An equivalent characterization of this $t$-spectral map,
\[
\{v_j(t), w_j(t)\}_{j=0}^2 \to \{\tilde{A}(\mu), \tilde{B}(\mu)\},
\]
is obtained by instead solving~\eqref{eq:2.16} at $x=0$. By an analogous argument, because the integral relations for $\hat{\Phi}_{03}(x,0,\mu)$ and $\hat{\Phi}_{\infty 3}(x,0,\mu)$ rely solely on the initial data $\{\tilde{m}_0(x), \tilde{n}_0(x)\}$, the direct $x$-spectral map
\[
\{\tilde{m}_0(x), \tilde{n}_0(x)\} \to \{a(\mu), b(\mu)\}
\]
can be constructed from the solution to \eqref{eq:2.9} restricted to $t=0$. Likewise, one may specify the corresponding $x$-spectral map
\[
\{\tilde{m}_0(x), \tilde{n}_0(x)\} \to \{\tilde{a}(\mu), \tilde{b}(\mu)\}
\]
using the solution of  \eqref{eq:2.18} at $t=0$.

Given that both $\tilde{\Phi}_\infty(x,t,\mu) = D(\lambda)G(x,t)\hat{\Phi}(x,t,\mu)$ and $\tilde{\Phi}_0(x,t,\mu) = D(\lambda)\hat{\Phi}(x,t,\mu)$ arise from the underlying system \eqref{eq:2.1}, the functions $\tilde{\Phi}_{\infty j}$ and $\tilde{\Phi}_{0j}$ are connected via
\[
L(x,t,\mu)\tilde{\Phi}_{0j}(x,t,\mu)C_j(\mu) = \tilde{\Phi}_{\infty j}(x,t,\mu),
\]
where the left matrix factor $L(x,t,\mu) := D(\lambda)G(x,t)D(\lambda)^{-1}$ is explicitly given by
\begin{align*}
L(x,t,\mu) &= \frac{1}{2}\left(\left(\frac{\tilde{n}}{\tilde{m}}\right)^{1/4} + \left(\frac{\tilde{m}}{\tilde{n}}\right)^{1/4}\right)I \\
&\quad + \frac{1}{2}\left(\left(\frac{\tilde{n}}{\tilde{m}}\right)^{1/4} - \left(\frac{\tilde{m}}{\tilde{n}}\right)^{1/4}\right)\left(\frac{1}{\sqrt{1-\lambda^2}}\sigma_3 + \frac{\lambda}{\sqrt{1-\lambda^2}}\begin{pmatrix} 0 & 1 \\ -1 & 0 \end{pmatrix}\right),
\end{align*}
with $\lambda = -\frac{1}{2}(\mu+\mu^{-1})$ and $\sqrt{1-\lambda^2} = \frac{\ii(\mu^2-1)}{2\mu}$. Notice that $\det L(x,t,\mu)\equiv 1$, $L(x,t,\mu)$ satisfies the symmetries \eqref{eq:2.14}, $L(x,t,\pm\ii) = G(x,t)$, and $L(+\infty,t,\mu) = I$. Consequently, $\hat{\Phi}_{\infty j}$ and $\hat{\Phi}_{0j}$ are related as follows:
\begin{subequations}\label{eq:2.25}
\begin{equation}\label{eq:2.25a}
\hat{\Phi}_{\infty j}(x,t,\mu) = L(x,t,\mu)\hat{\Phi}_{0j}(x,t,\mu)\ee^{-\hat{p}_0(x,t,\mu)\sigma_3}C_j(\mu)\ee^{\hat{p}(x,t,\mu)\sigma_3},
\end{equation}
with $C_j(\mu)$ independent of $x$ and $t$ obtained by evaluating \eqref{eq:2.25a} at $(x^*,t^*)$:
\begin{align}
C_1(\mu) &= \ee^{p_0(0,T,\mu)\sigma_3}L(0,T,\mu)^{-1}\ee^{-p(0,T,\mu)\sigma_3}, \label{eq:2.25b}\\
C_2(\mu) &= L(0,0,\mu)^{-1}, \label{eq:2.25c}\\
C_3(\mu) &= \ee^{-\frac{\ii(\mu^2-1)}{4\mu}\int_0^\infty (\tilde{\rho}(\xi,0)-1)\dd\xi\,\sigma_3}. \label{eq:2.25d}
\end{align}
\end{subequations}
Here in \eqref{eq:2.25d}, we used $L(+\infty,t,\mu) = I$ and the conservation law $\nu(t)+\eta(t)=\nu(0)$ from Remark~\eqref{remark1}.

Particularly, substituting $(x,t)=(0,0)$ in \eqref{eq:2.25} ($\hat{p}(0,0,\mu)=\hat{p}_0(0,0,\mu)=0$), we obtain
\begin{equation}\label{eq:2.26}
s(\mu) = L(0,0,\mu)\tilde{s}(\mu)\ee^{-\frac{\ii(\mu^2-1)}{4\mu}\nu(0)\sigma_3},
\end{equation}
\begin{equation}\label{eq:2.27}
S(\mu) = L(0,0,\mu)\tilde{S}(\mu)\ee^{p_0(0,T,\mu)\sigma_3}L(0,T,\mu)^{-1}\ee^{-\hat{p}(0,T,\mu)\sigma_3}.
\end{equation}
Denoting the entries of $L(0,0,\mu)^{-1}$ by
\[
L(0,0,\mu)^{-1} = \begin{pmatrix} L_{11}^{(-)}(\mu) & L_{12}^{(-)}(\mu) \\ -L_{12}^{(-)}(\mu) & L_{22}^{(-)}(\mu) \end{pmatrix},
\]
and recalling that $\hat{p}(0,T,\mu) - \hat{p}_0(0,T,\mu) = \frac{\ii(\mu^2-1)}{4\mu}\eta(T)$, equations \eqref{eq:2.26} and \eqref{eq:2.27} yield the relations between the two sets of spectral functions:
\begin{equation}\label{eq:2.28}
\begin{pmatrix} \tilde{b}(\mu) \\ \tilde{a}(\mu) \end{pmatrix} = L(0,0,\mu)^{-1}\begin{pmatrix} b(\mu) \\ a(\mu) \end{pmatrix}\ee^{-\frac{\ii(\mu^2-1)}{4\mu}\nu(0)},
\end{equation}
and
\begin{equation}\label{eq:2.29}
\tilde{S}(\mu) = L(0,0,\mu)^{-1}S(\mu)\ee^{\hat{p}(0,T,\mu)\sigma_3}L(0,T,\mu)\ee^{-\hat{p}_0(0,T,\mu)\sigma_3}.
\end{equation}

\begin{remark}
A notable difference from the scalar mCH equation is that, for the 2mCH system with $\tilde{m}\neq \tilde{n}$, controlling the behavior at $\lambda=\infty$ requires the $(x,t)$-dependent gauge matrix $G(x,t)$, whereas $G(x,t)$ is omitted near $\lambda=0$. Consequently, as in the case of the original CH equation, a left matrix factor $L(x,t,\mu)$ appears in~\eqref{eq:2.25a}. In~\eqref{eq:2.28}--\eqref{eq:2.29}, this factor mixes the spectral functions $\{a(\mu),b(\mu)\}$ and $\{A(\mu),B(\mu)\}$ with $\{\tilde{a}(\mu),\tilde{b}(\mu)\}$ and $\{\tilde{A}(\mu),\tilde{B}(\mu)\}$. Note that when $\tilde{m}\equiv\tilde{n}$, we have $G(x,t)\equiv I$ and $L(x,t,\mu)\equiv I$, so that~\eqref{eq:2.25}--\eqref{eq:2.29} reduce directly to the diagonal relations of the scalar mCH case.
\end{remark}

Since $0<t<T$ and $L_{21}^{-1}(0,T,\mu), L_{21}^{-1}(0,0,\mu) = O(\mu\pm\ii)$, the off-diagonal entries of $C_1$ and $C_2$ decay exponentially in the corresponding sectors. In particular, combining relation~\eqref{eq:2.25a}, the fact that $L(x,t,\mu) = G(x,t) + O(\mu\pm\ii)$ as $\mu\to\mp\ii$, this exponential decay, and the properties of $\hat{\Phi}_{0j}^{(i)}$ described in (1)--(6) of Section~2.2 yields the following behavior of $\hat{\Phi}_{\infty j}^{(i)}$ as $\mu\to\pm\ii$ in the corresponding domains:
\begin{enumerate}
\item $\hat{\Phi}_{\infty 1}^{(1)}(x,t,\mu) = \begin{pmatrix} 1 \\ 0 \end{pmatrix}\left(\dfrac{\tilde{n}(x,t)\tilde{m}(0,T)}{\tilde{m}(x,t)\tilde{n}(0,T)}\right)^{1/4}\ee^{\pm\frac{1}{2}\left(\int_0^x(\tilde{\rho}(\xi,t)-1)\dd\xi + \eta(t) - \eta(T)\right)} + O(\mu\pm\ii)$ as $\mu\to\mp\ii$ in $\DD_+\cup\cC_+$.
\item $\hat{\Phi}_{\infty 1}^{(2)}(x,t,\mu) = \begin{pmatrix} 0 \\ 1 \end{pmatrix}\left(\dfrac{\tilde{m}(x,t)\tilde{n}(0,T)}{\tilde{n}(x,t)\tilde{m}(0,T)}\right)^{1/4}\ee^{\mp\frac{1}{2}\left(\int_0^x(\tilde{\rho}(\xi,t)-1)\dd\xi + \eta(t) - \eta(T)\right)} + O(\mu\pm\ii)$ as $\mu\to\mp\ii$ in $\DD_-\cup\cC_-$.
\item $\hat{\Phi}_{\infty 2}^{(1)}(x,t,\mu) = \begin{pmatrix} 1 \\ 0 \end{pmatrix}\left(\dfrac{\tilde{n}(x,t)\tilde{m}(0,0)}{\tilde{m}(x,t)\tilde{n}(0,0)}\right)^{1/4}\ee^{\pm\frac{1}{2}\left(\int_0^x(\tilde{\rho}(\xi,t)-1)\dd\xi + \eta(t)\right)} + O(\mu\pm\ii)$ as $\mu\to\mp\ii$ in $\DD_-\cup\cC_-$.
\item $\hat{\Phi}_{\infty 2}^{(2)}(x,t,\mu) = \begin{pmatrix} 0 \\ 1 \end{pmatrix}\left(\dfrac{\tilde{m}(x,t)\tilde{n}(0,0)}{\tilde{n}(x,t)\tilde{m}(0,0)}\right)^{1/4}\ee^{\mp\frac{1}{2}\left(\int_0^x(\tilde{\rho}(\xi,t)-1)\dd\xi + \eta(t)\right)} + O(\mu\pm\ii)$ as $\mu\to\mp\ii$ in $\DD_+\cup\cC_+$.
\item $\hat{\Phi}_{\infty 3}^{(1)}(x,t,\mu) = \begin{pmatrix} 1 \\ 0 \end{pmatrix}\left(\dfrac{\tilde{n}(x,t)}{\tilde{m}(x,t)}\right)^{1/4}\ee^{-\frac{1}{2}\int_x^\infty(\tilde{\rho}(\xi,t)-1)\dd\xi} + O(\mu+\ii)$ as $\mu\to -\ii$.
\item $\hat{\Phi}_{\infty 3}^{(2)}(x,t,\mu) = \begin{pmatrix} 0 \\ 1 \end{pmatrix}\left(\dfrac{\tilde{m}(x,t)}{\tilde{n}(x,t)}\right)^{1/4}\ee^{-\frac{1}{2}\int_x^\infty(\tilde{\rho}(\xi,t)-1)\dd\xi} + O(\mu-\ii)$ as $\mu\to \ii$.
\end{enumerate}

\subsection{Global Relations and Initial-Boundary Values}

The purpose of this subsection is to analyze how the spectral functions are interrelated. Suppose $(\tilde{u}(x,t), \tilde{v}(x,t))$ solves the 2mCH system, and let $\hat{\Phi}_{\infty 3}$ denote the corresponding solution to the Lax pair~\eqref{eq:2.3}. When $\hat{\Phi}_{\infty 3}$ is evaluated at $x=0$ and $t=T$, taking into account~\eqref{eq:2.19} along with $\hat{\Phi}_{\infty 1}(0,T,\mu)=I$ yields
\[
\hat{\Phi}_{\infty 3}(0,T,\mu) = \ee^{-\hat{p}(0,T,\mu)\sigma_3}S^{-1}(\mu)s(\mu)\ee^{\hat{p}(0,T,\mu)\sigma_3}.
\]
In particular, since $\det S(\mu) = 1$, its $(12)$ entry reads as
\[
\hat{\Phi}_{\infty 3}^{(12)}(0,T,\mu) = \bigl(A(\mu)b(\mu) - B(\mu)a(\mu)\bigr)\ee^{\frac{\ii}{2}\frac{\mu^2-1}{\mu}\int_0^T (\tilde{\omega}\tilde{\rho})(0,\tau)\dd\tau}\ee^{\frac{4\ii\mu(\mu^2-1)}{(\mu^2+1)^2}T}.
\]
Recall that the properties of $\hat{\Phi}_{\infty 3}$ imply that $\hat{\Phi}_{\infty 3}^{(12)}(0,T,\mu) = O(\frac{1}{\mu})$ as $\mu\to\infty$ in $\CC^+$, while $\ee^{\frac{4\ii\mu(\mu^2-1)}{(\mu^2+1)^2}T}\to 1$. Thus, we obtain the following asymptotic relationship among the spectral functions:
\begin{equation}\label{eq:2.30}
\bigl(A(\mu)b(\mu) - B(\mu)a(\mu)\bigr)\ee^{\frac{\ii}{2}\frac{\mu^2-1}{\mu}\int_0^T (\tilde{\omega}\tilde{\rho})(0,\tau)\dd\tau} = O\left(\frac{1}{\mu}\right), \qquad \mu\to\infty,\ \mu\in\CC^+,
\end{equation}
which, using $\frac{\mu^2-1}{\mu} = \mu + O(\mu^{-1})$, yields
\[
\bigl(A(\mu)b(\mu) - B(\mu)a(\mu)\bigr)\ee^{\frac{\ii\mu}{2}\int_0^T (\tilde{\omega}\tilde{\rho})(0,\tau)\dd\tau} = O\left(\frac{1}{\mu}\right), \qquad \mu\to\infty,\ \mu\in\CC^+.
\]
Likewise, suppose $\hat{\Phi}_{03}$ solves the Lax pair~\eqref{eq:2.15}. When $\hat{\Phi}_{03}$ is evaluated at $x=0$ and $t=T$, taking into account~\eqref{eq:2.22} together with $\hat{\Phi}_{01}(0,T,\mu) = I$ yields
\[
\hat{\Phi}_{03}(0,T,\mu) = \ee^{-p_0(0,T,\mu)\sigma_3}\tilde{S}^{-1}(\mu)\tilde{s}(\mu)\ee^{p_0(0,T,\mu)\sigma_3}.
\]
Specifically, the $(1,2)$-component of $\hat{\Phi}_{03}(0,T,\mu)$ takes the form
\[
\hat{\Phi}_{03}^{(12)}(0,T,\mu) = \bigl(\tilde{A}(\mu)\tilde{b}(\mu) - \tilde{B}(\mu)\tilde{a}(\mu)\bigr)\ee^{\frac{4\ii\mu(\mu^2-1)}{(\mu^2+1)^2}T}.
\]
Recalling that the properties of $\hat{\Phi}_{03}$ imply $\hat{\Phi}_{03}^{(12)}(0,T,\mu) = O(\mu-\ii)$ as $\mu\to\ii$, we obtain
\[
\bigl(\tilde{A}(\mu)\tilde{b}(\mu) - \tilde{B}(\mu)\tilde{a}(\mu)\bigr)\ee^{\frac{4\ii\mu(\mu^2-1)}{(\mu^2+1)^2}T} = O(\mu-\ii), \qquad \mu\to\ii.
\]
Moreover, from \eqref{eq:2.25a} for $j=3$ at $(x,t)=(0,T)$, we have
\[
\hat{\Phi}_{\infty 3}^{(2)}(0,T,\mu) = L(0,T,\mu)\hat{\Phi}_{03}^{(2)}(0,T,\mu)\ee^{-(\hat{p}(0,T,\mu)-\hat{p}_0(0,T,\mu)) - \frac{\ii(\mu^2-1)}{4\mu}\nu(0)}.
\]
Since $L(0,T,\mu) = G(0,T) + O(\mu-\ii)$ (where $G(0,T)$ is diagonal) and $\hat{\Phi}_{03}^{(2)}(0,T,\mu) = \begin{pmatrix} 0 \\ 1 \end{pmatrix} + O(\mu-\ii)$ as $\mu\to\ii$ in $\CC^+$, it follows that $\hat{\Phi}_{\infty 3}^{(12)}(0,T,\mu) = O(\mu-\ii)$ as $\mu\to\ii$ in $\CC^+$. Substituting the explicit expression for $\hat{\Phi}_{\infty 3}^{(12)}(0,T,\mu)$ and noting that $\ee^{\frac{\ii}{2}\frac{\mu^2-1}{\mu}\int_0^T (\tilde{\omega}\tilde{\rho})(0,\tau)\dd\tau} = \ee^{\frac{\eta(T)}{2}}\bigl(1+O(\mu-\ii)\bigr)$ as $\mu\to\ii$, we arrive at the second global relation directly in terms of $\{a(\mu),b(\mu)\}$ and $\{A(\mu),B(\mu)\}$:
\begin{equation}\label{eq:2.31}
\ee^{\frac{\eta(T)}{2}}\bigl(A(\mu)b(\mu) - B(\mu)a(\mu)\bigr)\ee^{\frac{4\ii\mu(\mu^2-1)}{(\mu^2+1)^2}T} = O(\mu-\ii), \qquad \mu\to\ii,\ \mu\in\CC^+.
\end{equation}
the relation \eqref{eq:2.31} is trivial in the domain $\DD_+$ (see Figure~\ref{fig:signature_tables}), where the exponential factor remains bounded. Using the expansion
\[
\frac{4\ii\mu(\mu^2-1)}{(\mu^2+1)^2} = -\frac{2}{(\mu-\ii)^2} + \frac{2\ii}{\mu-\ii} + O(1), \qquad \mu\to\ii,
\]
we can rewrite the exponential factor of~\eqref{eq:2.31}, absorbing the bounded contribution into the error term:
\[
\bigl(A(\mu)b(\mu) - B(\mu)a(\mu)\bigr)\ee^{\frac{2\ii\mu T}{(\mu-\ii)^2}} = O(\mu-\ii), \qquad \mu\to\ii,\ \mu\in\CC^+.
\]
Expressed via the spectral functions $\{a(\mu), b(\mu)\}$ and $\{A(\mu), B(\mu)\}$, the asymptotic expressions~\eqref{eq:2.30} and~\eqref{eq:2.31}, commonly termed the \emph{Global Relations}, encode the compatibility conditions between the initial and boundary data.

\section{Direct Problems and Spectral Mappings Analysis}

As noted in Section~2, restricting the eigenfunctions $\hat{\Phi}_{\infty j}$ and $\hat{\Phi}_{0j}$ to the boundary lines $t=0$ and $x=0$ yields the scattering problems for the $x$- and $t$-equations, respectively, of the Lax pair of the 2mCH system, with potentials supported on $x>0$ and $0<t<T$. In developing the representation of the solution to the IBV problem for the 2mCH system, it is important to obtain a detailed characterization of both the direct and inverse parts of these scattering problems. In this section, we discuss the direct parts.

Recall from Section~2 the notation $\sigma_1 := \begin{pmatrix} 0 & 1 \\ 1 & 0 \end{pmatrix}$, $\sigma_3 := \begin{pmatrix} 1 & 0 \\ 0 & -1 \end{pmatrix}$, $\ee^{\hat{p}\sighat}A := \ee^{\hat{p}\sigma_3}A\ee^{-\hat{p}\sigma_3}$, $f^*(\mu) := \overline{f(\bar{\mu})}$, and $\CC^\pm := \{\mu\in\CC \mid \pm\im(\mu)>0\}$, as well as the four domains separated by $\Sigma := \RR \cup \{|\mu-1|=\sqrt{2}\} \cup \{|\mu+1|=\sqrt{2}\}$:
\begin{align*}
\DD_+ &:= \Bigl(\bigl(\{|\mu+1|<\sqrt{2}\}\setminus\{|\mu-1|<\sqrt{2}\}\bigr) \cup \bigl(\{|\mu-1|<\sqrt{2}\}\setminus\{|\mu+1|<\sqrt{2}\}\bigr)\Bigr) \cap \CC^+, \\
\cC_- &:= \CC^+ \setminus \DD_+, \\
\DD_- &:= \Bigl(\bigl(\{|\mu+1|<\sqrt{2}\}\setminus\{|\mu-1|<\sqrt{2}\}\bigr) \cup \bigl(\{|\mu-1|<\sqrt{2}\}\setminus\{|\mu+1|<\sqrt{2}\}\bigr)\Bigr) \cap \CC^-, \\
\cC_+ &:= \CC^- \setminus \DD_-.
\end{align*}
Recall also that the spectral parameter $\lambda$ and the uniformizing parameter $\mu$ are related by $\lambda = -\frac{1}{2}(\mu+\mu^{-1})$ and $\sqrt{1-\lambda^2} = \frac{\ii(\mu^2-1)}{2\mu}$.

\subsection{Direct Spectral Map in the Spatial Variable}

Consider equation~\eqref{eq:2.9} for $t=0$ in terms of the uniformizing spectral parameter $\mu$:
\begin{equation}\label{eq:3.1}
\hat{\Phi}_{\infty 3}(x,0,\mu) = I - \int_x^{+\infty} \ee^{\frac{\ii(\mu^2-1)}{4\mu}\int_x^y \tilde{\rho}_0(\xi)\dd\xi\,\sighat} (U_\infty \hat{\Phi}_{\infty 3})(y,0,\mu)\dd y,
\end{equation}
with $U_\infty$ given via~\eqref{eq:2.4a} where $\tilde{\rho}(x,0)$ and $\tilde{r}_1(x,0)$ are replaced by
\[
\tilde{\rho}_0(x) := \sqrt{\tilde{m}_0(x)\tilde{n}_0(x)} > 0, \qquad
\tilde{r}_{1,0}(x) := \frac{1}{4}\left(\frac{\tilde{n}_{0x}(x)}{\tilde{n}_0(x)} - \frac{\tilde{m}_{0x}(x)}{\tilde{m}_0(x)}\right),
\]
namely,
\[
U_\infty(x,0,\mu) = \frac{\ii(\mu^2+1)(\tilde{\rho}_0-1+2\tilde{r}_{1,0})}{2(\mu^2-1)}\begin{pmatrix} 0 & 1 \\ -1 & 0 \end{pmatrix} - \frac{\ii\mu(\tilde{\rho}_0-1+2\tilde{r}_{1,0})}{\mu^2-1}\sigma_3,
\]
for smooth functions $\tilde{m}_0(x)$ and $\tilde{n}_0(x)$ such that $\tilde{m}_0(x)>0$ and $\tilde{n}_0(x)>0$, while $\tilde{m}_0(x)-1 \to 0$ and $\tilde{n}_0(x)-1 \to 0$ sufficiently rapidly as $x\to\infty$. Here, $(\tilde{m}_0(x),\tilde{n}_0(x))$ need not be the initial values of a solution of the 2mCH system.

\begin{figure}[htbp]
    \centering
    \begin{tikzpicture}[scale=1.7, >=stealth]
        \draw[->] (-2.2, 0) -- (2.2, 0) node[right] {$\mathrm{Re}\,\mu$};
        \draw[->] (0, -0.35) -- (0, 1.95) node[above] {$\mathrm{im}\,\mu$};

        \draw[blue, dashed, thick] (1, 0) arc (0:180:1);

        \fill[black] (-1, 0) circle (1.6pt) node[below=2pt] {$-1$};
        \fill[black] (1, 0) circle (1.6pt) node[below=2pt] {$1$};

        \fill[red] (0, 1) circle (2.2pt);
        \node[red, above right=2pt] at (0, 1) {$\mathrm{i}\ (b(\mathrm{i}) = 0)$};

        \fill[blue] (42:1) circle (1.6pt) node[above right=1pt] {$\mu_j$};
        \fill[blue] (138:1) circle (1.6pt) node[above left=1pt] {$-\bar{\mu}_j$};

        \node[blue, right] at (18:1.05) {$|\mu| = 1$};

        \node[right] at (0.4, 1.42) {$\mathcal{C}^+\colon a(\mu), b(\mu)\text{ analytic}$};
    \end{tikzpicture}
    \caption{Analyticity domain and singularity structure of the $x$-spectral functions $a(\mu)$ and $b(\mu)$ in $\mathcal{C}^+$: simple poles at $\mu = \pm 1$ (generic case $\gamma \neq 0$), simple zeros $\{\mu_j\}$ of $a(\mu)$ on the unit semicircle $|\mu| = 1$, and the spectral point $\mu = \mathrm{i}$.}
\label{fig:x_plane}
\end{figure}
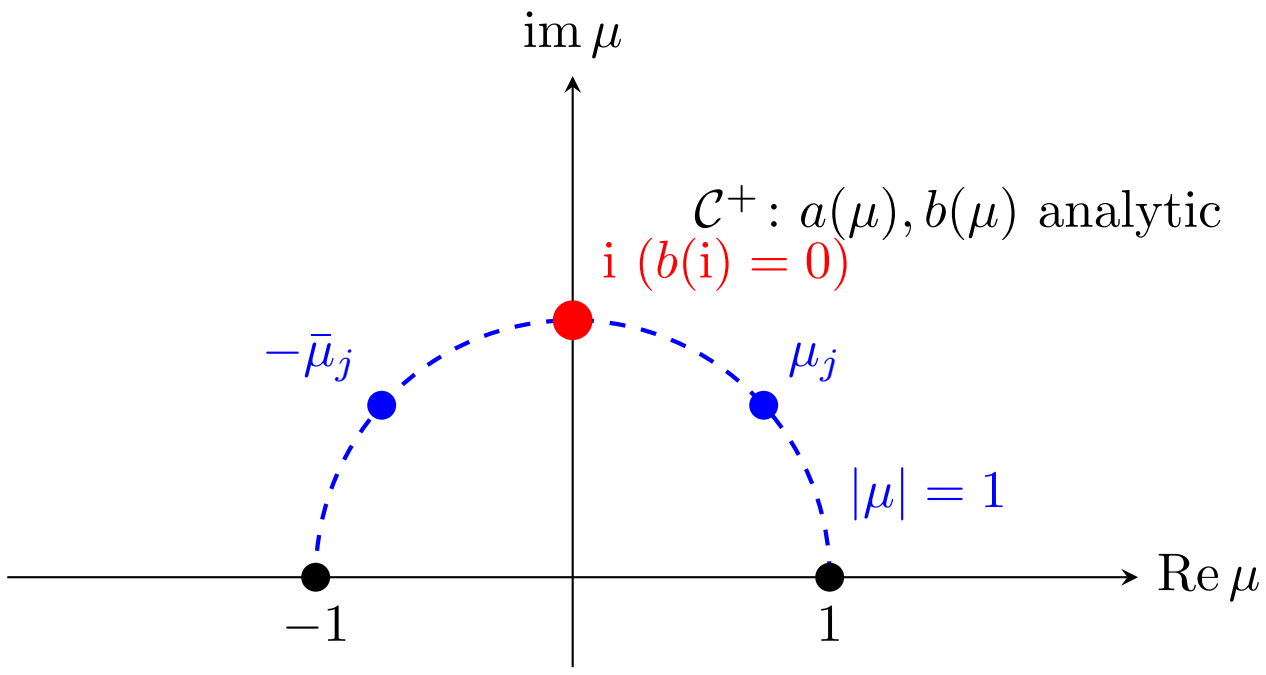

\begin{definition}
Given initial momentum data $\{\tilde{m}_0(x), \tilde{n}_0(x)\}$ satisfying the positivity and decay conditions above, the solution $\hat{\Phi}_{\infty 3}(x,0,\mu)$ of~\eqref{eq:3.1} defines the eigenfunctions associated with $\{\tilde{m}_0(x), \tilde{n}_0(x)\}$. Evaluating $\hat{\Phi}_{\infty 3}(x,0,\mu)$ at $x=0$ together with equation~\eqref{eq:2.20},
\[
s(\mu) = \hat{\Phi}_{\infty 3}(0,0,\mu) = \begin{pmatrix} a^*(\mu) & b(\mu) \\ b^*(\mu) & a(\mu) \end{pmatrix}, \qquad \mu\in\CC^+\,\ \RR\setminus\{\pm 1\},
\]
defines the corresponding spectral functions $a(\mu)$ and $b(\mu)$.
\end{definition}
The ensuing characteristics of the functions $a(\mu)$ and $b(\mu)$, summarized in Figure~\ref{fig:x_plane} and Proposition~\ref{prop:direct_x}, are established by examining the integral equation of Volterra type~\eqref{eq:3.1} together with the auxiliary integral equation near $\mu = \mathrm{i}$ given below.

\begin{proposition}\label{prop:direct_x}
The $x$-spectral functions $a(\mu)$ and $b(\mu)$ associated with $\{\tilde{m}_0(x),\tilde{n}_0(x)\}$ possess the following properties:
\begin{enumerate}
\item \emph{Analyticity and behavior:} $a(\mu)$ and $b(\mu)$ are analytic in $\CC^+$. Moreover, $a(0)=1$, $b(0)=0$, $a(\mu)=1+O(\frac{1}{\mu})$, and $b(\mu)=O(\frac{1}{\mu})$ as $\mu\to\infty$ in $\CC^+$.
\item \emph{Determinant relation}:
\[
a(\mu)a^*(\mu) - b(\mu)b^*(\mu) = 1, \qquad \mu\in\RR\setminus\{\pm 1\}.
\]
\item \emph{Symmetries} (for $\mu\in\CC^-\cup\RR\setminus\{\pm 1\}$):
\begin{subequations}\label{eq:3.2}
\begin{align}
\overline{a(\bar{\mu})} &= a(-\mu) = a\left(\frac{1}{\mu}\right), \label{eq:3.2a}\\
\overline{b(\bar{\mu})} &= -b(-\mu) = b\left(\frac{1}{\mu}\right). \label{eq:3.2b}
\end{align}
\end{subequations}
\item \emph{Behavior at $\mu=\pm 1$:}
\begin{align}
a(\mu) &= \gamma\frac{\ii}{2(\mu-1)} + O(1), & b(\mu) &= \gamma\frac{\ii}{2(\mu-1)} + O(1) \quad \text{as }\mu\to 1\text{ in }\CC^+, \label{eq:3.3}\\
a(\mu) &= \gamma\frac{\ii}{2(\mu+1)} + O(1), & b(\mu) &= -\gamma\frac{\ii}{2(\mu+1)} + O(1) \quad \text{as }\mu\to -1\text{ in }\CC^+, \label{eq:3.4}
\end{align}
with some constant $\gamma\in\RR$ (specifically, $\gamma := -2\ii\lim\limits_{\mu\to 1}(\mu-1)a(\mu)$).
\item \emph{Zeros of $a(\mu)$:} The zeros of $a(\mu)$ in $\CC^+$ are simple and lie on the unit circle $|\mu|=1$.
\item \emph{Behavior at $\mu=\ii$:} Denoting $\nu(0) := \int_0^\infty (\sqrt{\tilde{m}_0(\xi)\tilde{n}_0(\xi)}-1)\dd\xi$,
\begin{equation}\label{eq:3.7}
a(\ii) = \left(\frac{\tilde{m}_0(0)}{\tilde{n}_0(0)}\right)^{1/4}\ee^{-\frac{\nu(0)}{2}}, \qquad b(\ii) = 0.
\end{equation}
\end{enumerate}
\end{proposition}

\begin{remark}\label{rem:nongeneric_x}
The case $\gamma \neq 0$ is generic. In contrast, when the nongeneric condition $\gamma = 0$ holds, there exist constants $a_1, b_1 \in \mathcal{R}$ obeying $a_1^2 - b_1^2 = 1$ such that $b(\pm 1) = \pm b_1$ and $a(\pm 1) = a_1$. Consequently, applying \eqref{eq:2.19a} shows that when $\hat{\Phi}_{\infty j}$ is expanded at $\mu = \pm 1$ (cf.~\eqref{eq:2.11}), the corresponding coefficients $\alpha_2(x,t)$ and $\alpha_3(x,t)$ satisfy
\begin{equation}\label{eq:3.5}
    (a_1 - b_1)\alpha_2(x,t) = \alpha_3(x,t).
\end{equation}
\end{remark}

\subsection{Direct Spectral Map in the Temporal Variable}

Consider Equation~\eqref{eq:2.7} at $x=0$, written in terms of $\mu$:
\begin{equation}\label{eq:3.8}
\hat{\Phi}_{\infty 1}(0,t,\mu) = I - \int_t^T \ee^{\left(-\frac{\ii(\mu^2-1)}{4\mu}\int_t^\tau (\tilde{\rho}\tilde{\omega})(0,s)\dd s - \frac{2\ii\mu(\mu^2-1)}{(\mu^2+1)^2}(\tau-t)\right)\sighat}(V_\infty\hat{\Phi}_{\infty 1})(0,\tau,\mu)\dd\tau,
\end{equation}
with $V_\infty(0,\tau,\mu)$ given by~\eqref{eq:2.4b}, where $\tilde{u},\tilde{u}_x,\tilde{u}_{xx}$ and $\tilde{v},\tilde{v}_x,\tilde{v}_{xx}$ are replaced by smooth boundary functions $v_0(t), v_1(t), v_2(t)$ and $w_0(t), w_1(t), w_2(t)$, respectively. The boundary momenta satisfy

\[
m_0(t) := v_0(t) - v_2(t) + 1 > 0, \qquad n_0(t) := w_0(t) - w_2(t) + 1 > 0 \qquad \text{for all }0\le t\le T,
\]
and $\omega_0(t) := (v_0(t)-v_1(t)+1)(w_0(t)+w_1(t)+1) - 1 \le 0$.

\begin{remark}\label{rem:t_r1}
Note that in~\eqref{eq:2.4b} evaluated at $x=0$, the quantity $\tilde{r}_1(0,\tau) = \frac{1}{4}\bigl(\frac{\tilde{n}_x}{\tilde{n}}-\frac{\tilde{m}_x}{\tilde{m}}\bigr)\big|_{x=0}$ appears exclusively through its product with $\tilde{\omega}(0,\tau)$. Using the identity $G_t G^{-1} = -\tilde{\omega}\tilde{r}_1\sigma_3 = \frac{1}{4}\bigl(\frac{\tilde{n}_t}{\tilde{n}}-\frac{\tilde{m}_t}{\tilde{m}}\bigr)\sigma_3$ derived in Section~2.1, we obtain
\[
2\tilde{r}_1(0,\tau)\tilde{\omega}(0,\tau) = \frac{1}{2}\left(\frac{m_{0t}(\tau)}{m_0(\tau)} - \frac{n_{0t}(\tau)}{n_0(\tau)}\right).
\]
Consequently, $V_\infty(0,\tau,\mu)$ in~\eqref{eq:3.8} is expressed entirely in terms of $\{v_j(\tau), w_j(\tau)\}_{j=0}^2$, without involving any higher $x$-derivatives $\tilde{u}_{xxx}(0,\tau)$ or $\tilde{v}_{xxx}(0,\tau)$:
\begin{align*}
V_\infty(0,\tau,\mu) &= \frac{1}{2\sqrt{1-\lambda^2}}\left(\lambda\Bigl(\omega_0(\rho_0-1)+\frac{1}{2}\Bigl(\frac{m_{0t}}{m_0}-\frac{n_{0t}}{n_0}\Bigr)\Bigr) + \frac{2u_{+,0}}{\lambda}\right)\begin{pmatrix} 0 & -1 \\ 1 & 0 \end{pmatrix} \\
&\quad + \frac{u_{-,0}}{\lambda}\begin{pmatrix} 0 & 1 \\ 1 & 0 \end{pmatrix} - \frac{1}{\sqrt{1-\lambda^2}}\left(u_{+,0} + \frac{1}{2}\omega_0(\rho_0-1) + \frac{1}{4}\Bigl(\frac{m_{0t}}{m_0}-\frac{n_{0t}}{n_0}\Bigr)\right)\sigma_3,
\end{align*}
where $\rho_0 := \sqrt{m_0 n_0}$, and
\begin{align*}
&u_{+,0} := \frac{1}{2}\bigl((v_0-v_1+1)\sqrt{\frac{n_0}{m_0}} + (w_0+w_1+1)\sqrt{\frac{m_0}{n_0}}\bigr)-1,\\
&u_{-,0} := \frac{1}{2}\bigl((w_0+w_1+1)\sqrt{\frac{m_0}{n_0}} - (v_0-v_1+1)\sqrt{\frac{n_0}{m_0}}\bigr).
\end{align*}
\end{remark}

\begin{definition}
Given smooth boundary data $\{v_j(t), w_j(t)\}_{j=0}^2$ satisfying $m_0(t)>0$, $n_0(t)>0$, and $\omega_0(t)\le 0$, the solution $\hat{\Phi}_{\infty 1}(0,t,\mu)$ of~\eqref{eq:3.8} defines the eigenfunctions associated with $\{v_j(t), w_j(t)\}_{j=0}^2$. Furthermore, evaluating $\hat{\Phi}_{\infty 1}(0,t,\mu)$ at $t=0$ together with equation~\eqref{eq:2.21},
\[
S(\mu) = \hat{\Phi}_{\infty 1}(0,0,\mu) = \begin{pmatrix} A^*(\mu) & B(\mu) \\ B^*(\mu) & A(\mu) \end{pmatrix},
\]
defines the associated spectral quantities $A(\mu)$ and $B(\mu)$.
\end{definition}

In this setting, the functions $\{v_j(t), w_j(t)\}_{j=0}^2$ need not arise as the boundary data of a solution to the 2mCH system; however, whenever $\omega_0(t) \equiv 0$ for all $t \in [T_1, T_2]$, we stipulate that
\begin{align*}
&m_{0t}(t) + \bigl(m_0(t)(w_0(t)+w_1(t)+1) - n_0(t)(v_0(t)-v_1(t)+1)\bigr)m_0(t) \equiv 0, \\
&n_{0t}(t) + \bigl(m_0(t)(w_0(t)+w_1(t)+1) - n_0(t)(v_0(t)-v_1(t)+1)\bigr)n_0(t) \equiv 0,
\end{align*}
which implies $\frac{m_{0t}}{m_0} - \frac{n_{0t}}{n_0} \equiv 0$ and is consistent with the 2mCH system with $\tilde{\omega}\equiv 0$, reducing to $v_{0t}-v_{2t}+2v_1(v_0-v_2+1)^2\equiv 0$ when $w_j\equiv v_j$.

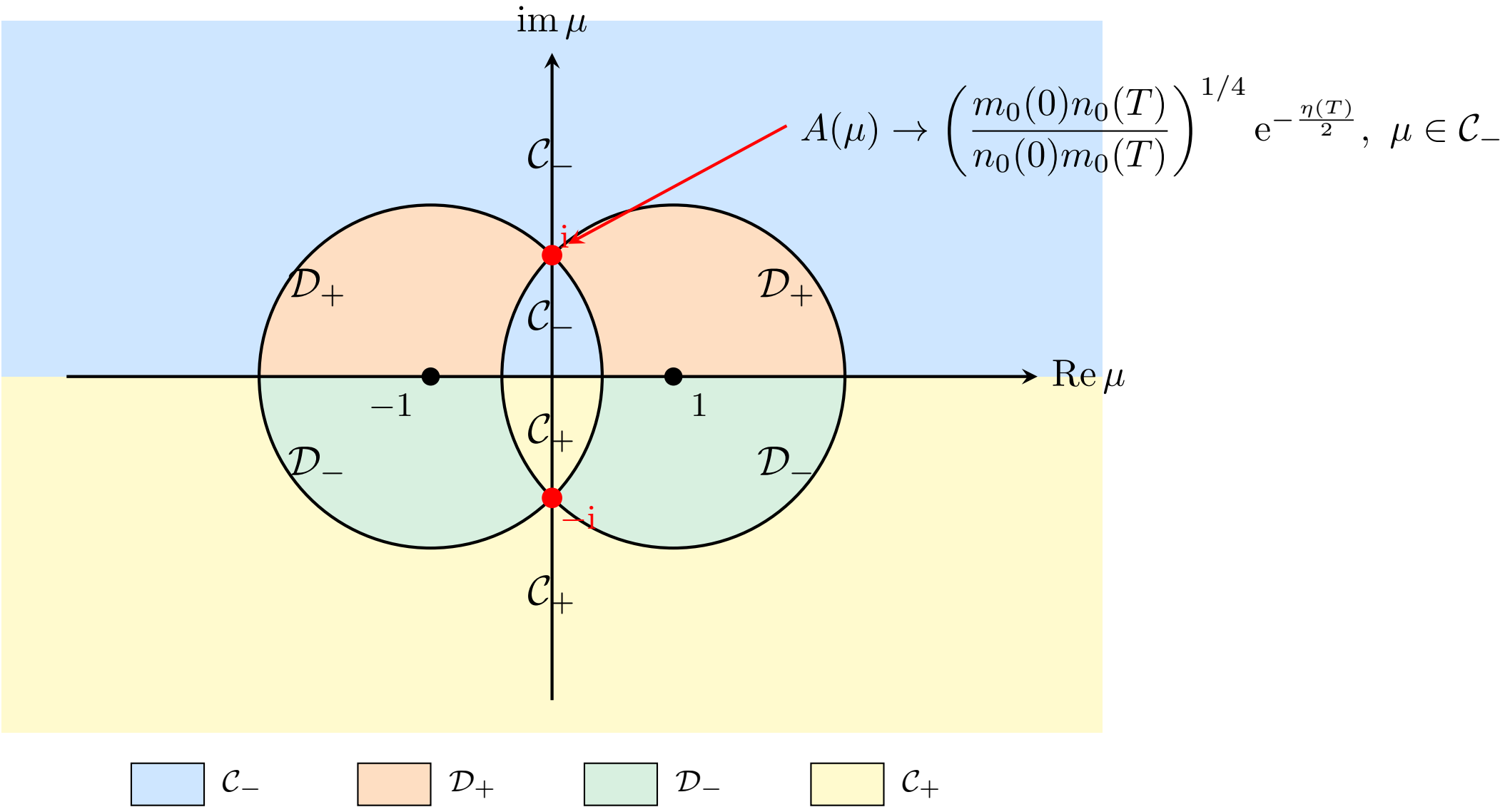
\begin{figure}[htbp]
\centering
\begin{tikzpicture}[scale=1.5, >=stealth]
  \definecolor{colorCm}{RGB}{206, 230, 255} 
  \definecolor{colorDp}{RGB}{254, 222, 194} 
  \definecolor{colorDm}{RGB}{216, 240, 224} 
  \definecolor{colorCp}{RGB}{255, 250, 206} 

  \fill[colorCm] (-3.4,0) rectangle (3.4,2.2);
  \fill[colorCp] (-3.4,-2.2) rectangle (3.4,0);

  \begin{scope}
    \clip (-3.4,0) rectangle (3.4,2.2);
    \clip (-0.75,0) circle (1.06);
    \fill[colorDp] (-3.4,0) rectangle (3.4,2.2);
    \fill[colorCm] (0.75,0) circle (1.06); 
  \end{scope}
  \begin{scope}
    \clip (-3.4,0) rectangle (3.4,2.2);
    \clip (0.75,0) circle (1.06);
    \fill[colorDp] (-3.4,0) rectangle (3.4,2.2);
    \fill[colorCm] (-0.75,0) circle (1.06); 
  \end{scope}

  \begin{scope}
    \clip (-3.4,-2.2) rectangle (3.4,0);
    \clip (-0.75,0) circle (1.06);
    \fill[colorDm] (-3.4,-2.2) rectangle (3.4,0);
    \fill[colorCp] (0.75,0) circle (1.06); 
  \end{scope}
  \begin{scope}
    \clip (-3.4,-2.2) rectangle (3.4,0);
    \clip (0.75,0) circle (1.06);
    \fill[colorDm] (-3.4,-2.2) rectangle (3.4,0);
    \fill[colorCp] (-0.75,0) circle (1.06); 
  \end{scope}

  \draw[thick] (-0.75,0) circle (1.06);
  \draw[thick] (0.75,0) circle (1.06);

  \draw[thick, ->] (-3.0,0) -- (3.0,0) node[right, font=\normalsize] {$\operatorname{Re}\mu$};
  \draw[thick, ->] (0,-2.0) -- (0,2.0) node[above, font=\normalsize] {$\operatorname{im}\mu$};

  \fill[black] (0.75,0) circle (1.6pt) node[below right=1pt, font=\small] {$1$};
  \fill[black] (-0.75,0) circle (1.6pt) node[below left=1pt, font=\small] {$-1$};
  \fill[red] (0, 0.75) circle (1.8pt) node[above right=-1.5pt, font=\small, text=red] {$\ii$};
  \fill[red] (0,-0.75) circle (1.8pt) node[below right=-1.5pt, font=\small, text=red] {$-\ii$};

  \node[font=\large] at (0, 1.35) {$\mathcal{C}_-$};
  \node[font=\large] at (0, 0.35) {$\mathcal{C}_-$};
  \node[font=\large] at (1.45, 0.55) {$\mathcal{D}_+$};
  \node[font=\large] at (-1.45, 0.55) {$\mathcal{D}_+$};

  \node[font=\large] at (0,-1.35) {$\mathcal{C}_+$};
  \node[font=\large] at (0,-0.35) {$\mathcal{C}_+$};
  \node[font=\large] at (1.45,-0.55) {$\mathcal{D}_-$};
  \node[font=\large] at (-1.45,-0.55) {$\mathcal{D}_-$};

  \draw[thick, red, ->] (1.45, 1.55) -- (0.1, 0.82);
  \node[right, font=\normalsize] at (1.45, 1.55) {$A(\mu) \to \left(\dfrac{m_0(0)n_0(T)}{n_0(0)m_0(T)}\right)^{1/4}\ee^{-\frac{\eta(T)}{2}}, \ \mu\in\mathcal{C}_-$};

  \begin{scope}[yshift=-2.65cm, xshift=-2.6cm]
    \fill[colorCm, draw=black] (0,0) rectangle (0.45,0.26);
    \node[right, font=\footnotesize] at (0.48,0.13) {$\mathcal{C}_-$};

    \fill[colorDp, draw=black] (1.4,0) rectangle (1.85,0.26);
    \node[right, font=\footnotesize] at (1.88,0.13) {$\mathcal{D}_+$};

    \fill[colorDm, draw=black] (2.8,0) rectangle (3.25,0.26);
    \node[right, font=\footnotesize] at (3.28,0.13) {$\mathcal{D}_-$};

    \fill[colorCp, draw=black] (4.2,0) rectangle (4.65,0.26);
    \node[right, font=\footnotesize] at (4.68,0.13) {$\mathcal{C}_+$};
  \end{scope}
\end{tikzpicture}
\caption{Domains $\cC_\pm, \DD_\pm$ and singularities at $\mu=\pm 1,\pm\ii$ for the $t$-spectral functions $A(\mu)$ and $B(\mu)$ in the case $\omega_0(t)\le 0$.}
\label{fig:t_plane}
\end{figure}

Note that the properties of the spectral functions $A(\mu)$ and $B(\mu)$ depend on the sign of $\tilde{\omega}(0,t)$; recall that we consider the case $\tilde{\omega}(0,t)\le 0$ (see Figure~\ref{fig:t_plane}). In this case, $A(\mu)$ and $B(\mu)$ satisfy the following properties:

\begin{proposition}\label{prop:direct_t}
The $t$-spectral functions $A(\mu)$ and $B(\mu)$ associated with $\{v_j(t), w_j(t)\}_{j=0}^2$ possess the following properties:
\begin{enumerate}
\item \emph{Analyticity and behavior:} $A(\mu)$ and $B(\mu)$ are analytic in $\CC\setminus\{\pm 1,\pm\ii\}$. Moreover, $A(0)=1$, $B(0)=0$, $A(\mu)=1+O(\frac{1}{\mu})$, and $B(\mu)=O(\frac{1}{\mu})$ as $\mu\to\infty$ in $\CC^+$.
\item \emph{Determinant relation:}
\[
A(\mu)A^*(\mu) - B(\mu)B^*(\mu) = 1.
\]
\item \emph{Symmetries:}
\begin{subequations}\label{eq:3.9}
\begin{align}
\overline{A(\bar{\mu})} &= A(-\mu) = A\left(\frac{1}{\mu}\right), \label{eq:3.9a}\\
\overline{B(\bar{\mu})} &= -B(-\mu) = B\left(\frac{1}{\mu}\right). \label{eq:3.9b}
\end{align}
\end{subequations}
\item \emph{Behavior at $\mu=\pm 1$:}
\begin{align}
A(\mu) &= \Gamma\frac{\ii}{2(\mu-1)} + O(1), & B(\mu) &= \Gamma\frac{\ii}{2(\mu-1)} + O(1) \quad \text{as }\mu\to 1\text{ in }\CC^-, \label{eq:3.10}\\
A(\mu) &= \Gamma\frac{\ii}{2(\mu+1)} + O(1), & B(\mu) &= -\Gamma\frac{\ii}{2(\mu+1)} + O(1) \quad \text{as }\mu\to -1\text{ in }\CC^-, \label{eq:3.11}
\end{align}
with some constant $\Gamma := -2\ii\lim\limits_{\mu\to 1}(\mu-1)A(\mu)\in\RR$.
\item \emph{Behavior at $\mu=\ii$:} Denoting $\eta(T) := -\int_0^T \sqrt{m_0(\tau)n_0(\tau)}\,\omega_0(\tau)\dd\tau$,
\begin{equation}\label{eq:3.14}
A(\mu) = \left(\frac{m_0(0)n_0(T)}{n_0(0)m_0(T)}\right)^{1/4}\ee^{-\frac{1}{2}\eta(T)} + O(\mu-\ii), \qquad B(\mu) = O(\mu-\ii), \qquad \mu\to\ii,\ \mu\in\cC_-.
\end{equation}
\end{enumerate}
\end{proposition}

\begin{remark}\label{rem:nongeneric_t}
The case $\Gamma \neq 0$ is generic. In contrast, under the nongeneric condition $\Gamma = 0$, one has $B(\pm 1) = \pm B_1$ and $A(\pm 1) = A_1$ for some constants $A_1, B_1 \in \mathcal{R}$ fulfilling $A_1^2 - B_1^2 = 1$. Therefore, by virtue of \eqref{eq:2.19b}, the expansion coefficients $\alpha_2(x,t)$ and $\alpha_1(x,t)$ of $\hat{\Phi}_{\infty j}$ at $\mu = \pm 1$ satisfy
\begin{equation}\label{eq:3.12}
    (A_1 - B_1)\alpha_2(x,t) = \alpha_1(x,t).
\end{equation}
\end{remark}

\section{Inverse Scattering Transforms}

Next, we formulate the inverse spectral maps for the 2mCH system. Specifically, their definitions rely on the solutions to the relevant RH problems, with jump matrices formed out of the spectral pairs $\{a(\mu), b(\mu)\}$ and $\{A(\mu), B(\mu)\}$ examined within Section 3.

\subsection{Inverse Map for the Spatial Problem}
Consider now the inverse $x$-spectral map
\[
\{a(\mu), b(\mu)\} \longrightarrow \{\tilde{m}_0(x), \tilde{n}_0(x)\} \longrightarrow \{\tilde{u}_0(x), \tilde{v}_0(x)\}
\]
is formulated via the solution to an RH problem with a jump matrix specified by $b(\mu)$ and $a(\mu)$. Deriving this RH problem relies on the connection linking $\hat{\Phi}_{\infty 3}(x,0,\mu)$ and $\hat{\Phi}_{\infty 2}(x,0,\mu)$ within the context of the forward problem.

Let us define a matrix-valued function $M^{(x)}(x,\mu)$ with $\det M^{(x)}\equiv 1$ as follows:
\begin{equation}\label{eq:4.1}
M^{(x)}(x,\mu) = \begin{cases}
\left(\dfrac{\hat{\Phi}_{\infty 2}^{(1)}(x,0,\mu)}{a(\mu)}, \ \hat{\Phi}_{\infty 3}^{(2)}(x,0,\mu)\right), & \mu\in\CC^+, \\[10pt]
\left(\hat{\Phi}_{\infty 3}^{(1)}(x,0,\mu), \ \dfrac{\hat{\Phi}_{\infty 2}^{(2)}(x,0,\mu)}{a^*(\mu)}\right), & \mu\in\CC^-,
\end{cases}
\end{equation}
where $\hat{\Phi}_{\infty 2}(x,0,\mu)$ and $\hat{\Phi}_{\infty 3}(x,0,\mu)$ in \eqref{eq:4.1} are to be understood as determined by (2.8) and (2.9) for $t=0$, in which $\tilde{\rho}(x,0)$ and $\tilde{r}_1(x,0)$ in $U_\infty(x,0,\mu)$ are replaced by $\tilde{\rho}_0(x) = \sqrt{\tilde{m}_0(x)\tilde{n}_0(x)}$ and $\tilde{r}_{1,0}(x) = \frac{1}{4}\bigl(\frac{\tilde{n}_{0x}(x)}{\tilde{n}_0(x)}-\frac{\tilde{m}_{0x}(x)}{\tilde{m}_0(x)}\bigr)$.
Accordingly, $M^{(x)}(x,\mu)$ exhibits the characteristics listed below:
\begin{enumerate}
\item \emph{Jump relation:}
\begin{equation}\label{eq:4.2a}
M_-^{(x)}(x,\mu) = M_+^{(x)}(x,\mu)J(x,\mu), \qquad \mu\in\RR\setminus\{\pm 1\},
\end{equation}
where
\begin{equation}\label{eq:4.2b}
J(x,\mu) = \ee^{-\hat{p}(x,0,\mu)\sigma_3}J_0(\mu)\ee^{\hat{p}(x,0,\mu)\sigma_3}
\end{equation}
with $\hat{p}(x,0,\mu) = \frac{\ii(\mu^2-1)}{4\mu}\int_0^x \tilde{\rho}_0(\xi)\dd\xi$ and
\begin{equation}\label{eq:4.2c}
J_0(\mu) = \begin{pmatrix} 1 & -r(\mu) \\ r^*(\mu) & 1-r(\mu)r^*(\mu) \end{pmatrix}, \qquad r(\mu) := \frac{b(\mu)}{a^*(\mu)}.
\end{equation}
\item $\det M^{(x)}(x,\mu) \equiv 1$.
\item \emph{Behavior at $\infty$:}
\begin{equation}\label{eq:4.3}
M^{(x)}(x,\mu) = I + \frac{1}{\mu}\begin{pmatrix} \zeta_1(x) & \eta_2(x) \\ \eta_1(x) & -\zeta_2(x) \end{pmatrix} + O\left(\frac{1}{\mu^2}\right), \qquad \mu\to\infty,
\end{equation}
where, $\eta_1(x) = \eta_2(x) = 1 - \frac{1}{\tilde{\rho}_0(x) + 2\tilde{r}_{1,0}(x)}$.
\item \emph{Behavior at $\pm 1$:}
\begin{equation}\label{eq:4.4}
M^{(x)}(x,\mu) = \begin{cases}
\dfrac{\ii\alpha_+(x)}{2(\mu-1)}\begin{pmatrix} -c & 1 \\ -c & 1 \end{pmatrix} + O(1), & \mu\to 1, \ \im\mu > 0, \\[10pt]
-\dfrac{\ii\alpha_+(x)}{2(\mu+1)}\begin{pmatrix} c & 1 \\ -c & -1 \end{pmatrix} + O(1), & \mu\to -1, \ \im\mu > 0,
\end{cases}
\end{equation}
with some $\alpha_+(x)\in\RR$ and
\begin{equation}\label{eq:4.5}
c := \begin{cases}
0, & \text{if }\gamma\neq 0, \\[6pt]
\dfrac{a_1+b_1}{a_1}, & \text{if }\gamma = 0,
\end{cases}
\end{equation}
where $a_1 = a(1)$, $b_1 = b(1)$, and $\gamma := -2\ii\lim\limits_{\mu\to 1}(\mu-1)a(\mu)$.
\item \emph{Symmetry properties:}
\begin{equation}\label{eq:4.6}
M^{(x)}(\bar{\mu}) = \sigma_1\overline{M^{(x)}(\mu)}\sigma_1, \qquad
M^{(x)}(-\mu) = \sigma_2 M^{(x)}(\mu)\sigma_2, \qquad
M^{(x)}(\mu^{-1}) = \sigma_1 M^{(x)}(\mu)\sigma_1.
\end{equation}
\item \emph{Residue properties:} Let $\{\mu_j\}_{j=1}^N \subset \CC^+$ be the zeros of $a(\mu)$. Then
\begin{align}
\Res_{\mu_j} M^{(x)(1)}(x,\mu) &= \frac{\ee^{2\hat{p}(x,0,\mu_j)}}{\dot{a}(\mu_j)b(\mu_j)}M^{(x)(2)}(x,\mu_j), \label{eq:4.7}\\
\Res_{\bar{\mu}_j} M^{(x)(2)}(x,\mu) &= \frac{\ee^{-2\hat{p}(x,0,\bar{\mu}_j)}}{\dot{a}^*(\bar{\mu}_j)b^*(\bar{\mu}_j)}M^{(x)(1)}(x,\bar{\mu}_j). \label{eq:4.8}
\end{align}
\item \emph{Behavior at $\mu=\ii$:}
\begin{align}\label{eq:4.9}
M^{(x)}(x,\mu) &= \begin{pmatrix} \left(\dfrac{\tilde{m}_0(x)}{\tilde{n}_0(x)}\right)^{1/4} & 0 \\[8pt] 0 & \left(\dfrac{\tilde{n}_0(x)}{\tilde{m}_0(x)}\right)^{1/4} \end{pmatrix}\ee^{-\frac{1}{2}\left(\int_0^x(\tilde{\rho}_0(\xi)-1)\dd\xi - \nu(0)\right)\sigma_3} \nonumber\\
&\quad + \frac{\mu-\ii}{2}\begin{pmatrix} \gamma_1(x) & a_2(x) \\ a_3(x) & \gamma_2(x) \end{pmatrix} + O((\mu-\ii)^2),
\end{align}
where $a_2(x) = -\left(\frac{\tilde{m}_0(x)}{\tilde{n}_0(x)}\right)^{1/4}\ee^{\frac{1}{2}\left(\int_0^x(\tilde{\rho}_0-1)\dd\xi-\nu(0)\right)}\int_x^\infty \ee^{x-\xi}(\tilde{m}_0(\xi)-1)\dd\xi$.
\end{enumerate}
Taken together, the preceding features of $M^{(x)}$ constitute a family of matrix RH problems indexed by the parameter $x$. Nevertheless, the jump matrix depends on $\hat{p}(x,0,\mu) = \frac{\mathrm{i}}{4}(\mu - \mu^{-1}) \int_0^x \tilde{\rho}_0(\xi)\,\mathrm{d}\xi$, since it incorporates the unknown potential $\tilde{\rho}_0(x)$. This motivates a change of the spatial coordinate via
\begin{equation}
    \int_0^x \tilde{\rho}_0(\xi)\,\mathrm{d}\xi = \int_0^x \bigl(\tilde{m}_0(\xi)\tilde{n}_0(\xi)\bigr)^{1/2}\,\mathrm{d}\xi =: y(x), \label{4.12}
\end{equation}
whereby the RH problem acquires an explicit parametric dependence on $y$:

\medskip
\noindent\textbf{The RH problem $\mathbf{RH}^{(x)}$:} Let $a(\mu)$ and $b(\mu)$ be prescribed for $\mu \in \mathcal{C}^+$, and suppose $\{\mu_j\}_{j=1}^N \subset \mathcal{C}^+$ represents a collection of simple zeros lying on the unit circle (i.e., $|\mu_j| = 1$). We aim to determine a $2 \times 2$ matrix-valued function $\hat{M}^{(x)}(y, \mu)$ that is piecewise meromorphic and obeys the following requirements:
\begin{enumerate}
\item \emph{Jump relation:}
\begin{equation}\label{eq:4.11a}
\hat{M}_-^{(x)}(y,\mu) = \hat{M}_+^{(x)}(y,\mu)\hat{J}(y,\mu), \qquad \mu\in\RR\setminus\{\pm 1\},
\end{equation}
where
\begin{equation}\label{eq:4.11b}
\hat{J}(y,\mu) = \ee^{-\hat{\tilde{p}}(y,0,\mu)\sigma_3}J_0(\mu)\ee^{\hat{\tilde{p}}(y,0,\mu)\sigma_3}, \qquad \hat{p}(y,0,\mu) := \frac{\ii(\mu^2-1)}{4\mu}y,
\end{equation}
and $J_0(\mu)$ is defined in \eqref{eq:4.2c}.
\item \emph{Behavior at $\infty$:}
\begin{equation}\label{eq:4.12}
\hat{M}^{(x)}(y,\mu) = I + O\left(\frac{1}{\mu}\right), \qquad \mu\to\infty.
\end{equation}
\item \emph{Behavior at $\pm 1$:}
\begin{equation}\label{eq:4.13}
\hat{M}^{(x)}(y,\mu) = \begin{cases}
\dfrac{\ii\hat{\alpha}_+(y)}{2(\mu-1)}\begin{pmatrix} -c & 1 \\ -c & 1 \end{pmatrix} + O(1), & \mu\to 1,\ \im\mu > 0, \\[10pt]
-\dfrac{\ii\hat{\alpha}_+(y)}{2(\mu+1)}\begin{pmatrix} c & 1 \\ -c & -1 \end{pmatrix} + O(1), & \mu\to -1,\ \im\mu > 0,
\end{cases}
\end{equation}
with some $\hat{\alpha}_+(y)\in\RR$, where $c$ is as in \eqref{eq:4.5}.
\item \emph{Symmetry conditions:}
\begin{equation}\label{eq:4.14}
\hat{M}^{(x)}(\bar{\mu}) = \sigma_1\overline{\hat{M}^{(x)}(\mu)}\sigma_1, \qquad
\hat{M}^{(x)}(-\mu) = \sigma_2\hat{M}^{(x)}(\mu)\sigma_2, \qquad
\hat{M}^{(x)}(\mu^{-1}) = \sigma_1\hat{M}^{(x)}(\mu)\sigma_1.
\end{equation}
\item \emph{Residue conditions: for $j=1,\dots,N$,}
\begin{align}
\Res_{\mu_j} \hat{M}^{(x)(1)}(y,\mu) &= \frac{\ee^{2\hat{\tilde{p}}(y,0,\mu_j)}}{\dot{a}(\mu_j)b(\mu_j)}\hat{M}^{(x)(2)}(y,\mu_j), \label{eq:4.15}\\
\Res_{\bar{\mu}_j} \hat{M}^{(x)(2)}(y,\mu) &= \frac{\ee^{-2\hat{\tilde{p}}(y,0,\bar{\mu}_j)}}{\dot{a}^*(\bar{\mu}_j)b^*(\bar{\mu}_j)}\hat{M}^{(x)(1)}(y,\bar{\mu}_j). \label{eq:4.16}
\end{align}
\end{enumerate}

\begin{proposition}\label{prop:uniqueness_x}
\begin{enumerate}
\item The matrix function $\hat{M}^{(x)}$ possesses unit determinant identically, namely, $\det \hat{M}^{(x)} \equiv 1$.
\item Whenever the RH problem~\eqref{eq:4.11a}--\eqref{eq:4.16} admits a solution, that solution is necessarily unique.
\end{enumerate}
\end{proposition}

The uniqueness of the solution of the RH problem $\mathbf{RH}^{(x)}$ justifies the following procedure for the inverse mapping $\{a(\mu), b(\mu)\} \longrightarrow \{\tilde{m}_0(x), \tilde{n}_0(x)\} \longrightarrow \{\tilde{u}_0(x), \tilde{v}_0(x)\}$:

\medskip
\noindent\textbf{Step 1.} Starting from the given data $a(\mu)$ and $b(\mu)$, formulate the corresponding RH problem $\mathbf{RH}^{(x)}$;\\
\textbf{Step 2.} Determine the solution of $\mathbf{RH}^{(x)}$ established in Step~1;\\
\textbf{Step 3.} Expand the obtained solution $\hat{M}^{(x)}(y, \mu)$ asymptotically in the limit $\mu \to \infty$:
\[
\hat{M}^{(x)}(y,\mu) = I + \frac{1}{\mu}\begin{pmatrix} \hat{\zeta}_1(y) & \hat{\eta}_2(y) \\ \hat{\eta}_1(y) & -\hat{\zeta}_2(y) \end{pmatrix} + O\left(\frac{1}{\mu^2}\right), \qquad \mu\to\infty,
\]
and at $\mu=\ii$:
\begin{equation}\label{eq:4.17}
\hat{M}^{(x)}(y,\mu) = \begin{pmatrix} \hat{a}(y) & 0 \\ 0 & \hat{a}^{-1}(y) \end{pmatrix} + O(\mu-\ii).
\end{equation}
\textbf{Step 4.} Comparing \eqref{eq:4.9} and \eqref{eq:4.17}, we identify $\hat{a}(y) = \bigl(\frac{\hat{\tilde{m}}_0(y)}{\hat{\tilde{n}}_0(y)}\bigr)^{1/4}\ee^{-\frac{1}{2}(y - x(y) - \nu(0))}$. Taking its logarithmic derivative with respect to $y$, and using $\frac{\dd x}{\dd y} = \hat{\tilde{\rho}}_0(y)^{-1}$ together with $\hat{\eta}_2(y) = 1 - \frac{1}{\hat{\tilde{\rho}}_0(y) + 2\hat{\tilde{r}}_{1,0}(y)}$, we obtain a closed decoupled system for $\hat{\tilde{m}}_0(y)$ and $\hat{\tilde{n}}_0(y)$:
\begin{subequations}\label{eq:4.18}
\begin{align}
\hat{\tilde{m}}_0(y) &= \frac{1}{1-\hat{\eta}_2(y)}\left(1 + 2\frac{\dd}{\dd y}\ln\hat{a}(y)\right)^{-1}, \label{eq:4.18a}\\[6pt]
\hat{\tilde{n}}_0(y) &= \frac{1}{1-\hat{\eta}_2(y)}\left(1 - 2\frac{\dd}{\dd y}\ln\hat{a}(y)\right)^{-1}, \label{eq:4.18b}
\end{align}
\end{subequations}
and the change of variable $x = x(y)$ is given by
\begin{equation}\label{eq:4.18c}
x(y) = \int_0^y \frac{1}{\sqrt{\hat{\tilde{m}}_0(\xi)\hat{\tilde{n}}_0(\xi)}}\dd\xi.
\end{equation}
Finally, having $\tilde{m}_0(x) = \hat{\tilde{m}}_0(y(x))$ and $\tilde{n}_0(x) = \hat{\tilde{n}}_0(y(x))$, we reconstruct $\tilde{u}_0(x)$ and $\tilde{v}_0(x)$ by the Green formula:
\begin{subequations}\label{eq:4.19}
\begin{align}
\tilde{u}_0(x) &= \frac{1}{2}\left\{\int_0^x \ee^{y-x}(\tilde{m}_0(y)-1)\dd y + \int_x^\infty \ee^{x-y}(\tilde{m}_0(y)-1)\dd y\right\} \nonumber\\
&\quad + \ee^{-x}\left\{\tilde{u}_0(0) - \frac{1}{2}\int_0^\infty \ee^{-y}(\tilde{m}_0(y)-1)\dd y\right\}, \label{eq:4.19a}\\[6pt]
\tilde{v}_0(x) &= \frac{1}{2}\left\{\int_0^x \ee^{y-x}(\tilde{n}_0(y)-1)\dd y + \int_x^\infty \ee^{x-y}(\tilde{n}_0(y)-1)\dd y\right\} \nonumber\\
&\quad + \ee^{-x}\left\{\tilde{v}_0(0) - \frac{1}{2}\int_0^\infty \ee^{-y}(\tilde{n}_0(y)-1)\dd y\right\}. \label{eq:4.19b}
\end{align}
\end{subequations}

\subsection{Inverse Map for the Temporal Problem}
By formulating a RH problem whose jump matrix is built from $A(\mu)$ and $B(\mu)$, we characterize the $t$-spectral inverse transformation
\[
\{A(\mu), B(\mu)\} \longrightarrow \{v_j(t), w_j(t)\}_{j=0}^2
\]
directly in terms of its solution. This formulation relies on the identities connecting $\hat{\Phi}_{\infty 1}(0, t, \mu)$, $\hat{\Phi}_{\infty 2}(0, t, \mu)$, $\hat{\Phi}_{01}(0, t, \mu)$, and $\hat{\Phi}_{02}(0, t, \mu)$ established in Section~2.

Choose a positive parameter $\epsilon$ small enough such that the closed disks $\{|\mu \pm \mathrm{i}| \le \epsilon\}$ contain no zeros of either $A(\mu)$ or $A^*(\mu)$. Once $S(\mu)$ is determined, $\eta(T)$ can be deduced by examining the limiting behavior of $A(\mu)$ as $\mu \to \mathrm{i}$ within $\mathcal{C}_-$. Therefore, $\tilde{A}(\mu)$ and $\tilde{B}(\mu)$ are completely specified by $A(\mu)$ and $B(\mu)$ through~\eqref{eq:2.29}.

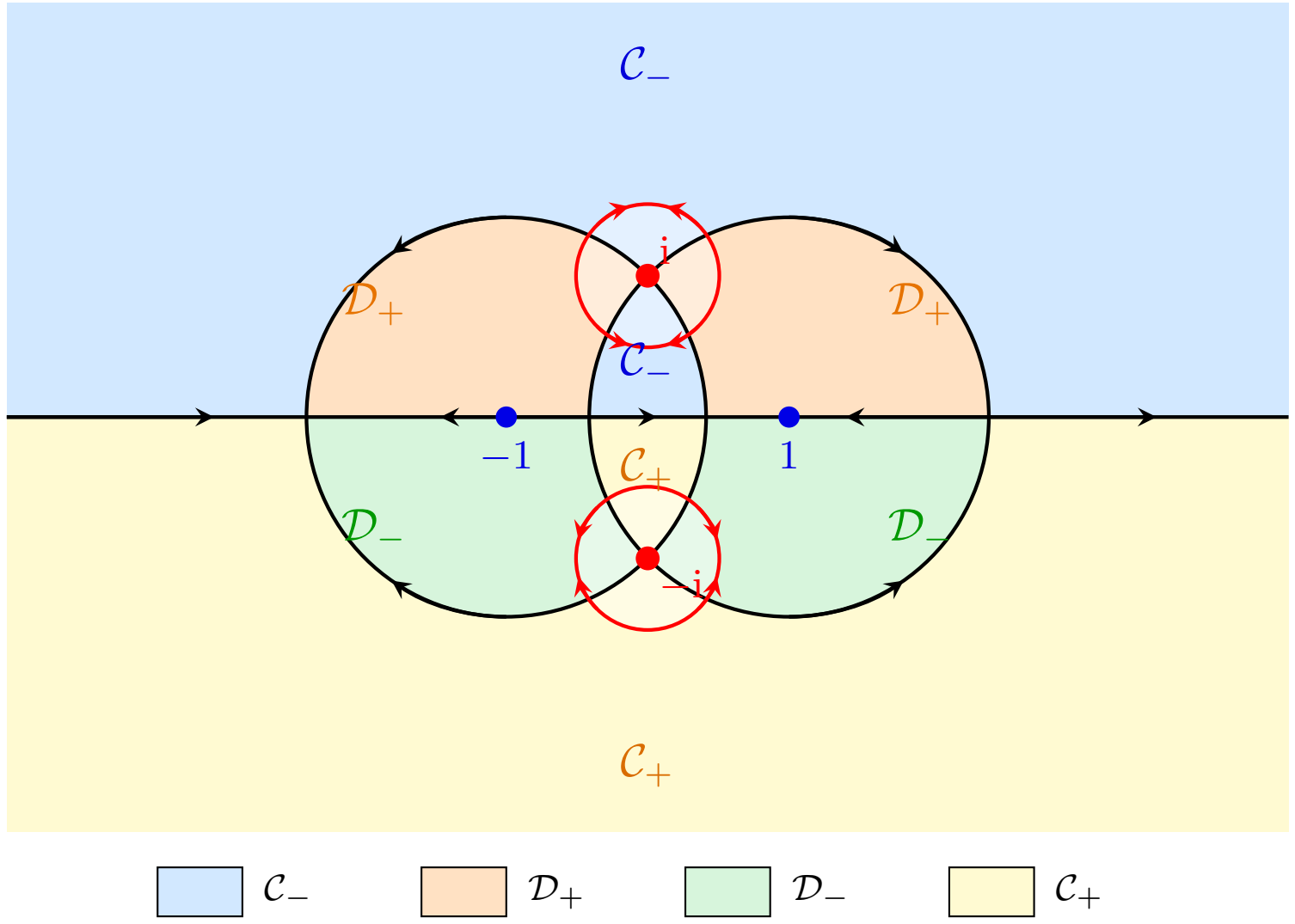
\begin{figure}[htbp]
\centering
\begin{tikzpicture}[scale=1.45, >=stealth]
  \definecolor{colorCm}{RGB}{210, 232, 255} 
  \definecolor{colorDp}{RGB}{255, 225, 195} 
  \definecolor{colorDm}{RGB}{215, 245, 220} 
  \definecolor{colorCp}{RGB}{255, 250, 210} 

  \fill[colorCm] (-3.4,0) rectangle (3.4,2.2);
  \fill[colorCp] (-3.4,-2.2) rectangle (3.4,0);

  \begin{scope}
    \clip (-3.4,0) rectangle (3.4,2.2);
    \clip (-0.75,0) circle (1.06);
    \fill[colorDp] (-3.4,0) rectangle (3.4,2.2);
    \fill[colorCm] (0.75,0) circle (1.06); 
  \end{scope}
  \begin{scope}
    \clip (-3.4,0) rectangle (3.4,2.2);
    \clip (0.75,0) circle (1.06);
    \fill[colorDp] (-3.4,0) rectangle (3.4,2.2);
    \fill[colorCm] (-0.75,0) circle (1.06); 
  \end{scope}

  \begin{scope}
    \clip (-3.4,-2.2) rectangle (3.4,0);
    \clip (-0.75,0) circle (1.06);
    \fill[colorDm] (-3.4,-2.2) rectangle (3.4,0);
    \fill[colorCp] (0.75,0) circle (1.06); 
  \end{scope}
  \begin{scope}
    \clip (-3.4,-2.2) rectangle (3.4,0);
    \clip (0.75,0) circle (1.06);
    \fill[colorDm] (-3.4,-2.2) rectangle (3.4,0);
    \fill[colorCp] (-0.75,0) circle (1.06); 
  \end{scope}

  \fill[white, opacity=0.4] (0,0.75) circle (0.38);
  \fill[white, opacity=0.4] (0,-0.75) circle (0.38);

  \draw[thick] (-3.4,0) -- (3.4,0);
  \draw[thick, ->] (-3.4,0) -- (-2.3,0);
  \draw[thick, ->] (-0.31,0) -- (-1.1,0);
  \draw[thick, ->] (-0.31,0) -- (0.05,0);
  \draw[thick, ->] (1.81,0) -- (1.05,0);
  \draw[thick, ->] (1.81,0) -- (2.7,0);

  \draw[thick] (-0.75,0) circle (1.06);
  \draw[thick] (0.75,0) circle (1.06);

  \draw[thick, ->] (-0.75, 1.06) arc (90:125:1.06);
  \draw[thick, ->] (-0.75,-1.06) arc (270:235:1.06);
  \draw[thick, ->] (0.75, 1.06) arc (90:55:1.06);
  \draw[thick, ->] (0.75,-1.06) arc (270:305:1.06);

  \draw[thick, red] (0, 0.75) circle (0.38);
  \draw[thick, red] (0,-0.75) circle (0.38);

  \draw[thick, red, ->] ({0.38*cos(45)},{0.75+0.38*sin(45)}) arc (45:75:0.38);
  \draw[thick, red, ->] ({-0.38*cos(45)},{0.75+0.38*sin(45)}) arc (135:105:0.38);
  \draw[thick, red, ->] ({0.38*cos(45)},{0.75-0.38*sin(45)}) arc (-45:-75:0.38);
  \draw[thick, red, ->] ({-0.38*cos(45)},{0.75-0.38*sin(45)}) arc (225:255:0.38);

  \draw[thick, red, ->] ({0.38*cos(45)},{-0.75+0.38*sin(45)}) arc (45:15:0.38);
  \draw[thick, red, ->] ({-0.38*cos(45)},{-0.75+0.38*sin(45)}) arc (135:165:0.38);
  \draw[thick, red, ->] ({0.38*cos(45)},{-0.75-0.38*sin(45)}) arc (-45:-15:0.38);
  \draw[thick, red, ->] ({-0.38*cos(45)},{-0.75-0.38*sin(45)}) arc (225:195:0.38);

  \fill[blue!90!black] (0.75,0) circle (1.6pt) node[below=2pt, font=\small] {$1$};
  \fill[blue!90!black] (-0.75,0) circle (1.6pt) node[below=2pt, font=\small] {$-1$};
  \fill[red] (0, 0.75) circle (1.8pt) node[above right=-1pt, font=\small] {$\ii$};
  \fill[red] (0,-0.75) circle (1.8pt) node[below right=-1pt, font=\small] {$-\ii$};

  \node[font=\bfseries, text=blue!85!black] at (0, 1.85) {$\mathcal{C}_-$};
  \node[font=\bfseries, text=blue!85!black] at (0, 0.28) {$\mathcal{C}_-$};
  \node[font=\bfseries, text=orange!90!black] at (1.45, 0.6) {$\mathcal{D}_+$};
  \node[font=\bfseries, text=orange!90!black] at (-1.45, 0.6) {$\mathcal{D}_+$};

  \node[font=\bfseries, text=orange!85!black] at (0,-1.85) {$\mathcal{C}_+$};
  \node[font=\bfseries, text=orange!85!black] at (0,-0.28) {$\mathcal{C}_+$};
  \node[font=\bfseries, text=green!60!black] at (1.45,-0.6) {$\mathcal{D}_-$};
  \node[font=\bfseries, text=green!60!black] at (-1.45,-0.6) {$\mathcal{D}_-$};

  \begin{scope}[yshift=-2.65cm, xshift=-2.6cm]
    \fill[colorCm, draw=black] (0,0) rectangle (0.45,0.26);
    \node[right, font=\footnotesize] at (0.48,0.13) {$\mathcal{C}_-$};

    \fill[colorDp, draw=black] (1.4,0) rectangle (1.85,0.26);
    \node[right, font=\footnotesize] at (1.88,0.13) {$\mathcal{D}_+$};

    \fill[colorDm, draw=black] (2.8,0) rectangle (3.25,0.26);
    \node[right, font=\footnotesize] at (3.28,0.13) {$\mathcal{D}_-$};

    \fill[colorCp, draw=black] (4.2,0) rectangle (4.65,0.26);
    \node[right, font=\footnotesize] at (4.68,0.13) {$\mathcal{C}_+$};
  \end{scope}
\end{tikzpicture}
\caption{The oriented contour $\check{\Sigma}$ and the colored domain partition for the Riemann--Hilbert problem $\mathbf{RH}^{(t)}$. The red circles enclose neighborhoods of radius $\epsilon$ around the singularities $\pm\ii$ where the local regularization applies.}
\label{fig:contour_t}
\end{figure}

Once $\tilde{A}(\mu)$ and $\tilde{B}(\mu)$ are obtained, we define a matrix function $M^{(t)}(t, \mu)$ on the regions partitioned by the contour $\check{\Sigma}$ (illustrated in Figure~\ref{fig:contour_t}), satisfying $\det M^{(t)} \equiv 1$, as follows:
\begin{equation}\label{eq:4.20}
M^{(t)}(t,\mu) = \begin{cases}
\left(\dfrac{\hat{\Phi}_{\infty 2}^{(1)}(0,t,\mu)}{A(\mu)}, \ \hat{\Phi}_{\infty 1}^{(2)}(0,t,\mu)\right), & \mu\in(\cC_-\cup\DD_-)\cap\{|\mu\pm\ii|>\epsilon\}, \\[10pt]
\left(\dfrac{\Psi_{02}^{(1)}(0,t,\mu)}{\tilde{A}(\mu)}, \ \Psi_{01}^{(2)}(0,t,\mu)\right), & \mu\in(\cC_-\cup\DD_-)\cap\{|\mu\pm\ii|<\epsilon\}, \\[10pt]
\left(\hat{\Phi}_{\infty 1}^{(1)}(0,t,\mu), \ \dfrac{\hat{\Phi}_{\infty 2}^{(2)}(0,t,\mu)}{A^*(\mu)}\right), & \mu\in(\cC_+\cup\DD_+)\cap\{|\mu\pm\ii|>\epsilon\}, \\[10pt]
\left(\Psi_{01}^{(1)}(0,t,\mu), \ \dfrac{\Psi_{02}^{(2)}(0,t,\mu)}{\tilde{A}^*(\mu)}\right), & \mu\in(\cC_+\cup\DD_+)\cap\{|\mu\pm\ii|<\epsilon\},
\end{cases}
\end{equation}
where $\Psi_{0j}$ are defined by
\begin{equation}\label{eq:4.21}
\Psi_{0j}(x,t,\mu) := \hat{\Phi}_{0j}(x,t,\mu)\ee^{(\hat{p}-\hat{p}_0)(x,t,\mu)\sigma_3}.
\end{equation}

\begin{remark}\label{rem:symm_contour}
The contour $\check{\Sigma}$ depicted in Figure~\ref{fig:contour_t} is symmetric under the mappings $\mu\mapsto \frac{1}{\mu}$, $\mu\mapsto\bar{\mu}$, and $\mu\mapsto -\mu$.
\end{remark}

Let us introduce the following:
\begin{equation}\label{eq:4.22}
\Sigma := \RR \cup \{|\mu-1|=\sqrt{2}\} \cup \{|\mu+1|=\sqrt{2}\},
\end{equation}
\begin{equation}\label{eq:4.23}
\check{\Sigma} := \Sigma \cup \{|\mu-\ii|=\epsilon\} \cup \{|\mu+\ii|=\epsilon\}.
\end{equation}
Under this construction, $M^{(t)}(t, \mu)$ satisfies the conditions stated below:
\begin{enumerate}
\item \emph{Jump relation across $\check{\Sigma}$:}
\begin{equation}\label{eq:4.24a}
M_-^{(t)}(t,\mu) = M_+^{(t)}(t,\mu)J^{(t)}(t,\mu), \qquad \mu\in\check{\Sigma},
\end{equation}
where
\begin{equation}\label{eq:4.24b}
J^{(t)}(t,\mu) = \ee^{-\hat{p}(0,t,\mu)\sigma_3}J_0^{(t)}(\mu)\ee^{\hat{p}(0,t,\mu)\sigma_3}
\end{equation}
with $\hat{p}(0,t,\mu) = \frac{\ii(\mu^2-1)}{2\mu}\left(\frac{1}{2}\eta(t) - \frac{4\mu^2}{(\mu^2+1)^2}t\right)$,
$\eta(t) = -\int_0^t \sqrt{m_0(\tau)n_0(\tau)}\,\omega_0(\tau)\dd\tau$, and
\begin{equation}\label{eq:4.24c}
J_0^{(t)}(\mu) = \begin{cases}
\begin{pmatrix} 1 & -R(\mu) \\ R^*(\mu) & 1-R(\mu)R^*(\mu) \end{pmatrix}, & \mu\in\Sigma\cap\{|\mu\pm\ii|>\epsilon\}, \\[12pt]
\begin{pmatrix} 1-R(\mu)R^*(\mu) & R(\mu)\ee^{-\frac{\ii(\mu^2-1)}{2\mu}\eta(T)} \\ -R^*(\mu)\ee^{\frac{\ii(\mu^2-1)}{2\mu}\eta(T)} & 1 \end{pmatrix}, & \mu\in\Sigma\cap\{|\mu\pm\ii|<\epsilon\}, \\[12pt]
\begin{pmatrix} \ee^{\frac{\ii(\mu^2-1)}{4\mu}\eta(T)} & 0 \\ 0 & \ee^{-\frac{\ii(\mu^2-1)}{4\mu}\eta(T)} \end{pmatrix}, & \mu\in(\DD_-\cup\cC_-)\cap\{|\mu\pm\ii|=\epsilon\}, \\[12pt]
\begin{pmatrix} \ee^{-\frac{\ii(\mu^2-1)}{4\mu}\eta(T)} & 0 \\ 0 & \ee^{\frac{\ii(\mu^2-1)}{4\mu}\eta(T)} \end{pmatrix}, & \mu\in(\DD_+\cup\cC_+)\cap\{|\mu\pm\ii|=\epsilon\},
\end{cases}
\end{equation}
with $R(\mu) := \frac{B(\mu)}{A^*(\mu)}$.
\item \emph{Behavior at $\infty$:}
\begin{equation}\label{eq:4.25}
M^{(t)}(t,\mu) = I + \frac{1}{\mu}\begin{pmatrix} \zeta_1(t) & \eta_2(t) \\ \eta_1(t) & -\zeta_2(t) \end{pmatrix} + O\left(\frac{1}{\mu^2}\right), \qquad \mu\to\infty,
\end{equation}
where $\eta_1(t) = \eta_2(t) = 1 - \frac{1}{\rho_0(t) + 2r_{1,0}(t)}$, with $\rho_0(t) = \sqrt{m_0(t)n_0(t)}$ and $2r_{1,0}(t)\omega_0(t) = \frac{1}{2}\bigl(\frac{m_{0t}}{m_0}-\frac{n_{0t}}{n_0}\bigr)$.
\item $\det M^{(t)}(t,\mu) \equiv 1$.
\item \emph{Behavior at $\pm 1$:}
\begin{equation}\label{eq:4.26}
M^{(t)}(t,\mu) = \begin{cases}
\dfrac{\ii\beta_+(t)}{2(\mu-1)}\begin{pmatrix} -1 & C \\ -1 & C \end{pmatrix} + O(1), & \mu\to 1,\ \im\mu > 0, \\[10pt]
-\dfrac{\ii\beta_+(t)}{2(\mu+1)}\begin{pmatrix} 1 & C \\ -1 & -C \end{pmatrix} + O(1), & \mu\to -1,\ \im\mu > 0,
\end{cases}
\end{equation}
with some $\beta_+(t)\in\RR$ and
\begin{equation}\label{eq:4.27}
C := \begin{cases}
0, & \text{if }\Gamma\neq 0\text{ (generic case)}, \\[6pt]
\dfrac{A_1+B_1}{A_1}, & \text{if }\Gamma = 0,
\end{cases}
\end{equation}
where $A_1 = A(1)$, $B_1 = B(1)$, and $\Gamma := -2\ii\lim\limits_{\mu\to 1}(\mu-1)A(\mu)$.
\item \emph{Symmetry properties:}
\begin{equation}\label{eq:4.28}
M^{(t)}(\bar{\mu}) = \sigma_1\overline{M^{(t)}(\mu)}\sigma_1, \qquad
M^{(t)}(-\mu) = \sigma_2 M^{(t)}(\mu)\sigma_2, \qquad
M^{(t)}(\mu^{-1}) = \sigma_1 M^{(t)}(\mu)\sigma_1.
\end{equation}
\item \emph{Residue properties:} Let $\{\nu_j\}_{j=1}^K \subset (\cC_-\cup\DD_-)$ be the zeros of $A(\mu)$. Assume they are all simple. Then
\begin{align}
\Res_{\nu_j} M^{(t)(1)}(t,\mu) &= \frac{\ee^{2\hat{p}(0,t,\nu_j)}}{\dot{A}(\nu_j)B(\nu_j)}M^{(t)(2)}(t,\nu_j), \label{eq:4.29}\\
\Res_{\bar{\nu}_j} M^{(t)(2)}(t,\mu) &= \frac{\ee^{-2\hat{p}(0,t,\bar{\nu}_j)}}{\dot{A}^*(\bar{\nu}_j)B^*(\bar{\nu}_j)}M^{(t)(1)}(t,\bar{\nu}_j). \label{eq:4.30}
\end{align}
\item \emph{Behavior at $\mu=\ii$:} Expanding $\hat{\Phi}_{02}^{(1)}(0,t,\mu)$ and $\hat{\Phi}_{01}^{(2)}(0,t,\mu)$ at $\mu=\ii$ via the Neumann series, we obtain
\begin{equation}\label{eq:4.31}
M^{(t)}(t,\mu) = \left(I + M_1^{(t)}(t)(\mu-\ii) + O((\mu-\ii)^2)\right)\ee^{\frac{\ii(\mu^2-1)}{4\mu}\eta(t)\sigma_3},
\end{equation}
where
\begin{align*}
M_1^{(t)}(t) &= \begin{pmatrix} \gamma_1(t) & -u_{+,0}(t) - u_{-,0}(t) \\ -u_{+,0}(t) + u_{-,0}(t) & \gamma_1(t) \end{pmatrix}\\
&= \begin{pmatrix} \gamma_1(t) & -(v_0(t)-v_1(t)+1)\sqrt{\dfrac{n_0(t)}{m_0(t)}} + 1 \\[8pt] -(w_0(t)+w_1(t)+1)\sqrt{\dfrac{m_0(t)}{n_0(t)}} + 1 & \gamma_1(t) \end{pmatrix}.
\end{align*}
Notice that multiplication by $\ee^{\frac{\ii(\mu^2-1)}{4\mu}\eta(t)\sigma_3}$ does not affect the elements $(12)$ and $(21)$ of $M_1^{(t)}$.
\end{enumerate}

As in the $x$-spectral mapping, we introduce a new parameter $z$ to eliminate $\eta(t)$ from the jump matrix:
\[
\hat{\tilde{p}}(z,t,\mu) := \frac{\ii(\mu^2-1)}{2\mu}\left(\frac{1}{2}z - \frac{4\mu^2}{(\mu^2+1)^2}t\right),
\]
so that substituting
\begin{equation}\label{eq:4.32}
z = z(t) := \eta(t)
\end{equation}
gives $\hat{p}(0,t,\mu) = \hat{\tilde{p}}(\eta(t),t,\mu)$.

\medskip
\noindent\textbf{The RH problem $\mathbf{RH}^{(t)}$:} Suppose that $A(\mu)$ and $B(\mu)$ are prescribed on $\mathcal{C}_- \cup \mathcal{D}_-$, alongside a finite collection $\{\nu_j\}_{j=1}^K \subset (\mathcal{C}_- \cup \mathcal{D}_-)$. The objective is to determine a $2 \times 2$ matrix function $\hat{M}^{(t)}(z, t, \mu)$, piecewise meromorphic in $\mu$, subject to the conditions listed below:
\begin{enumerate}
\item \emph{Jump relation across $\check{\Sigma}$:}
\begin{equation}\label{eq:4.33a}
\hat{M}_-^{(t)}(z,t,\mu) = \hat{M}_+^{(t)}(z,t,\mu)\hat{J}^{(t)}(z,t,\mu), \qquad \mu\in\check{\Sigma},
\end{equation}
where
\begin{equation}\label{eq:4.33b}
\hat{J}^{(t)}(z,t,\mu) = \ee^{-\hat{\tilde{p}}(z,t,\mu)\sigma_3}J_0^{(t)}(\mu)\ee^{\hat{\tilde{p}}(z,t,\mu)\sigma_3},
\end{equation}
with $J_0^{(t)}(\mu)$ defined in \eqref{eq:4.24c}.
\item \emph{Behavior at $\infty$:}
\begin{equation}\label{eq:4.34}
\hat{M}^{(t)}(z,t,\mu) = I + O\left(\frac{1}{\mu}\right), \qquad \mu\to\infty.
\end{equation}
\item \emph{Behavior at $\pm 1$:}
\begin{equation}\label{eq:4.35}
\hat{M}^{(t)}(z,t,\mu) = \begin{cases}
\dfrac{\ii\hat{\beta}_+(z,t)}{2(\mu-1)}\begin{pmatrix} -1 & C \\ -1 & C \end{pmatrix} + O(1), & \mu\to 1,\ \im\mu > 0, \\[10pt]
-\dfrac{\ii\hat{\beta}_+(z,t)}{2(\mu+1)}\begin{pmatrix} 1 & C \\ -1 & -C \end{pmatrix} + O(1), & \mu\to -1,\ \im\mu > 0,
\end{cases}
\end{equation}
with some $\hat{\beta}_+(z,t)\in\RR$, where $C$ is as in \eqref{eq:4.27}.
\item \emph{Symmetry properties:}
\begin{equation}\label{eq:4.36}
\hat{M}^{(t)}(\bar{\mu}) = \sigma_1\overline{\hat{M}^{(t)}(\mu)}\sigma_1, \qquad
\hat{M}^{(t)}(-\mu) = \sigma_2\hat{M}^{(t)}(\mu)\sigma_2, \qquad
\hat{M}^{(t)}(\mu^{-1}) = \sigma_1\hat{M}^{(t)}(\mu)\sigma_1.
\end{equation}
\item \emph{Residue conditions: for $j=1,\dots,K$,}
\begin{align}
\Res_{\nu_j} \hat{M}^{(t)(1)}(z,t,\mu) &= \frac{\ee^{2\hat{\tilde{p}}(z,t,\nu_j)}}{\dot{A}(\nu_j)B(\nu_j)}\hat{M}^{(t)(2)}(z,t,\nu_j), \label{eq:4.37}\\
\Res_{\bar{\nu}_j} \hat{M}^{(t)(2)}(z,t,\mu) &= \frac{\ee^{-2\hat{\tilde{p}}(z,t,\bar{\nu}_j)}}{\dot{A}^*(\bar{\nu}_j)B^*(\bar{\nu}_j)}\hat{M}^{(t)(1)}(z,t,\bar{\nu}_j). \label{eq:4.38}
\end{align}
\end{enumerate}

\begin{proposition}\label{prop:uniqueness_t}
\begin{enumerate}
\item The matrix $\hat{M}^{(t)}$ satisfies the unit-determinant identity $\det \hat{M}^{(t)} \equiv 1$.
\item Provided that a solution to the RH problem~\eqref{eq:4.33a}--\eqref{eq:4.38} exists, it is uniquely determined.
\end{enumerate}
\end{proposition}

The uniqueness of the solution justifies the following procedure for the inverse mapping $\{A(\mu), B(\mu)\} \longrightarrow \{v_j(t), w_j(t)\}_{j=0}^2$:

\medskip
\noindent\textbf{Step 1.} Using the spectral functions $A(\mu)$ and $B(\mu)$, set up the RH problem $\mathbf{RH}^{(t)}$;\\
\textbf{Step 2.} Obtain the solution to the problem $\mathbf{RH}^{(t)}$ formulated above;\\
\textbf{Step 3.} Evaluate the solution $\hat{M}^{(t)}(z,t,\mu)$ of this RH problem at $\mu=\ii$:
\begin{equation}\label{eq:4.39}
\hat{M}^{(t)}(z,t,\mu) = \begin{pmatrix} \hat{a}_1(z,t) & 0 \\ 0 & \hat{a}_1^{-1}(z,t) \end{pmatrix} + (\mu-\ii)\begin{pmatrix} 0 & \hat{a}_2(z,t) \\ \hat{a}_3(z,t) & 0 \end{pmatrix} + O((\mu-\ii)^2),
\end{equation}
and at $\mu=\infty$:
\begin{equation}\label{eq:4.40}
\hat{M}^{(t)}(z,t,\mu) = I + \frac{1}{\mu}\begin{pmatrix} \hat{\zeta}_1(z,t) & \hat{\eta}_2(z,t) \\ \hat{\eta}_1(z,t) & -\hat{\zeta}_2(z,t) \end{pmatrix} + O\left(\frac{1}{\mu^2}\right).
\end{equation}
\textbf{Step 4.} Define the boundary values $\hat{v}_j(z,t)$ and $\hat{w}_j(z,t)$ from these expansions. From \eqref{eq:4.31} and \eqref{eq:4.39}, we identify $\hat{a}_2\hat{a}_1 = -(v_0-v_1+1)\sqrt{n_0/m_0}+1$ and $\hat{a}_3\hat{a}_1^{-1} = -(w_0+w_1+1)\sqrt{m_0/n_0}+1$. Taking into account the boundary consistency $\hat{v}_0(z,t) = \hat{u}_0(0)$, $\hat{w}_0(z,t) = \hat{v}_0(0)$ and $\sqrt{m_0/n_0} = \hat{a}_1(z,t)^2\ee^z$, we obtain
\begin{subequations}\label{eq:4.41}
\begin{align}
\hat{v}_0(z,t) &= v_0(0), \qquad \hat{w}_0(z,t) = w_0(0), \label{eq:4.41a}\\[6pt]
\hat{v}_1(z,t) &= v_0(0) + 1 - \hat{a}_1(z,t)^2\ee^z\bigl(1 - \hat{a}_2(z,t)\hat{a}_1(z,t)\bigr), \label{eq:4.41b}\\[6pt]
\hat{w}_1(z,t) &= \hat{a}_1(z,t)^{-2}\ee^{-z}\bigl(1 - \hat{a}_3(z,t)\hat{a}_1^{-1}(z,t)\bigr) - w_0(0) - 1. \label{eq:4.41c}
\end{align}
\end{subequations}
The second derivatives $\hat{v}_2(z,t)$ and $\hat{w}_2(z,t)$ are obtained from $\hat{\eta}_2(z,t)$:
\begin{subequations}\label{eq:4.42}
\begin{align}
\hat{v}_2(z,t) &= v_0(0) + 1 - \frac{\hat{a}_1(z,t)^2\ee^z}{1-\hat{\eta}_2(z,t)}\left(1 - \frac{1}{2}\partial_t\ln\frac{\hat{m}_0(z,t)}{\hat{n}_0(z,t)}\right), \label{eq:4.42a}\\[6pt]
\hat{w}_2(z,t) &= w_0(0) + 1 - \frac{\hat{a}_1(z,t)^{-2}\ee^{-z}}{1-\hat{\eta}_2(z,t)}\left(1 + \frac{1}{2}\partial_t\ln\frac{\hat{m}_0(z,t)}{\hat{n}_0(z,t)}\right). \label{eq:4.42b}
\end{align}
\end{subequations}
\begin{remark}\label{rem:boundary_momentum}
Notice that the geometric mean boundary momentum satisfies $\sqrt{\hat{m}_0(z,t)\hat{n}_0(z,t)} = \frac{1}{1-\hat{\eta}_2(z,t)}$.
\end{remark}

Define $z(t)$ as the solution of the initial value problem for the ordinary differential equation
:
\begin{equation}\label{eq:4.44}
\frac{\dd z}{\dd t} = -\frac{1}{1-\hat{\eta}_2(z,t)}\left[\bigl(1 - \hat{a}_2(z,t)\hat{a}_1(z,t)\bigr)\bigl(1 - \hat{a}_3(z,t)\hat{a}_1^{-1}(z,t)\bigr) - 1\right],
\end{equation}
\begin{equation}\label{eq:4.45}
z(0) = 0.
\end{equation}
Finally, the boundary values are reconstructed as
\begin{equation}\label{eq:4.46}
v_j(t) = \hat{v}_j(z(t), t), \qquad w_j(t) = \hat{w}_j(z(t), t), \qquad j=0,1,2.
\end{equation}

\section{The Main RH Problem}

\subsection{The Pre-RH Problem}

Suppose the IBV problem associated with the 2mCH system admits a solution $(\tilde{u}(x, t), \tilde{v}(x, t))$ satisfying $\tilde{\omega}(0, t) \le 0$. Under this premise, we introduce the combined spectral function
\[
    d(\mu) := a(\mu)A^*(\mu) - b(\mu)B^*(\mu).
\]

\begin{figure}[htbp]
\centering
\begin{tikzpicture}[scale=1.5, >=stealth]
  \definecolor{colorCm}{RGB}{206, 230, 255} 
  \definecolor{colorDp}{RGB}{254, 222, 194} 
  \definecolor{colorDm}{RGB}{216, 240, 224} 
  \definecolor{colorCp}{RGB}{255, 250, 206} 

  \fill[colorCm] (-3.4,0) rectangle (3.4,2.2);
  \fill[colorCp] (-3.4,-2.2) rectangle (3.4,0);

  \begin{scope}
    \clip (-3.4,0) rectangle (3.4,2.2);
    \clip (-0.75,0) circle (1.06);
    \fill[colorDp] (-3.4,0) rectangle (3.4,2.2);
    \fill[colorCm] (0.75,0) circle (1.06); 
  \end{scope}
  \begin{scope}
    \clip (-3.4,0) rectangle (3.4,2.2);
    \clip (0.75,0) circle (1.06);
    \fill[colorDp] (-3.4,0) rectangle (3.4,2.2);
    \fill[colorCm] (-0.75,0) circle (1.06); 
  \end{scope}

  \begin{scope}
    \clip (-3.4,-2.2) rectangle (3.4,0);
    \clip (-0.75,0) circle (1.06);
    \fill[colorDm] (-3.4,-2.2) rectangle (3.4,0);
    \fill[colorCp] (0.75,0) circle (1.06); 
  \end{scope}
  \begin{scope}
    \clip (-3.4,-2.2) rectangle (3.4,0);
    \clip (0.75,0) circle (1.06);
    \fill[colorDm] (-3.4,-2.2) rectangle (3.4,0);
    \fill[colorCp] (-0.75,0) circle (1.06); 
  \end{scope}

  \draw[thick] (-3.4,0) -- (3.4,0);
  \draw[thick, ->] (-3.4,0) -- (-2.3,0);
  \draw[thick, ->] (-0.31,0) -- (-1.1,0);
  \draw[thick, ->] (-0.31,0) -- (0.05,0);
  \draw[thick, ->] (1.81,0) -- (1.05,0);
  \draw[thick, ->] (1.81,0) -- (2.7,0);

  \draw[thick] (-0.75,0) circle (1.06);
  \draw[thick] (0.75,0) circle (1.06);

  \draw[thick, ->] (-0.75,1.06) arc (90:135:1.06);
  \draw[thick, ->] (-0.75,1.06) arc (90:185:1.06);
  \draw[thick, ->] (-0.75,-1.06) arc (270:225:1.06);
  \draw[thick, ->] (0.75,1.06) arc (90:45:1.06);
  \draw[thick, ->] (0.75,1.06) arc (90:-5:1.06);
  \draw[thick, ->] (0.75,-1.06) arc (270:315:1.06);
  \draw[thick, ->] (0.75,1.06) arc (90:145:1.06);
  \draw[thick, ->] (-0.75,-1.06) arc (270:325:1.06);

  \fill[black] (0.75,0) circle (1.5pt) node[below=2pt, font=\small, text=black] {$1$};
  \fill[black] (-0.75,0) circle (1.5pt) node[below=2pt, font=\small, text=black] {$-1$};
  \fill[red] (0, 0.75) circle (1.6pt) node[above right=-1.5pt, font=\small, text=red] {$\ii$};
  \fill[red] (0,-0.75) circle (1.6pt) node[below right=-1.5pt, font=\small, text=red] {$-\ii$};

  \node[font=\large] at (0, 1.8) {$\mathcal{C}_-$};
  \node[font=\large] at (0, 0.35) {$\mathcal{C}_-$};
  \node[font=\large] at (1.45, 0.6) {$\mathcal{D}_+$};
  \node[font=\large] at (-1.45, 0.6) {$\mathcal{D}_+$};

  \node[font=\large] at (0,-1.8) {$\mathcal{C}_+$};
  \node[font=\large] at (0,-0.35) {$\mathcal{C}_+$};
  \node[font=\large] at (1.45,-0.6) {$\mathcal{D}_-$};
  \node[font=\large] at (-1.45,-0.6) {$\mathcal{D}_-$};

  \begin{scope}[yshift=-2.65cm, xshift=-2.6cm]
    \fill[colorCm, draw=black] (0,0) rectangle (0.45,0.26);
    \node[right, font=\footnotesize] at (0.48,0.13) {$\mathcal{C}_-$};

    \fill[colorDp, draw=black] (1.4,0) rectangle (1.85,0.26);
    \node[right, font=\footnotesize] at (1.88,0.13) {$\mathcal{D}_+$};

    \fill[colorDm, draw=black] (2.8,0) rectangle (3.25,0.26);
    \node[right, font=\footnotesize] at (3.28,0.13) {$\mathcal{D}_-$};

    \fill[colorCp, draw=black] (4.2,0) rectangle (4.65,0.26);
    \node[right, font=\footnotesize] at (4.68,0.13) {$\mathcal{C}_+$};
  \end{scope}
\end{tikzpicture}
\caption{The oriented contour $\Sigma$ and the colored domain partition corresponding to $\mathcal{C}_-, \mathcal{D}_+, \mathcal{D}_-$, and $\mathcal{C}_+$ for the RH problem $\mathbf{RH}^{(xt)}$.}
\label{fig:contour_xt}
\end{figure}
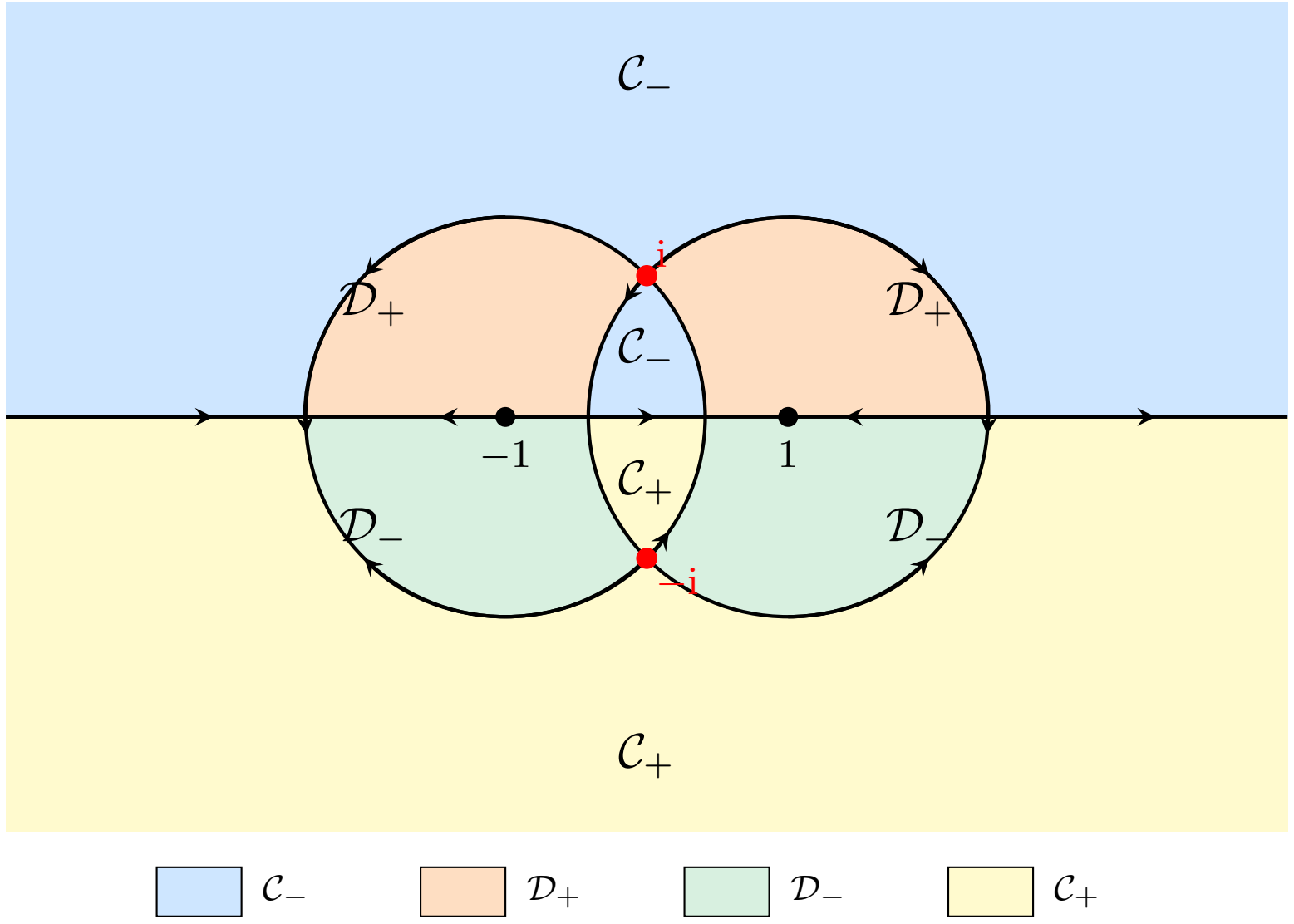

We now define a matrix function $M^{(xt)}(x, t, \mu)$ that is piecewise meromorphic in $\mu$, takes $(x, t) \in [0, \infty) \times [0, T]$ as parameters, and is given across the regions partitioned by the contour $\Sigma$ depicted in Figure~\ref{fig:contour_xt}:
\begin{equation}\label{eq:5.1}
M^{(xt)}(x,t,\mu) = \begin{cases}
\left(\dfrac{\hat{\Phi}_{\infty 2}^{(1)}(x,t,\mu)}{a(\mu)}, \ \hat{\Phi}_{\infty 3}^{(2)}(x,t,\mu)\right), & \mu\in\cC_-, \\[10pt]
\left(\dfrac{\hat{\Phi}_{\infty 1}^{(1)}(x,t,\mu)}{d(\mu)}, \ \hat{\Phi}_{\infty 3}^{(2)}(x,t,\mu)\right), & \mu\in\DD_+, \\[10pt]
\left(\hat{\Phi}_{\infty 3}^{(1)}(x,t,\mu), \ \dfrac{\hat{\Phi}_{\infty 2}^{(2)}(x,t,\mu)}{a^*(\mu)}\right), & \mu\in\cC_+, \\[10pt]
\left(\hat{\Phi}_{\infty 3}^{(1)}(x,t,\mu), \ \dfrac{\hat{\Phi}_{\infty 1}^{(2)}(x,t,\mu)}{d^*(\mu)}\right), & \mu\in\DD_-.
\end{cases}
\end{equation}

Notice that $d(\mu)$ is chosen in such a way that $\det M^{(xt)} \equiv 1$. Then, the function $M^{(xt)}(x,t,\mu)$ satisfies the following properties:
\begin{enumerate}
\item \emph{Jump relation across $\Sigma$:}
\begin{equation}\label{eq:5.2a}
M_-^{(xt)}(x,t,\mu) = M_+^{(xt)}(x,t,\mu)J^{(xt)}(x,t,\mu), \qquad \mu\in\Sigma,
\end{equation}
where
\begin{equation}\label{eq:5.2b}
J^{(xt)}(x,t,\mu) = \ee^{-\hat{p}(x,t,\mu)\sigma_3}J_0^{(xt)}(\mu)\ee^{\hat{p}(x,t,\mu)\sigma_3}
\end{equation}
with
\begin{equation}\label{eq:5.2c}
J_0^{(xt)}(\mu) = \begin{cases}
\begin{pmatrix} 1 & -r(\mu) \\ r^*(\mu) & 1-r(\mu)r^*(\mu) \end{pmatrix}, & \mu\in\RR\setminus\bigl(\{|\mu-1|\le\sqrt{2}\}\triangle\{|\mu+1|\le\sqrt{2}\}\bigr), \\[12pt]
\begin{pmatrix} \dfrac{1}{dd^*} & -\dfrac{aB-bA}{d^*} \\[8pt] \dfrac{a^*B^*-b^*A^*}{d} & 1 \end{pmatrix}, & \mu\in\RR\cap\bigl(\{|\mu-1|<\sqrt{2}\}\triangle\{|\mu+1|<\sqrt{2}\}\bigr), \\[14pt]
\begin{pmatrix} 1 & 0 \\ \dfrac{B^*}{ad} & 1 \end{pmatrix}, & \mu\in\CC^+\cap\bigl(\{|\mu-1|=\sqrt{2}\}\cup\{|\mu+1|=\sqrt{2}\}\bigr), \\[12pt]
\begin{pmatrix} 1 & -\dfrac{B}{a^*d^*} \\ 0 & 1 \end{pmatrix}, & \mu\in\CC^-\cap\bigl(\{|\mu-1|=\sqrt{2}\}\cup\{|\mu+1|=\sqrt{2}\}\bigr),
\end{cases}
\end{equation}
and $r(\mu) := \frac{b(\mu)}{a^*(\mu)}$.

\begin{remark}\label{rem:spectral_jump}
The jump matrix is written in terms of the spectral functions $a,b,A$, and $B$. These spectral functions are determined by the initial values $\{\tilde{u}_0(x),\tilde{v}_0(x)\}$ and the boundary values $\{v_j(t),w_j(t)\}_{j=0}^2$.
\end{remark}

\item \emph{Behavior at $\infty$:}
\begin{equation}\label{eq:5.3}
M^{(xt)}(x,t,\mu) = I + \frac{1}{\mu}\begin{pmatrix} \zeta_1(x,t) & \eta_2(x,t) \\ \eta_1(x,t) & -\zeta_2(x,t) \end{pmatrix} + O\left(\frac{1}{\mu^2}\right), \qquad \mu\to\infty,
\end{equation}
where $\eta_1(x,t) = \eta_2(x,t) = 1 - \frac{1}{\tilde{\rho}(x,t) + 2\tilde{r}_1(x,t)}$, with $\tilde{\rho} = \sqrt{\tilde{m}\tilde{n}}$ and $\tilde{r}_1 = \frac{1}{4}\bigl(\frac{\tilde{n}_x}{\tilde{n}}-\frac{\tilde{m}_x}{\tilde{m}}\bigr)$.
\item $\det M^{(xt)}(x,t,\mu) \equiv 1$.
\item \emph{Behavior at $\pm 1$:} Using $d(\mu) = \frac{\ii}{2(\mu-1)}d_{-1} + d_0 + O(\mu-1)$ as $\mu\to 1$ with $d_{-1} := \gamma(\bar{A}_1-\bar{B}_1) - \Gamma(a_1-b_1)$, we obtain
\begin{equation}\label{eq:5.4}
M^{(xt)}(x,t,\mu) = \begin{cases}
\dfrac{\ii\beta_+(x,t)}{2(\mu-1)}\begin{pmatrix} -\tilde{C} & 1 \\ -\tilde{C} & 1 \end{pmatrix} + O(1), & \mu\to 1,\ \im\mu > 0, \\[10pt]
-\dfrac{\ii\beta_+(x,t)}{2(\mu+1)}\begin{pmatrix} \tilde{C} & 1 \\ -\tilde{C} & -1 \end{pmatrix} + O(1), & \mu\to -1,\ \im\mu > 0,
\end{cases}
\end{equation}
with some $\beta_+(x,t)\in\RR$ and
\begin{equation}\label{eq:5.5}
\tilde{C} := \begin{cases}
0, & \text{if }d_{-1}\neq 0, \\[6pt]
\dfrac{d_0 - A_1 b_1 + B_1 a_1}{d_0}, & \text{if }d_{-1} = 0,
\end{cases}
\end{equation}
where $A_1 = A(1)$, $B_1 = B(1)$, $a_1 = a(1)$, $b_1 = b(1)$, and $d_0 = d(1)$.
\item \emph{Symmetry properties:}
\begin{equation}\label{eq:5.6}
M^{(xt)}(\bar{\mu}) = \sigma_1\overline{M^{(xt)}(\mu)}\sigma_1, \qquad
M^{(xt)}(-\mu) = \sigma_2 M^{(xt)}(\mu)\sigma_2, \qquad
M^{(xt)}(\mu^{-1}) = \sigma_1 M^{(xt)}(\mu)\sigma_1.
\end{equation}
\item \emph{Residue properties:} Denote by $\{\kappa_j\} \subset \mathcal{D}_+$ the collection of roots of $d(\mu)$, all of which are assumed to be simple. Accordingly, the residues at $\mu = \kappa_j$ and $\mu = \bar{\kappa}_j$ take the form
\begin{align}
\Res_{\kappa_j} M^{(xt)(1)}(x,t,\mu) &= \frac{B^*(\kappa_j)\ee^{2\hat{p}(x,t,\kappa_j)}}{\dot{d}(\kappa_j)a(\kappa_j)}M^{(xt)(2)}(x,t,\kappa_j), \label{eq:5.7}\\
\Res_{\bar{\kappa}_j} M^{(xt)(2)}(x,t,\mu) &= \frac{B(\bar{\kappa}_j)\ee^{-2\hat{p}(x,t,\bar{\kappa}_j)}}{\dot{d}^*(\bar{\kappa}_j)a^*(\bar{\kappa}_j)}M^{(xt)(1)}(x,t,\bar{\kappa}_j). \label{eq:5.8}
\end{align}
\item \emph{Behavior at $\mu=\ii$:}
\begin{align}\label{eq:5.9}
M^{(xt)}(x,t,\mu) &= \begin{pmatrix} \left(\dfrac{\tilde{m}(x,t)}{\tilde{n}(x,t)}\right)^{1/4} & 0 \\[8pt] 0 & \left(\dfrac{\tilde{n}(x,t)}{\tilde{m}(x,t)}\right)^{1/4} \end{pmatrix}\left(I + M_1^{(xt)}(x,t)(\mu-\ii) + O((\mu-\ii)^2)\right) \nonumber\\
&\quad \times \ee^{\frac{\ii(\mu^2-1)}{4\mu}\left(\int_0^x(\tilde{\rho}(\xi,t)-1)\dd\xi + \eta(t) - \nu(0)\right)\sigma_3},
\end{align}
where
\[
M_1^{(xt)}(x,t) = \begin{pmatrix} \gamma_1(x,t) & -(\tilde{u}-\tilde{u}_x+1)\sqrt{\dfrac{\tilde{n}}{\tilde{m}}} + 1 \\[8pt] -(\tilde{v}+\tilde{v}_x+1)\sqrt{\dfrac{\tilde{m}}{\tilde{n}}} + 1 & \gamma_2(x,t) \end{pmatrix}.
\]
\end{enumerate}

\begin{remark}\label{rem:expansion_i}
This behavior of $M^{(xt)}(x,t,\mu)$ at $\mu=\ii$ is obtained by analyzing the integral equations \eqref{eq:2.16}--\eqref{eq:2.18} for the Jost solutions $\hat{\Phi}_{0j}(x,t,\mu)$, $j=1,2,3$ at $\mu=\ii$ and invoking the relation \eqref{eq:2.25} between $\hat{\Phi}_{0j}$ and $\hat{\Phi}_{\infty j}$, using $L(x,t,\ii) = G(x,t) = \diag\bigl((\tilde{n}/\tilde{m})^{1/4},(\tilde{m}/\tilde{n})^{1/4}\bigr)$.
\end{remark}

\subsection{The Main RH Problem}
As indicated by~\eqref{eq:2.10}, assembling the jump matrix requires $p(x, t, \mu)$, a quantity governed by $\tilde{\rho}(x, t) = \sqrt{\tilde{m}\tilde{n}}$. This motivates defining an alternative spatial coordinate via
\begin{equation}\label{eq:5.10}
y(x,t) := \int_0^x \tilde{\rho}(\xi,t)\dd\xi - \int_0^t (\tilde{\rho}\tilde{\omega})(0,\tau)\dd\tau,
\end{equation}
whereby both the jump matrix and the residue conditions admit explicit representations. Observe that its partial derivatives satisfy $\partial_x y = \tilde{\rho}(x, t)$ and $\partial_t y = -\tilde{\rho}(x, t)\tilde{\omega}(x, t)$.

\medskip
\noindent\textbf{The RH problem $\mathbf{RH}^{(xt)}$:} Given the spectral data $a(\mu)$, $b(\mu)$, $A(\mu)$, and $B(\mu)$, as well as the simple zeros $\{\kappa_j\}_{j=1}^J \subset \mathcal{D}_+$, the task is to find a $2 \times 2$ matrix function $\hat{M}^{(xt)}(y, t, \mu)$, piecewise meromorphic in $\mu$, that fulfills the properties below:
\begin{enumerate}
\item \emph{Jump relation across $\Sigma$:}
\begin{equation}\label{eq:5.11a}
\hat{M}_-^{(xt)}(y,t,\mu) = \hat{M}_+^{(xt)}(y,t,\mu)\hat{J}^{(xt)}(y,t,\mu), \qquad \mu\in\Sigma,
\end{equation}
where
\begin{equation}\label{eq:5.11b}
\hat{J}^{(xt)}(y,t,\mu) = \ee^{-\hat{\tilde{p}}(y,t,\mu)\sigma_3}J_0^{(xt)}(\mu)\ee^{\hat{\tilde{p}}(y,t,\mu)\sigma_3}
\end{equation}
with $J_0^{(xt)}(\mu)$ defined in \eqref{eq:5.2c} and $\hat{\tilde{p}}(y,t,\mu) = \frac{\ii(\mu^2-1)}{2\mu}\left(\frac{1}{2}y - \frac{4\mu^2}{(\mu^2+1)^2}t\right)$.
\item \emph{Behavior at $\infty$:}
\begin{equation}\label{eq:5.12}
\hat{M}^{(xt)}(y,t,\mu) = I + O\left(\frac{1}{\mu}\right), \qquad \mu\to\infty.
\end{equation}
\item \emph{Behavior at $\pm 1$:}
\begin{equation}\label{eq:5.13}
\hat{M}^{(xt)}(y,t,\mu) = \begin{cases}
\dfrac{\ii\hat{\beta}_+(y,t)}{2(\mu-1)}\begin{pmatrix} -\tilde{C} & 1 \\ -\tilde{C} & 1 \end{pmatrix} + O(1), & \mu\to 1,\ \im\mu > 0, \\[10pt]
-\dfrac{\ii\hat{\beta}_+(y,t)}{2(\mu+1)}\begin{pmatrix} \tilde{C} & 1 \\ -\tilde{C} & -1 \end{pmatrix} + O(1), & \mu\to -1,\ \im\mu > 0,
\end{cases}
\end{equation}
with some $\hat{\beta}_+(y,t)\in\RR$, where $\tilde{C}$ is as in \eqref{eq:5.5}.
\item \emph{Symmetry properties:}
\begin{equation}\label{eq:5.14}
\hat{M}^{(xt)}(\bar{\mu}) = \sigma_1\overline{\hat{M}^{(xt)}(\mu)}\sigma_1, \qquad
\hat{M}^{(xt)}(-\mu) = \sigma_2\hat{M}^{(xt)}(\mu)\sigma_2, \qquad
\hat{M}^{(xt)}(\mu^{-1}) = \sigma_1\hat{M}^{(xt)}(\mu)\sigma_1.
\end{equation}
\item \emph{Residue conditions:}
\begin{align}
\Res_{\kappa_j} \hat{M}^{(xt)(1)}(y,t,\mu) &= \frac{B^*(\kappa_j)\ee^{2\hat{\tilde{p}}(y,t,\kappa_j)}}{\dot{d}(\kappa_j)a(\kappa_j)}\hat{M}^{(xt)(2)}(y,t,\kappa_j), \label{eq:5.15}\\
\Res_{\bar{\kappa}_j} \hat{M}^{(xt)(2)}(y,t,\mu) &= \frac{B(\bar{\kappa}_j)\ee^{-2\hat{\tilde{p}}(y,t,\bar{\kappa}_j)}}{\dot{d}^*(\bar{\kappa}_j)a^*(\bar{\kappa}_j)}\hat{M}^{(xt)(1)}(y,t,\bar{\kappa}_j). \label{eq:5.16}
\end{align}
\end{enumerate}

\begin{proposition}\label{prop:uniqueness_xt}
\begin{enumerate}
\item Everywhere on its domain of definition, $\hat{M}^{(xt)}$ has determinant identically equal to~$1$, i.e., $\det \hat{M}^{(xt)} \equiv 1$.
\item Uniqueness holds for any existing solution of the RH problem specified in~\eqref{eq:5.11a}--\eqref{eq:5.16}.
\end{enumerate}
\end{proposition}

Building on these properties, we obtain the representation statement below:

\begin{proposition}\label{prop:representation_xt}
Suppose $(\tilde{u}(x, t), \tilde{v}(x, t))$ solves the 2mCH system for $(x, t) \in (0, \infty) \times (0, T)$ and obeys $\tilde{\omega}(0, t) \le 0$. Through the associated spectral functions, the initial profile $\{\tilde{u}(x, 0), \tilde{v}(x, 0)\}$ together with the boundary data $\{\tilde{u}(0, t), \tilde{u}_x(0, t), \tilde{u}_{xx}(0, t), \tilde{v}(0, t), \tilde{v}_x(0, t), \tilde{v}_{xx}(0, t)\}$ completely determine the jump matrix and residue conditions of the RH problem~\eqref{eq:5.11a}--\eqref{eq:5.16}. Furthermore, $(\tilde{u}(x, t), \tilde{v}(x, t))$ can be reconstructed directly from the unique solution of~\eqref{eq:5.11a}--\eqref{eq:5.16}.
\end{proposition}

\begin{proof}
Combining the uniqueness of the solution to~\eqref{eq:5.11a}--\eqref{eq:5.16} with the relations~\eqref{eq:5.3} and~\eqref{eq:5.9}, we obtain the following four-stage algorithm for recovering $(\tilde{u}(x, t), \tilde{v}(x, t))$ from $\hat{M}^{(xt)}(y, t, \mu)$:

\medskip
\noindent\textbf{Step 1.} Build the RH problem~\eqref{eq:5.11a}--\eqref{eq:5.16} from the spectral functions $a(\mu)$, $b(\mu)$, $A(\mu)$, and $B(\mu)$;\\
\textbf{Step 2.} Compute the unique matrix solution $\hat{M}^{(xt)}(y, t, \mu)$ of~\eqref{eq:5.11a}--\eqref{eq:5.16};\\
\textbf{Step 3.} Examine the obtained solution at the spectral point $\mu = \mathrm{i}$:
\begin{equation}\label{eq:5.17}
\hat{M}^{(xt)}(y,t,\mu) = \begin{pmatrix} \hat{a}_1(y,t) & 0 \\ 0 & \hat{a}_1^{-1}(y,t) \end{pmatrix} + (\mu-\ii)\begin{pmatrix} 0 & \hat{a}_2(y,t) \\ \hat{a}_3(y,t) & 0 \end{pmatrix} + O((\mu-\ii)^2)
\end{equation}
and at $\mu=\infty$:
\begin{equation}\label{eq:5.18}
\hat{M}^{(xt)}(y,t,\mu) = I + \frac{1}{\mu}\begin{pmatrix} \hat{\zeta}_1(y,t) & \hat{\eta}_2(y,t) \\ \hat{\eta}_1(y,t) & -\hat{\zeta}_2(y,t) \end{pmatrix} + O\left(\frac{1}{\mu^2}\right).
\end{equation}
\textbf{Step 4.} Define the reconstructed functions $\hat{\tilde{u}}(y,t)$, $\hat{\tilde{u}}_x(y,t)$, $\hat{\tilde{v}}(y,t)$, $\hat{\tilde{v}}_x(y,t)$, $\hat{\tilde{m}}(y,t)$, and $\hat{\tilde{n}}(y,t)$ from these expansions. Comparing \eqref{eq:5.9} and \eqref{eq:5.17}, we observe that
\[
\hat{a}_1(y,t) = \left(\frac{\hat{\tilde{m}}(y,t)}{\hat{\tilde{n}}(y,t)}\right)^{1/4}\ee^{-\frac{1}{2}(y - x(y,t) - \nu(0))},
\]
which implies $\sqrt{\frac{\hat{\tilde{m}}(y,t)}{\hat{\tilde{n}}(y,t)}} = \hat{a}_1(y,t)^2\ee^{y - x(y,t) - \nu(0)}$. From the off-diagonal entries in \eqref{eq:5.9} and \eqref{eq:5.17}, we obtain
\begin{subequations}\label{eq:5.19}
\begin{align}
\hat{\tilde{u}}(y,t) - \hat{\tilde{u}}_x(y,t) &= \hat{a}_1(y,t)^2\ee^{y - x(y,t) - \nu(0)}\bigl(1 - \hat{a}_2(y,t)\hat{a}_1(y,t)\bigr) - 1, \label{eq:5.19a}\\[6pt]
\hat{\tilde{v}}(y,t) + \hat{\tilde{v}}_x(y,t) &= \hat{a}_1(y,t)^{-2}\ee^{-(y - x(y,t) - \nu(0))}\bigl(1 - \hat{a}_3(y,t)\hat{a}_1^{-1}(y,t)\bigr) - 1. \label{eq:5.19b}
\end{align}
\end{subequations}
Taking the logarithmic derivative of $\hat{a}_1(y,t)$ with respect to $y$, and combining it with the expansion \eqref{eq:5.18} at $\mu=\infty$ where $\hat{\eta}_2(y,t) = 1 - \frac{1}{\hat{\tilde{\rho}}(y,t) + 2\hat{\tilde{r}}_1(y,t)}$, we decouple the two momentum variables:
\begin{subequations}\label{eq:5.20}
\begin{align}
\hat{\tilde{m}}(y,t) &= \frac{1}{1-\hat{\eta}_2(y,t)}\left(1 + 2\frac{\partial}{\partial y}\ln\hat{a}_1(y,t)\right)^{-1}, \label{eq:5.20a}\\[6pt]
\hat{\tilde{n}}(y,t) &= \frac{1}{1-\hat{\eta}_2(y,t)}\left(1 - 2\frac{\partial}{\partial y}\ln\hat{a}_1(y,t)\right)^{-1}. \label{eq:5.20b}
\end{align}
\end{subequations}
Then, the geometric mean momentum is given by
\begin{equation}\label{eq:5.21}
\hat{\tilde{\rho}}(y,t) := \sqrt{\hat{\tilde{m}}(y,t)\hat{\tilde{n}}(y,t)} = \frac{1}{1-\hat{\eta}_2(y,t)}\left(1 - 4\left(\frac{\partial}{\partial y}\ln\hat{a}_1(y,t)\right)^2\right)^{-1/2}.
\end{equation}
By comparison with~\eqref{eq:5.10}, we introduce $x(y, t)$ via the solution to the problem stated below:
\begin{equation}\label{eq:5.22}
\frac{\partial x}{\partial y} = \frac{1}{\hat{\tilde{\rho}}(y,t)},
\end{equation}
\begin{equation}\label{eq:5.23}
x(\eta(t), t) = 0,
\end{equation}
where $\eta(t) := -\int_0^t (\tilde{\rho}\tilde{\omega})(0,\tau)\dd\tau$. Then
\begin{equation}\label{eq:5.24a}
\tilde{u}(x,t) = \hat{\tilde{u}}(y(x,t), t), \qquad \tilde{v}(x,t) = \hat{\tilde{v}}(y(x,t), t),
\end{equation}
\begin{equation}\label{eq:5.24b}
\tilde{m}(x,t) = \hat{\tilde{m}}(y(x,t), t), \qquad \tilde{n}(x,t) = \hat{\tilde{n}}(y(x,t), t).
\end{equation}
\end{proof}

\begin{remark}\label{rem:algebraic_x}
Notice that $x(y,t)$ can also be introduced directly via the purely algebraic relation
\begin{equation}\label{eq:5.25}
x(y,t) = y + 2\ln\hat{a}_1(y,t) - \nu(0) - \frac{1}{2}\ln\left(\frac{\hat{\tilde{m}}(y,t)}{\hat{\tilde{n}}(y,t)}\right).
\end{equation}
In the scalar reduction where $\tilde{v}\equiv\tilde{u}$ (so that $\hat{\tilde{n}}\equiv\hat{\tilde{m}}$), the ratio $\hat{\tilde{m}}/\hat{\tilde{n}}$ equals $1$, and formula \eqref{eq:5.25} reduces identically to the scalar result (5.25) in \cite{KS2026}.
\end{remark}

\section{The 2mCH System in Terms of $y,t$: Lax Pair and RH Formulation}

\subsection{Lax Representation in $y,t$-Coordinates}

The new space variable $y = y(x,t)$ introduced in~equation \eqref{eq:5.10} is the solution of the system of equations
\begin{subequations}\label{eq:6.1}
\begin{align}
y_x &= \tilde{\rho}, \label{eq:6.1a}\\
y_t &= -\tilde{\rho}\tilde{\omega} \label{eq:6.1b}
\end{align}
\end{subequations}
fixed by the condition $y(0,0) = 0$. This system is compatible owing to the conservation law $\tilde{\rho}_t + (\tilde{\rho}\tilde{\omega})_x = 0$ with $\tilde{\rho} = \sqrt{\tilde{m}\tilde{n}}$. Next, taking partial derivatives of the relation $x(y(x, t), t) = x$ yields the differential equations governing the inverse change of variables $x = x(y, t)$:
\begin{subequations}\label{eq:6.2}
\begin{align}
x_y(y,t) &= \frac{1}{\hat{\tilde{\rho}}(y,t)}, \label{eq:6.2a}\\
x_t(y,t) &= \hat{\tilde{\omega}}(y,t), \label{eq:6.2b}
\end{align}
\end{subequations}
where $\hat{\tilde{\rho}}(y,t) = \tilde{\rho}(x(y,t),t)$, $\hat{\tilde{m}}(y,t) = \tilde{m}(x(y,t),t)$, $\hat{\tilde{n}}(y,t) = \tilde{n}(x(y,t),t)$, and $\hat{\tilde{\omega}}(y,t) = \tilde{\omega}(x(y,t),t)$.
\begin{proposition}\label{prop:2mch_yt}
Assume that $(\tilde{u}(x, t), \tilde{v}(x, t))$, $\tilde{\omega}(x, t)$, and $(\tilde{m}(x, t), \tilde{n}(x, t))$ form a solution of the 2mCH system, while $y(x, t)$ obeys~\eqref{eq:6.1}. If we transform to the $(y, t)$ coordinates and set $\hat{\tilde{m}}(y, t) := \tilde{m}(x, t)\big|_{x=x(y, t)}$, $\hat{\tilde{n}}(y, t) := \tilde{n}(x, t)\big|_{x=x(y, t)}$, $\hat{\tilde{u}}(y, t) := \tilde{u}(x, t)\big|_{x=x(y, t)}$, $\hat{\tilde{v}}(y, t) := \tilde{v}(x, t)\big|_{x=x(y, t)}$, $\hat{\tilde{q}}_1(y, t) := \tilde{u}_x(x, t)\big|_{x=x(y, t)}$, and $\hat{\tilde{q}}_2(y, t) := \tilde{v}_x(x, t)\big|_{x=x(y, t)}$, then the 2mCH system takes the following form:
\begin{subequations}\label{eq:6.3}
\begin{align}
&(\hat{\tilde{m}}^{-1})_t(y,t) = 2\hat{\tilde{q}}_1(y,t)\frac{\hat{\tilde{n}}(y,t)}{\hat{\tilde{m}}(y,t)}, \label{eq:6.3a}\\
&(\hat{\tilde{n}}^{-1})_t(y,t) = 2\hat{\tilde{q}}_2(y,t)\frac{\hat{\tilde{m}}(y,t)}{\hat{\tilde{n}}(y,t)}, \label{eq:6.3b}\\
&\hat{\tilde{m}}(y,t) = \hat{\tilde{u}}(y,t) - \hat{\tilde{q}}_{1y}(y,t)\hat{\tilde{\rho}}(y,t) + 1, \ \ \ \ \ \ \hat{\tilde{q}}_1(y,t) = \hat{\tilde{u}}_y(y,t)\hat{\tilde{\rho}}(y,t), \label{eq:6.3c}\\
&\hat{\tilde{n}}(y,t) = \hat{\tilde{v}}(y,t) - \hat{\tilde{q}}_{2y}(y,t)\hat{\tilde{\rho}}(y,t) + 1, \ \ \ \ \ \ \ \hat{\tilde{q}}_2(y,t) = \hat{\tilde{v}}_y(y,t)\hat{\tilde{\rho}}(y,t), \label{eq:6.3d}
\end{align}
\end{subequations}
where $\hat{\tilde{\rho}}(y,t) = \sqrt{\hat{\tilde{m}}(y,t)\hat{\tilde{n}}(y,t)}$.
\end{proposition}

\begin{proof}
Differentiating $\hat{\tilde{m}}(y,t) = \tilde{m}(x(y,t),t)$ with respect to $t$ gives
\[
\hat{\tilde{m}}_t = (\tilde{m}_x x_t + \tilde{m}_t)\big|_{x=x(y,t)}.
\]
Substituting $\tilde{m}_t = -(\tilde{\omega}\tilde{m})_x$ and $x_t = \hat{\tilde{\omega}}$ yields $\hat{\tilde{m}}_t = -\hat{\tilde{m}}\tilde{\omega}_x\big|_{x=x(y,t)}$. Using $\tilde{\omega} = (\tilde{u}-\tilde{u}_x+1)(\tilde{v}+\tilde{v}_x+1) - 1$, its $x$-derivative is $\tilde{\omega}_x = 2\tilde{u}_x\tilde{n} = 2\hat{\tilde{q}}_1\hat{\tilde{n}}$, which leads directly to $\hat{\tilde{m}}_t = -2\hat{\tilde{q}}_1\hat{\tilde{m}}\hat{\tilde{n}}$. Multiplying by $-\hat{\tilde{m}}^{-2}$ gives \eqref{eq:6.3a}. Equation \eqref{eq:6.3b} follows identically by exchanging the roles of $\tilde{m}$ and $\tilde{n}$.

Next, substituting $x_y = \hat{\tilde{\rho}}^{-1}$ from \eqref{eq:6.2a} into $\hat{\tilde{u}}_y(y,t) = (\tilde{u}_x x_y)\big|_{x=x(y,t)}$ gives $\hat{\tilde{q}}_1 = \hat{\tilde{u}}_y\hat{\tilde{\rho}}$ in \eqref{eq:6.3c}. Similarly, $\hat{\tilde{q}}_{1y}(y,t) = (\tilde{u}_{xx}x_y)\big|_{x=x(y,t)}$ implies $\tilde{u}_{xx} = \hat{\tilde{q}}_{1y}\hat{\tilde{\rho}}$, which, combined with $\tilde{m} = \tilde{u}-\tilde{u}_{xx}+1$, gives the first equality of \eqref{eq:6.3c}. Relations \eqref{eq:6.3d} follow in the same way for $\hat{\tilde{v}}$.
\end{proof}

\begin{remark}\label{rem:yt_compatibility}
Introducing $\hat{\tilde{\omega}}(y,t) := (\hat{\tilde{u}}-\hat{\tilde{q}}_1+1)(\hat{\tilde{v}}+\hat{\tilde{q}}_2+1) - 1$, equations \eqref{eq:6.3} imply
\begin{equation}\label{eq:6.4}
(\hat{\tilde{\rho}}^{-1})_t(y,t) = \hat{\tilde{\omega}}_y(y,t).
\end{equation}
\end{remark}

\begin{proposition}\label{prop:reverse_change}
Let $\hat{\tilde{u}}(y,t)$, $\hat{\tilde{v}}(y,t)$, $\hat{\tilde{m}}(y,t)$, $\hat{\tilde{n}}(y,t)$, $\hat{\tilde{q}}_1(y,t)$, and $\hat{\tilde{q}}_2(y,t)$ satisfy \eqref{eq:6.3} and let $x(y,t)$ be such that \eqref{eq:6.2} holds. Define $\tilde{u}(x,t) := \hat{\tilde{u}}(y(x,t),t)$, $\tilde{v}(x,t) := \hat{\tilde{v}}(y(x,t),t)$, $\tilde{m}(x,t) := \hat{\tilde{m}}(y(x,t),t)$, $\tilde{n}(x,t) := \hat{\tilde{n}}(y(x,t),t)$, $\tilde{u}_x(x,t) := \hat{\tilde{q}}_1(y(x,t),t)$, and $\tilde{v}_x(x,t) := \hat{\tilde{q}}_2(y(x,t),t)$. Then the 2mCH system holds for $(\tilde{u},\tilde{v})$, $(\tilde{m},\tilde{n})$, and $\tilde{\omega} = (\tilde{u}-\tilde{u}_x+1)(\tilde{v}+\tilde{v}_x+1) - 1$.
\end{proposition}

We now turn to expressing the original Lax system in terms of the transformed coordinates $(y, t)$.

\begin{proposition}\label{prop:lax_yt}
Under the coordinate transformation to $(y, t)$, the Lax pair~\eqref{eq:2.2} becomes
\begin{subequations}\label{eq:6.5}
\begin{align}
&\hat{\Psi}_y + \frac{\ii(\mu^2-1)}{4\mu}\sigma_3\hat{\Psi} = \tilde{U}\hat{\Psi}, \label{eq:6.5a}\\
&\hat{\Psi}_t - \frac{2\ii(\mu^2-1)\mu}{(\mu^2+1)^2}\sigma_3\hat{\Psi} = \tilde{V}\hat{\Psi}, \label{eq:6.5b}
\end{align}
with
\begin{equation}\label{eq:6.5c}
\tilde{U}(y,t,\mu) = \frac{\ii f_1(y,t)}{\mu-1}\begin{pmatrix} 1 & -1 \\ 1 & -1 \end{pmatrix} + \frac{\ii f_1(y,t)}{\mu+1}\begin{pmatrix} 1 & 1 \\ -1 & -1 \end{pmatrix} + \ii f_1(y,t)\begin{pmatrix} 0 & -1 \\ 1 & 0 \end{pmatrix},
\end{equation}
\begin{align}\label{eq:6.5d}
\tilde{V}(y,t,\mu) &= \frac{\ii g_0(y,t)}{\mu-1}\begin{pmatrix} 1 & -1 \\ 1 & -1 \end{pmatrix} + \frac{\ii g_0(y,t)}{\mu+1}\begin{pmatrix} 1 & 1 \\ -1 & -1 \end{pmatrix} \nonumber\\
&\quad + \frac{1}{\mu-\ii}\begin{pmatrix} 0 & g_1(y,t) \\ g_2(y,t) & 0 \end{pmatrix} + \frac{1}{\mu+\ii}\begin{pmatrix} 0 & g_2(y,t) \\ g_1(y,t) & 0 \end{pmatrix},
\end{align}
and
\begin{equation}\label{eq:6.5e}
f_1 = -\frac{\hat{\tilde{\rho}}-1+2\hat{\tilde{r}}_1}{2\hat{\tilde{\rho}}}, \quad
g_0 = \hat{\tilde{u}}_+, \quad
g_1 = -\hat{\tilde{u}}_+ - \hat{\tilde{u}}_-, \quad
g_2 = \hat{\tilde{u}}_+ - \hat{\tilde{u}}_-.
\end{equation}
\end{subequations}
\end{proposition}

\begin{proof}
Introducing $\hat{\Psi}(y,t,\mu) = \tilde{\Phi}_\infty(x(y,t),t,\mu)$ and taking into account \eqref{eq:6.2a} and \eqref{eq:6.2b}, we have $\hat{\Psi}_y = x_y\tilde{\Phi}_{\infty x} = \frac{1}{\hat{\tilde{\rho}}}\tilde{\Phi}_{\infty x}$ and $\hat{\Psi}_t = x_t\tilde{\Phi}_{\infty x} + \tilde{\Phi}_{\infty t} = \hat{\tilde{\omega}}\tilde{\Phi}_{\infty x} + \tilde{\Phi}_{\infty t}$. Substituting (2.3a) and (2.3b) and performing partial fraction decompositions with $\lambda = -\frac{\mu^2+1}{2\mu}$ and $\sqrt{1-\lambda^2} = \frac{\ii(\mu^2-1)}{2\mu}$ directly yields \eqref{eq:6.5}.
\end{proof}

\subsection{RH Formulation in Terms of $y, t$}

\begin{figure}[htbp]
\centering
\begin{tikzpicture}[scale=1.2,>=stealth]
  \draw[thick] (-3.2,0) -- (3.2,0) node[right] {$\re\mu$};
  \draw[thick] (0,-2.2) -- (0,2.2) node[above] {$\im\mu$};
  \draw[thick] (0.8,0) circle (1.13);
  \draw[thick] (-0.8,0) circle (1.13);
  \fill (0.8,0) circle (1.4pt) node[below right=-1pt] {$1$};
  \fill (-0.8,0) circle (1.4pt) node[below left=-1pt] {$-1$};
  \fill[red] (0,0.8) circle (1.5pt) node[above right=-1pt] {$\ii$};
  \fill[red] (0,-0.8) circle (1.5pt) node[below right=-1pt] {$-\ii$};
  \node at (1.35,0.55) {$D_1$};
  \node at (-1.35,0.55) {$D_1$};
  \node at (0,1.55) {$D_2$};
  \node at (0,-1.55) {$D_2$};
  \draw[thick,decoration={markings, mark=at position 0.5 with {\arrow{>}}},postaction={decorate}] (-3.2,0) -- (-2.0,0);
  \draw[thick,decoration={markings, mark=at position 0.5 with {\arrow{<}}},postaction={decorate}] (-1.6,0) -- (-0.2,0);
  \draw[thick,decoration={markings, mark=at position 0.5 with {\arrow{>}}},postaction={decorate}] (0.2,0) -- (1.6,0);
  \draw[thick,decoration={markings, mark=at position 0.5 with {\arrow{>}}},postaction={decorate}] (2.0,0) -- (3.2,0);
  \draw[thick,decoration={markings, mark=at position 0.25 with {\arrow{>}}},postaction={decorate}] (0.8,0) circle (1.13);
  \draw[thick,decoration={markings, mark=at position 0.75 with {\arrow{>}}},postaction={decorate}] (-0.8,0) circle (1.13);
\end{tikzpicture}
\caption{The oriented contour $\Gamma$ and domains $D_1, D_2$ for the abstract RH problem.}
\label{fig:gamma_contour}
\end{figure}
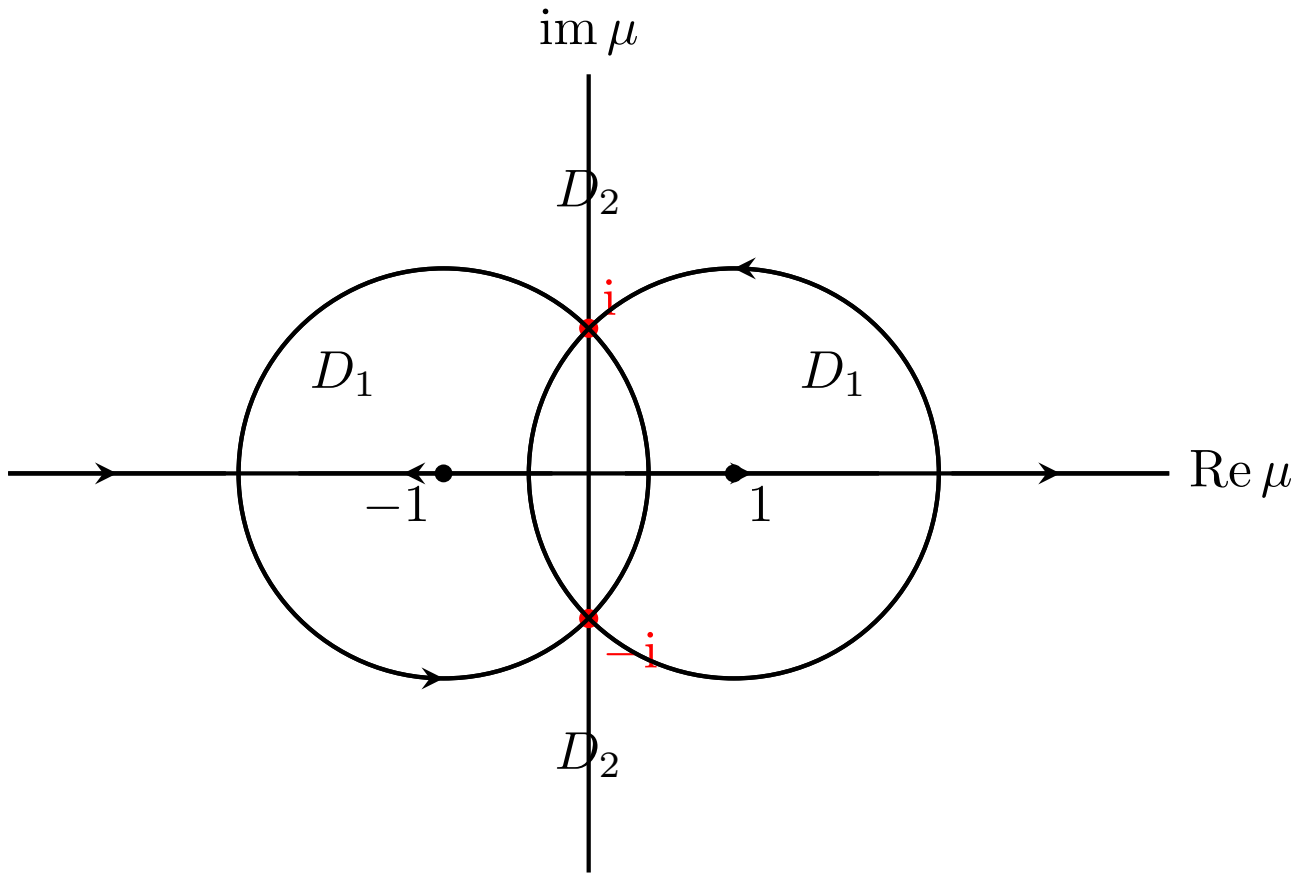

Motivated by the behavior of the Jost solutions, our aim below is to show how to construct a solution to the 2mCH system in $(y, t)$ coordinates from a Riemann--Hilbert (RH) problem depending on the parameters $y$ and $t$. Consider a directed contour $\Gamma$ in the complex plane $\mathcal{C}$ that remains unchanged under the maps $\mu \mapsto -\mu$, $\mu \mapsto \bar{\mu}$, and $\mu \mapsto \mu^{-1}$. As illustrated in Figure~\ref{fig:gamma_contour}, the complement of $\Gamma$ decomposes into $D_1$ and $D_2$ (that is, $D_1 \cup D_2 = \mathcal{C} \setminus \Gamma$), such that $\Gamma$ bounds $D_1$ in the counterclockwise sense and $D_2$ in the clockwise sense.

We now formulate the RH problem with $(y, t)$ serving as parameters: the aim is to construct a matrix function $\hat{M}(y, t, \mu)$ of size $2 \times 2$, piecewise meromorphic on $\mathcal{C} \setminus \Gamma$, that meets the requirements specified below:
\begin{itemize}
\item \emph{Jump condition:}
\begin{equation}\label{eq:6.6}
\hat{M}_+(y,t,\mu) = \hat{M}_-(y,t,\mu)\hat{J}(y,t,\mu), \qquad \mu\in\Gamma,
\end{equation}
where $\hat{J}(y,t,\mu) = \ee^{-\hat{\tilde{p}}(y,t,\mu)\sigma_3}J_0(\mu)\ee^{\hat{\tilde{p}}(y,t,\mu)\sigma_3}$ with $\hat{\tilde{p}}(y,t,\mu) = \frac{\ii(\mu^2-1)}{2\mu}\left(\frac{1}{2}y - \frac{4\mu^2}{(\mu^2+1)^2}t\right)$ and some $J_0(\mu)$ satisfying $\det J_0(\mu)\equiv 1$,
\begin{equation}\label{eq:6.7}
J_0(\mu) = I + O\left(\frac{1}{\mu}\right), \qquad \mu\to\infty.
\end{equation}
If $\ii\in\Gamma$, we additionally assume that
\begin{equation}\label{eq:6.8}
J_0(\mu) = I + O(\mu-\ii), \qquad \mu\to\ii.
\end{equation}
\item \emph{Normalization condition:}
\begin{equation}\label{eq:6.9}
\hat{M}(y,t,\mu) = I + O\left(\frac{1}{\mu}\right), \qquad \mu\to\infty.
\end{equation}
\item \emph{Symmetry conditions:}
\begin{equation}\label{eq:6.10}
\hat{M}(\bar{\mu}) = \sigma_1\overline{\hat{M}(\mu)}\sigma_1, \qquad
\hat{M}(-\mu) = \sigma_2\hat{M}(\mu)\sigma_2, \qquad
\hat{M}(\mu^{-1}) = \sigma_1\hat{M}(\mu)\sigma_1,
\end{equation}
where $\hat{M}(\mu) \equiv \hat{M}(y,t,\mu)$.
\item \emph{Singularity conditions at $\pm 1$:}
\begin{equation}\label{eq:6.11}
\hat{M}(y,t,\mu) = \begin{cases}
\dfrac{\ii\alpha_+(y,t)}{2(\mu-1)}\begin{pmatrix} -c & 1 \\ -c & 1 \end{pmatrix} + O(1), & \mu\to 1, \ \im\mu > 0, \\[10pt]
-\dfrac{\ii\alpha_+(y,t)}{2(\mu+1)}\begin{pmatrix} c & 1 \\ -c & -1 \end{pmatrix} + O(1), & \mu\to -1, \ \im\mu > 0,
\end{cases}
\end{equation}
with nonspecified $\alpha_+(y,t)\in\RR$.
\item \emph{Residue conditions:}
\begin{align}
\Res_{\mu_j} \hat{M}^{(1)}(y,t,\mu) &= c_j\hat{M}^{(2)}(y,t,\mu_j)\ee^{-2\hat{\tilde{p}}(y,t,\mu_j)}, \qquad \mu_j\in D_1, \label{eq:6.12}\\
\Res_{-\bar{\mu}_j} \hat{M}^{(2)}(y,t,\mu) &= \bar{c}_j\hat{M}^{(1)}(y,t,-\bar{\mu}_j)\ee^{2\hat{\tilde{p}}(y,t,-\bar{\mu}_j)}, \qquad -\bar{\mu}_j\in D_2, \label{eq:6.13}
\end{align}
with some $\{\mu_j\}, \{c_j\}$ such that the set $\{\mu_j\}$ is symmetric under $\mu\mapsto -\frac{1}{\mu}$ ($c_{-1/\mu_j} = -\mu_j^2 c_{\mu_j}$) and $\mu\mapsto -\bar{\mu}$ ($c_{-\bar{\mu}_j} = \bar{c}_{\mu_j}$).
\end{itemize}

\begin{remark}\label{rem:diagonal_i}
The symmetries \eqref{eq:6.10} together with \eqref{eq:6.8} imply that
\[
\hat{M}(y,t,\mu) = \begin{pmatrix} \phi(y,t) & 0 \\ 0 & \phi^{-1}(y,t) \end{pmatrix} + O(\mu-\ii) \qquad \text{as }\mu\to\ii.
\]
\end{remark}

\begin{proposition}\label{prop:abstract_det}
For any matrix function $\hat{M}$ solving the RH problem~\eqref{eq:6.6}--\eqref{eq:6.13}, one necessarily has $\det \hat{M} \equiv 1$. Moreover, the problem~\eqref{eq:6.6}--\eqref{eq:6.13} admits at most one solution.
\end{proposition}

We now suppose that~ \eqref{eq:6.6}--\eqref{eq:6.13} possesses a solution $\hat{M}(y, t, \mu)$ depending differentiably on $y$ and $t$.

\begin{proposition}\label{prop:abstract_representation}
A solution of the 2mCH system in the coordinates $(y, t)$ can be derived by taking the values of $\hat{M}(y, t, \mu)$ at specific points in $\mathcal{C}$
\end{proposition}

We first define the following $2\times 2$-matrix function
\begin{equation}\label{eq:6.15}
\hat{\Psi}(y,t,\mu) := \hat{M}(y,t,\mu)\ee^{-\hat{p}(y,t,\mu)\sigma_3}, \qquad \hat{\tilde{p}}(y,t,\mu) = \frac{\ii(\mu^2-1)}{2\mu}\left(\frac{1}{2}y - \frac{4\mu^2}{(\mu^2+1)^2}t\right),
\end{equation}
and show that $\hat{\Psi}(y,t,\mu)$ satisfies the system of differential equations
\begin{equation}\label{eq:6.14}
\hat{\Psi}_y = \hat{U}\hat{\Psi}, \qquad \hat{\Psi}_t = \hat{V}\hat{\Psi},
\end{equation}
where $\hat{U}$ and $\hat{V}$ have the same rational dependence on $\mu$ as in \eqref{eq:6.5a} and \eqref{eq:6.5b}.

\begin{proposition}\label{prop:U_hat}
Suppose $\hat{M}(y, t, \mu)$ solves the RH problem~\eqref{eq:6.6}--\eqref{eq:6.13}. Then the function $\hat{\Psi}(y, t, \mu)$ introduced in~\eqref{eq:6.15} obeys the differential equation
    \[
        \partial_y \hat{\Psi} = \hat{U}\hat{\Psi},
    \]
    where $\hat{U}$ is expressed as $\hat{U} = \tilde{U} - \frac{\mathrm{i}}{4}\big(\mu - \mu^{-1}\big)\sigma_3$, with $\tilde{U}$ taking the structure in~\eqref{eq:6.5c} and the coefficient $f_1$ specified by
    \[
        f_1(y, t) = -\frac{1}{2}\eta_2(y, t) \in \mathcal{R}.
    \]
    Here, $\eta_2(y, t)$ is obtained from the asymptotic behavior of $\hat{M}(y, t, \mu)$ as $\mu \to \infty$:
    \[
        \hat{M}(y, t, \mu) = I + \mu^{-1}
        \begin{pmatrix}
            \xi(y, t) & \eta_2(y, t) \\
            \eta_2(y, t) & -\xi(y, t)
        \end{pmatrix}
        + O\!\left(\mu^{-2}\right).
    \]
\end{proposition}

\begin{proposition}\label{prop:V_hat}
With respect to $t$, the function $\hat{\Psi}(y, t, \mu)$ given by~\eqref{eq:6.15} solves
\begin{equation}\label{eq:6.16}
\partial_t \hat{\Psi} = \hat{V}\hat{\Psi},
\end{equation}
in which $\hat{V} = \tilde{V} + \frac{2\mathrm{i}\mu(\mu^2 - 1)}{(\mu^2 + 1)^2}\sigma_3$. Here, $\tilde{V}$ follows the representation~\eqref{eq:6.5d}, while the quantities $(g_1, g_2) = (\gamma_1, \gamma_2)$ are recovered by examining $\hat{M}(y, t, \mu)$ as $\mu \to \mathrm{i}$:
\begin{subequations}\label{eq:6.17}
\begin{equation}\label{eq:6.17a}
\hat{M}(\mu) = \begin{pmatrix} a_1 & 0 \\ 0 & a_1^{-1} \end{pmatrix} + \begin{pmatrix} 0 & a_2 \\ a_3 & 0 \end{pmatrix}(\mu-\ii) + O((\mu-\ii)^2), \qquad \mu\to\ii,
\end{equation}
\begin{equation}\label{eq:6.17b}
\gamma_1 := 2a_2 a_1 \in \RR,
\end{equation}
\begin{equation}\label{eq:6.17c}
\gamma_2 := -2a_3 a_1^{-1} \in \RR,
\end{equation}
\end{subequations}
and the coefficient $g_0 = \beta_2$ determined by evaluating $\hat{M}(y,t,\mu)$ as $\mu\to 1$:
\[
\hat{M}(y,t,\mu) = \frac{\ii\alpha_+(y,t)}{2(\mu-1)}\begin{pmatrix} -c & 1 \\ -c & 1 \end{pmatrix} + \begin{pmatrix} n(y,t) & m(y,t) \\ f(y,t) & g(y,t) \end{pmatrix} + O(\mu-1), \qquad \mu\to 1,\ \mu\in\CC^+;
\]
\[
\beta_2 := \frac{1}{2}\bigl(\alpha_{+t}(-cn+f) + \alpha_+(-cn_t+f_t) - c\alpha_+^2\bigr),
\]
\[
\beta_1 := \frac{1}{2}\bigl(\alpha_{+y}(-cn+f) + \alpha_+(-cn_y+f_y) - c\alpha_+^2\bigr).
\]
\end{proposition}

We now verify that the integrability condition
\begin{equation}\label{eq:6.18}
\hat{U}_t - \hat{V}_y + [\hat{U}, \hat{V}] = 0
\end{equation}
leads to the 2mCH system in the $(y, t)$ coordinates. Analyzing~\eqref{eq:6.18} at the singularities $\mu = 1$, $\mu = \mathrm{i}$, and $\mu = \infty$, one derives a coupled set of differential and algebraic relations linking $\beta_1, \beta_2, \gamma_1, \gamma_2$, and $\eta_2$.

\begin{proposition}\label{prop:compatibility_coeffs}
Suppose the functions $\beta_1, \beta_2, \gamma_1, \gamma_2, \eta_2$ of $(y, t)$ are extracted from $\hat{M}(y, t, \mu)$ as specified in Propositions~\ref{prop:U_hat} and \ref{prop:V_hat}. Then these quantities obey the system below:
\begin{subequations}\label{eq:6.19}
\begin{align}
&\beta_{1t} + \frac{\gamma_1+\gamma_2}{2} = 0, \label{eq:6.19a}\\
&\beta_2 - \frac{\gamma_2-\gamma_1}{2} = 0, \label{eq:6.19b}\\
&(\gamma_1-\gamma_2)_y - (1+2\beta_1)(\gamma_1+\gamma_2) = 0, \label{eq:6.19c}\\
&(\gamma_2+\gamma_1)_y + 4\beta_1 - (1+2\beta_1)(\gamma_1-\gamma_2) = 0, \label{eq:6.19d}\\
&\beta_1 = -\frac{\eta_2}{2}. \label{eq:6.19e}
\end{align}
\end{subequations}
\end{proposition}

\begin{proposition}\label{prop:recovery_yt}
Let $\hat{\tilde{\rho}}(y,t)$, $\hat{\tilde{u}}_+(y,t)$, $\hat{\tilde{u}}_-(y,t)$, and the reconstructed potentials be defined in terms of $\eta_2, \gamma_1$, and $\gamma_2$ as follows:
\begin{equation}\label{eq:6.20}
\hat{\tilde{\rho}}(y,t) = (1-\eta_2(y,t))^{-1}, \qquad
\hat{\tilde{u}}_+(y,t) = \frac{\gamma_2(y,t)-\gamma_1(y,t)}{2}, \qquad
\hat{\tilde{u}}_-(y,t) = -\frac{\gamma_2(y,t)+\gamma_1(y,t)}{2}.
\end{equation}
Then, equations \eqref{eq:6.19} reduce to the 2mCH system \eqref{eq:6.3}.
\end{proposition}

Next, we invert the coordinate mapping via $(y, t) \mapsto (x, t)$ by setting
\begin{equation}\label{eq:6.21}
x(y,t) = \int_{\eta(t)}^y (1-\hat{\eta}_2)(\xi,t)\dd\xi.
\end{equation}
Indeed, it is immediate from the definition that $x(\eta(t),t) = 0$, and \eqref{eq:6.2a} is satisfied. Moreover, differentiating \eqref{eq:6.21} with respect to $t$ and using \eqref{eq:6.4} yields \eqref{eq:6.2b}.

\begin{remark}\label{rem:yt_conclusion}
Substituting the expressions for $\gamma_1$ and $\gamma_2$ from \eqref{eq:6.17} into \eqref{eq:6.20} yields the representation formulas \eqref{eq:5.19a}--\eqref{eq:5.19b}. Then, $\tilde{u}(x,t) = \hat{\tilde{u}}(y(x,t),t)$, $\tilde{v}(x,t) = \hat{\tilde{v}}(y(x,t),t)$, $\tilde{m}(x,t) = \hat{\tilde{m}}(y(x,t),t)$, and $\tilde{n}(x,t) = \hat{\tilde{n}}(y(x,t),t)$ satisfy the 2mCH system by Proposition~\ref{prop:reverse_change}.
\end{remark}

\section{IBV Problem}

For definiteness, we consider the generic case with $\tilde{C}=0$ in~\eqref{eq:5.13} and assume that the zeros of $a(\mu)$, $A(\mu)$, and $d(\mu)$ are simple and mutually disjoint. Moreover, we assume that the initial and boundary data are smooth and that the initial data decay rapidly to $0$ as $x\to\infty$.

\begin{proposition}\label{prop:main_IBVP}
Assume that $\tilde{u}_0(x)$ and $\tilde{v}_0(x)$ are smooth on $[0, \infty)$, while $\{v_j(t), w_j(t)\}_{j=0}^2$ are smooth on $[0, T]$, and suppose they fulfill the requirements stated below:
\begin{enumerate}
\item \emph{Internal consistency relations:}
\begin{enumerate}
\item[(i)] for every $j \in \{0, 1, 2\}$, one has $\big(v_j(0), w_j(0)\big) = \big(\partial_x^j \tilde{u}_0(0), \partial_x^j \tilde{v}_0(0)\big)$;
\item[(ii)] whenever $\omega_0$ vanishes throughout the interval $(T_1, T_2)$, it follows that
\begin{align*}
m_{0t}(t) + \bigl(m_0(t)(w_0(t)+w_1(t)+1) - n_0(t)(v_0(t)-v_1(t)+1)\bigr)m_0(t) &= 0, \\
n_{0t}(t) + \bigl(m_0(t)(w_0(t)+w_1(t)+1) - n_0(t)(v_0(t)-v_1(t)+1)\bigr)n_0(t) &= 0
\end{align*}
for $t\in(T_1, T_2)$, where $m_0(t) := v_0(t)-v_2(t)+1$ and $n_0(t) := w_0(t)-w_2(t)+1$.
\end{enumerate}
\item \emph{Sign-preserving condition:}
\[
\omega_0(t) = (v_0(t)-v_1(t)+1)(w_0(t)+w_1(t)+1) - 1 \le 0.
\]
\item \emph{Global consistency of initial and boundary data:}
derived from the given data through the direct problems in $x$ and $t$, the spectral functions $a(\mu), b(\mu), A(\mu), B(\mu)$ fulfill the global identities~~\eqref{eq:2.30} and~\eqref{eq:2.31}.
\item For every $t \in [0, T)$ and $y \in [\eta(t), \infty)$, the RH problem~\eqref{eq:5.11a}--\eqref{eq:5.16} admits a solution $\hat{M}^{(xt)}(y, t, \mu)$ enjoying the properties:
\begin{enumerate}
\item[(a)] it is differentiable with respect to $y$ and $t$;
\item[(b)] the functions $\hat{\eta}_2(y,t)$ and $\hat{a}_j(y,t)$ obtained from $\hat{M}^{(xt)}(y,t,\mu)$ (see~\eqref{eq:5.17} and~\eqref{eq:5.18}) are differentiable with respect to $y$ and $t$ and decay rapidly as $y\to\infty$;
\item[(c)] the reconstructed momentum densities satisfy
\[
\hat{\tilde{m}}(y,t) > 0, \qquad \hat{\tilde{n}}(y,t) > 0 \qquad \text{for all }y\ge\eta(t)\text{ and }0\le t < T.
\]
\end{enumerate}
\end{enumerate}
Then, the IBV problem for the 2mCH system
\begin{subequations}\label{eq:7.1}
\begin{align}
&\tilde{m}_t = -(\tilde{\omega}\tilde{m})_x, \label{eq:7.1a}\\
&\tilde{n}_t = -(\tilde{\omega}\tilde{n})_x, \label{eq:7.1b}\\
&\tilde{m} = \tilde{u} - \tilde{u}_{xx} + 1, \qquad \tilde{n} = \tilde{v} - \tilde{v}_{xx} + 1, \label{eq:7.1c}\\
&\tilde{\omega} = (\tilde{u}-\tilde{u}_x+1)(\tilde{v}+\tilde{v}_x+1) - 1; \label{eq:7.1d}\\
&\tilde{u}(0,t) = v_0(t), \quad \tilde{u}_x(0,t) = v_1(t), \quad \tilde{u}_{xx}(0,t) = v_2(t), \label{eq:7.1e}\\
&\tilde{v}(0,t) = w_0(t), \quad \tilde{v}_x(0,t) = w_1(t), \quad \tilde{v}_{xx}(0,t) = w_2(t), \qquad 0\le t\le T; \label{eq:7.1f}\\
&\tilde{u}(x,0) = \tilde{u}_0(x), \quad \tilde{v}(x,0) = \tilde{v}_0(x), \qquad x\ge 0; \label{eq:7.1g}\\
&\tilde{u}(x,t) \to 0, \quad \tilde{v}(x,t) \to 0, \qquad x\to\infty, \quad 0\le t\le T \label{eq:7.1h}
\end{align}
\end{subequations}
possesses a unique solution $(\tilde{u}(x, t), \tilde{v}(x, t))$, admitting the parametric representation via $\hat{M}^{(xt)}(y, t, \mu)$ given by~\eqref{eq:5.19}, \eqref{eq:5.22}, \eqref{eq:5.24a}, and \eqref{eq:5.24b}.
\end{proposition}

\begin{proof}
We verify the equations, the initial conditions, and the boundary conditions in turn.

\medskip
\noindent\textbf{Step 1.} The equations in the interior follow fromthe reconstruction in Section~6.

\medskip
\noindent\textbf{Step 2.} For the initial data, we relate $\hat{M}^{(xt)}(y, t, \mu)\big|_{t=0}$ (from $\mathbf{RH}^{(xt)}$) to the $\mathbf{RH}^{(x)}$ solution $\hat{M}^{(x)}(y, \mu)$ via a product with an auxiliary matrix:
\[
P^{(x)}(y,\mu) = \ee^{-\hat{\tilde{p}}(y,0,\mu)\sigma_3}P_0^{(x)}(\mu)\ee^{\hat{\tilde{p}}(y,0,\mu)\sigma_3},
\]
where
\[
P_0^{(x)}(\mu) = \begin{cases}
\begin{pmatrix} 1 & 0 \\ -\dfrac{B^*(\mu)}{a(\mu)d(\mu)} & 1 \end{pmatrix}, & \mu\in\DD_+, \\[12pt]
\begin{pmatrix} 1 & -\dfrac{B(\mu)}{a^*(\mu)d^*(\mu)} \\ 0 & 1 \end{pmatrix}, & \mu\in\DD_-, \\[12pt]
I, & \text{otherwise}.
\end{cases}
\]
Hence, upon setting
\[
\hat{N}^{(xt)}(y,\mu) := \hat{M}^{(xt)}(y,0,\mu)P^{(x)}(y,\mu)
\]
our remaining task is to confirm that $\hat{N}^{(xt)}(y, \mu)$ fulfills the RH problem $\mathbf{RH}^{(x)}$:
\begin{enumerate}
\item The jump conditions across $\RR$ and the cancellation of jumps across the circular arcs of $\partial\DD_\pm$ match by construction.
\item Since $P_0^{(x)}(\mu) = I$ in $\cC_-\cup\cC_+$, the normalization condition at $\infty$ is satisfied.
\item In the generic case, we have $\frac{B^*(\mu)}{a(\mu)d(\mu)} = O(\mu\pm 1)$ as $\mu\to\mp 1$. Consequently, $P_0^{(x)}(\pm 1) = I$, and the structural conditions at $\mu=\mp 1$ match.
\item From the symmetries~\eqref{eq:3.2} and~\eqref{eq:3.9}, it follows that the symmetry conditions match.
\item Lastly, it remains to check the residue relations. Whenever $\mu \in \mathcal{D}_+$, one obtains
\begin{align*}
\hat{N}^{(xt)(1)}(y,\mu) &= \hat{M}^{(xt)(1)}(y,0,\mu) - \frac{B^*(\mu)\ee^{2\hat{\tilde{p}}(y,0,\mu)}}{a(\mu)d(\mu)}\hat{M}^{(xt)(2)}(y,0,\mu), \\
\hat{N}^{(xt)(2)}(y,\mu) &= \hat{M}^{(xt)(2)}(y,0,\mu).
\end{align*}
By virtue of~\eqref{eq:5.15}, any singularities of the first column at the roots $\mu = \kappa_j$ of $d(\mu)$ cancel out identically. On the other hand, at the roots $\mu = \mu_j$ of $a(\mu)$ lying on $|\mu| = 1 \subset \mathcal{D}_+$, the pole of $a(\mu)^{-1}$ renders the first column singular; employing $d(\mu_j) = -b(\mu_j)B^*(\mu_j)$ then yields precisely the residue relation~\eqref{eq:4.15}. A symmetric argument handles the singularities inside $\mathcal{D}_-$.
\end{enumerate}
It then follows directly from the uniqueness of $\mathbf{RH}^{(x)}$ (Proposition~\ref{prop:uniqueness_x}) that $\hat{M}^{(x)}(y, \mu) = \hat{M}^{(xt)}(y, 0, \mu)P^{(x)}(y, \mu)$.

Since $P_0^{(x)}(\mu) = I$ for sufficiently large $\mu$, relations~\eqref{eq:4.18} and~\eqref{eq:5.20} evaluated at $t=0$ imply that
\[
\hat{\tilde{m}}(y,0) = \hat{\tilde{m}}_0(y), \qquad \hat{\tilde{n}}(y,0) = \hat{\tilde{n}}_0(y).
\]
In addition, relations~\eqref{eq:4.18c} and~\eqref{eq:5.22} together yield $x(y, 0) = x(y)$, which implies $\tilde{m}(x, 0) = \tilde{m}_0(x)$ and $\tilde{n}(x, 0) = \tilde{n}_0(x)$. Coupling these identities with the Green formulas~\eqref{eq:4.19}, the asymptotic decay at $+\infty$, and the boundary values $\big(\tilde{u}(0, 0), \tilde{v}(0, 0)\big) = \big(\tilde{u}_0(0), \tilde{v}_0(0)\big)$, we uniquely recover $\tilde{u}(x, 0) = \tilde{u}_0(x)$ and $\tilde{v}(x, 0) = \tilde{v}_0(x)$.

\medskip
\noindent\textbf{Step 3.} We nowverify the boundary conditions. As in Step~2. Specifically, we establish a relation between $\hat{M}^{(xt)}(y,t,\mu)$ evaluated at $y=\eta(t)$ and the solution $\hat{M}^{(t)}(z,t,\mu)$ of the RH problem $\mathbf{RH}^{(t)}$ associated with the boundary data $\{v_j(t),w_j(t)\}_{j=0}^2$. This relation can be expressed via multiplication by an appropriate piecewise meromorphic matrix factor:
\[
P^{(t)}(t,\mu) = \ee^{-\hat{p}(\eta(t),t,\mu)\sigma_3}P_0^{(t)}(t,\mu)\ee^{\hat{\tilde{p}}(\eta(t),t,\mu)\sigma_3},
\]
with
\[
P_0^{(t)}(t,\mu) = \begin{cases}
\begin{pmatrix} \dfrac{a}{A} & -(bA-Ba) \\ 0 & \dfrac{A}{a} \end{pmatrix}, & \mu\in\cC_-\cap\{|\mu\pm\ii|>\epsilon\}, \\[12pt]
\begin{pmatrix} \dfrac{a}{A} & -(bA-Ba) \\ 0 & \dfrac{A}{a} \end{pmatrix}\ee^{\frac{\ii(\mu^2-1)}{4\mu}\eta(T)\sigma_3}, & \mu\in\cC_-\cap\{|\mu\pm\ii|<\epsilon\}, \\[12pt]
\begin{pmatrix} d & -\dfrac{b}{A^*} \\ 0 & \dfrac{1}{d} \end{pmatrix}, & \mu\in\DD_+\cap\{|\mu\pm\ii|>\epsilon\}, \\[14pt]
\begin{pmatrix} d & -\dfrac{b}{A^*} \\ 0 & \dfrac{1}{d} \end{pmatrix}\ee^{\frac{\ii(\mu^2-1)}{4\mu}\eta(T)\sigma_3}, & \mu\in\DD_+\cap\{|\mu\pm\ii|<\epsilon\},
\end{cases}
\]
and symmetrically in $\cC_+$ and $\DD_-$. Accordingly, it suffices to verify that $\hat{N}^{(xt)}(t, \mu)$, given by
\[
\hat{N}^{(xt)}(t,\mu) := \hat{M}^{(xt)}(\eta(t),t,\mu)P^{(t)}(t,\mu)
\]
solves $\mathbf{RH}^{(t)}$ under the substitution $z = \eta(t)$:
\begin{enumerate}
\item Directly from the construction, the jump relations coincide.
\item Combining the global identity~\eqref{eq:2.30} with the large-$\mu$ asymptotics of $a(\mu)$ and $A(\mu)$ yields $P^{(t)}(\mu) \to I$ as $\mu \to \infty$ within $\mathcal{C}^+$ for every $t \le T$, thereby fulfilling the asymptotic normalization requirement.
\item In the generic case, the singularity conditions at $\mu=\pm 1$ match.
\item From the symmetries~\eqref{eq:3.2} and~\eqref{eq:3.9}, it follows that the symmetry conditions match.
\item The residue conditions at the zeros $\kappa_j$ of $d(\mu)$ cancel, while at the zeros $\nu_j$ of $A(\mu)$ they match~\eqref{eq:4.37} and~\eqref{eq:4.38}.
\end{enumerate}
Consequently, by the uniqueness of the solution of the RH problem $\mathbf{RH}^{(t)}$ (Proposition~\ref{prop:uniqueness_t}), we conclude that $\hat{N}^{(xt)}(t,\mu) = \hat{M}^{(t)}(\eta(t),t,\mu)$.

Since the boundary values $\{v_j(t),w_j(t)\}_{j=0}^1$ are determined by the first two coefficients in the asymptotic expansion of $\hat{M}^{(t)}(\eta(t),t,\mu)$ as $\mu\to\ii$, it is essential to control the behavior of $P_0^{(t)}(t,\mu)$ near $\mu=\ii$. Note that
\[
\frac{a(\mu)}{A(\mu)}\ee^{\frac{\ii(\mu^2-1)}{4\mu}\eta(T)} = \left(\frac{m_0(T)n_0(0)}{n_0(T)m_0(0)}\right)^{1/4}\ee^{-\frac{1}{2}\nu(0)} + O(\mu-\ii), \qquad \mu\to\ii, \ \mu\in\cC_-,
\]
and thus the global relation (2.31) yields, for all $0\le t < T$,
\begin{equation}\label{eq:7.2}
P^{(t)}(t,\mu) = \ee^{-\frac{1}{2}\nu(0)\sigma_3} + (\mu-\ii)\begin{pmatrix} p_1(t) & 0 \\ 0 & p_2(t) \end{pmatrix} + O((\mu-\ii)^2), \qquad \mu\to\ii, \ \mu\in\cC_-.
\end{equation}
Consequently, when the expansion~\eqref{eq:5.17} at $y=\eta(t)$ is multiplied on the right by~\eqref{eq:7.2}, the scalar factors $\ee^{\pm\frac{1}{2}\nu(0)}$ cancel identically in the off-diagonal entries $\hat{a}_2\hat{a}_1$ and $\hat{a}_3\hat{a}_1^{-1}$. Thus, the reconstructed values $\hat{\tilde{u}}(\eta(t),t)$, $\hat{\tilde{u}}_x(\eta(t),t)$, $\hat{\tilde{v}}(\eta(t),t)$, and $\hat{\tilde{v}}_x(\eta(t),t)$ given by~\eqref{eq:5.19} remain unchanged and coincide with $\hat{v}_0(\eta(t),t)$, $\hat{v}_1(\eta(t),t)$, $\hat{w}_0(\eta(t),t)$, and $\hat{w}_1(\eta(t),t)$ from~\eqref{eq:4.41}.

The global relation~\eqref{eq:2.30} ensures that $(b(\mu)A(\mu)-B(\mu)a(\mu))\ee^{-2\hat{p}(\eta(t),t,\mu)}$ decays exponentially as $\mu\to\infty$ in $\CC^+$ for $t<T$. Therefore, the expressions for $\hat{\tilde{m}}(\eta(t),t)$ and $\hat{\tilde{n}}(\eta(t),t)$ from~\eqref{eq:5.20} match the boundary values $v_2(t)$ and $w_2(t)$ via~\eqref{eq:4.42}. This completes the proof of Proposition~\ref{prop:main_IBVP}.
\end{proof}

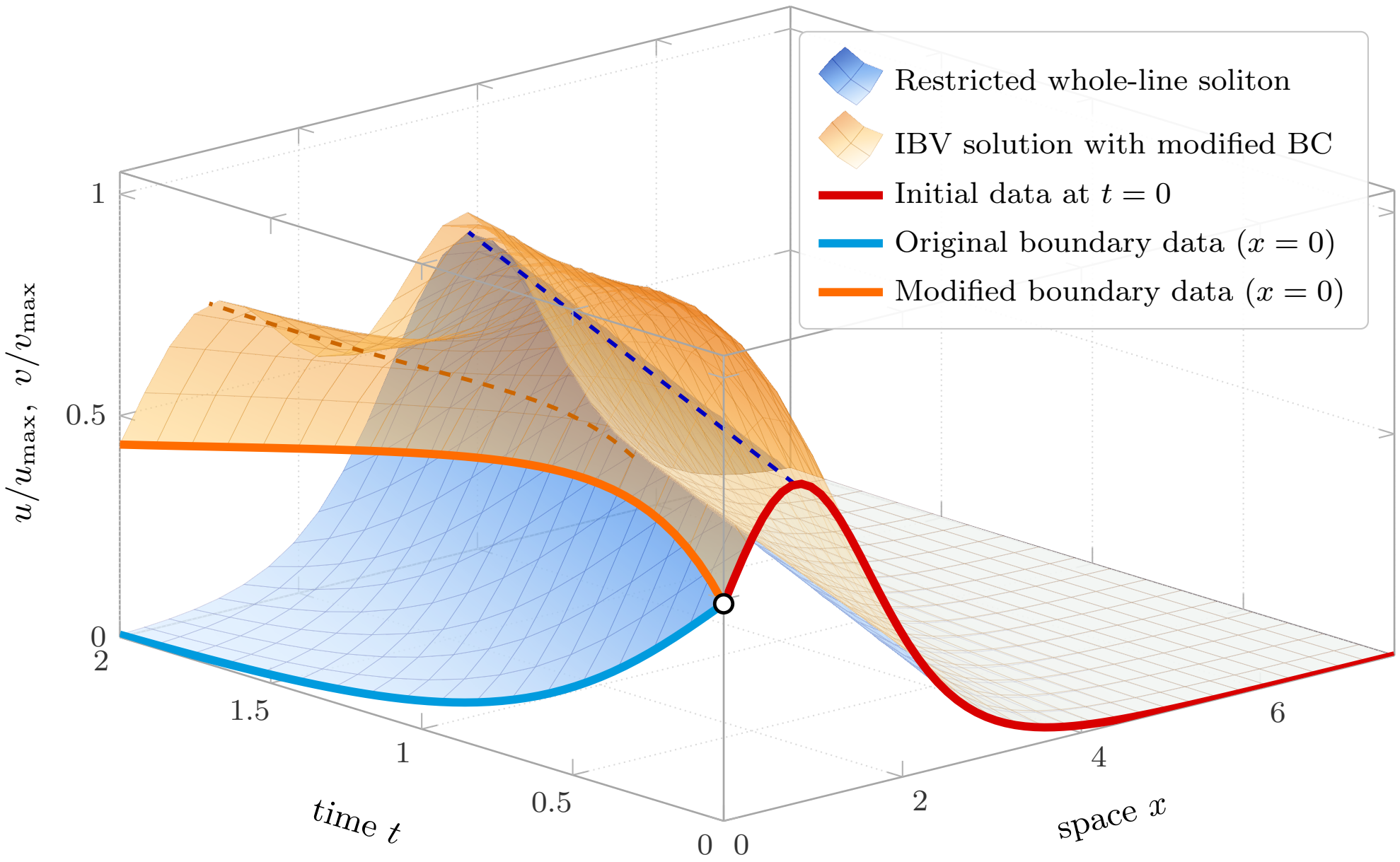
\begin{figure}[htbp]
\centering
\begin{tikzpicture}
\begin{axis}[
    width=13.5cm,
    height=9.2cm,
    view={-42}{28},                 
    xmin=0, xmax=7.5,               
    ymin=0, ymax=2.0,
    zmin=0, zmax=1.05,
    xtick={0,2,4,6},
    ytick={0,0.5,1.0,1.5,2.0},
    ztick={0,0.5,1.0},
    xlabel={space $x$},
    ylabel={time $t$},
    zlabel={$u/u_{\max},\ v/v_{\max}$},
    xlabel style={sloped, font=\small, yshift=-4pt},
    ylabel style={sloped, font=\small, yshift=-4pt},
    zlabel style={font=\small},
    tick label style={font=\footnotesize, text=black!80},
    axis line style={gray!70, line width=0.5pt},
    tick style={gray!60, line width=0.4pt},
    grid=major,
    grid style={gray!28, densely dotted, line width=0.4pt},
    3d box=complete,
    legend style={
      at={(0.98,0.97)},
      anchor=north east,
      font=\footnotesize,
      fill=white,
      fill opacity=0.92,
      text opacity=1,
      draw=gray!45,
      rounded corners=2pt,
      row sep=1.5pt,
      inner sep=4pt,
      cells={anchor=west}
    }
]

\addplot3[
    surf,
    z buffer=none,
    colormap name=bluesurf,
    shader=faceted interp,
    faceted color=blue!45!black,
    line width=0.14pt,
    draw opacity=0.18,
    fill opacity=0.78,
    samples=28,
    samples y=18,
    domain=0:7.5,
    y domain=0:2.0,
    point meta={0.72 / (cosh(0.80*(x - 1.55*y - 0.8)))^2}
] {
    0.72 / (cosh(0.80*(x - 1.55*y - 0.8)))^2
};
\addlegendentry{Restricted whole-line soliton}

\addplot3[
    surf,
    z buffer=none,
    colormap name=goldsurf,
    shader=faceted interp,
    faceted color=orange!60!black,
    line width=0.14pt,
    draw opacity=0.16,
    fill opacity=0.52,
    samples=28,
    samples y=18,
    domain=0:7.5,
    y domain=0:2.0,
    point meta={0.72 / (cosh(0.80*(x - 1.55*y - 0.8)))^2
                + 0.68 * (1 - exp(-2.6*y)) / (cosh(0.70*(x - 0.5*y)))^2}
] {
    0.72 / (cosh(0.80*(x - 1.55*y - 0.8)))^2
    + 0.68 * (1 - exp(-2.6*y)) / (cosh(0.70*(x - 0.5*y)))^2
};
\addlegendentry{IBV solution with modified BC}

\addplot3[
    blue!75!black,
    dashed,
    line width=1.1pt,
    samples=40,
    samples y=0,
    domain=0:2.0,
    forget plot
] (
    {0.8 + 1.55*x},
    x,
    {0.72}
);

\addplot3[
    orange!80!black,
    dashed,
    line width=1.1pt,
    samples=40,
    samples y=0,
    domain=0.35:2.0,
    forget plot
] (
    {0.5*x},
    x,
    {0.72 / (cosh(0.80*(0.5*x - 1.55*x - 0.8)))^2 + 0.68 * (1 - exp(-2.6*x))}
);

\addplot3[
    red!85!black,
    line width=2.2pt,
    samples=70,
    samples y=0,
    domain=0:7.5
] (
    x,
    0,
    {0.72 / (cosh(0.80*(x - 0.8)))^2}
);
\addlegendentry{Initial data at $t=0$}

\addplot3[
    cyan!85!blue,
    line width=2.2pt,
    samples=50,
    samples y=0,
    domain=0:2.0
] (
    0,
    x,
    {0.72 / (cosh(0.80*(-1.55*x - 0.8)))^2}
);
\addlegendentry{Original boundary data ($x=0$)}

\addplot3[
    orange!85!red,
    line width=2.2pt,
    samples=50,
    samples y=0,
    domain=0:2.0
] (
    0,
    x,
    {0.72 / (cosh(0.80*(-1.55*x - 0.8)))^2
     + 0.68 * (1 - exp(-2.6*x)) / (cosh(0.70*(-0.5*x)))^2}
);
\addlegendentry{Modified boundary data ($x=0$)}

\addplot3[
    only marks,
    mark=*,
    mark size=2.4pt,
    mark options={fill=white, draw=black, line width=0.9pt},
    forget plot
] coordinates {(0, 0, 0.4902)};

\end{axis}
\end{tikzpicture}
\caption{Influence of boundary data on the 2mCH IBV problem. The blue surface shows the restriction of the whole-line soliton to the half-line. The yellow surface shows the solution with modified boundary values. Both solutions have the same initial data at $t=0$ (red). The cyan and orange curves show the original and modified boundary traces at $x=0$, respectively.}
\label{fig:soliton_boundary_surface}
\end{figure}

\begin{remark}\label{rem:soliton_2mch}
The whole-line Cauchy problem for the 2mCH system admits two-component soliton-type solutions $(\tilde{u}(x,t),\tilde{v}(x,t))$ with parameters $\hat{\delta}_1, \hat{\delta}_2 > 0$ and $\theta \in (0,\frac{\pi}{2})$. In parametric form, these solutions are given by
\begin{align*}
\hat{\tilde{u}}(y,t) &= \frac{4\tan^2\theta}{Z(y,t)}\left(z_1(y,t)^2 + 2\cos^2\theta\,z_1(y,t) + \cos^2\theta\right)z_1(y,t), \\
\hat{\tilde{v}}(y,t) &= \frac{4\tan^2\theta}{Z(y,t)}\left(z_2(y,t)^2 + 2\cos^2\theta\,z_2(y,t) + \cos^2\theta\right)z_2(y,t),
\end{align*}
where $Z(y,t) = \bigl(z_1(y,t)z_2(y,t) + z_1(y,t) + z_2(y,t) + \cos^2\theta\bigr)^2$ and
\[
z_1(y,t) = 2\hat{\delta}_1\sin\theta\,\ee^{y\sin\theta - \frac{2\sin\theta}{\cos^2\theta}t}, \qquad
z_2(y,t) = 2\hat{\delta}_2\sin\theta\,\ee^{y\sin\theta - \frac{2\sin\theta}{\cos^2\theta}t}.
\]
Restricted to the quarter-plane $x\ge 0$, $t\ge 0$, such a solution $(\tilde{u}(x,t),\tilde{v}(x,t))$ can be viewed as the solution of an initial-boundary value (IBV) problem whose initial and boundary data are prescribed by its traces at $t=0$ and $x=0$, respectively. The spectral functions associated with the whole-line problem differ significantly from those of the corresponding half-line problem: whereas the whole-line case corresponds to $b(\mu)\equiv 0$ on $\RR$, the half-line formulation generates nontrivial jump conditions across $\Sigma$. Moreover, in the IBV setting, the discrete spectrum is determined not solely by the zeros of $a(\mu)$, but by those of the combined spectral function
\[
d(\mu) = a(\mu)A^*(\mu) - b(\mu)B^*(\mu),
\]
which explicitly couples the initial and boundary data. Consequently, fixing the initial data $(\tilde{u}_0(x),\tilde{v}_0(x))$ while varying the boundary traces $\{v_j(t),w_j(t)\}_{j=0}^2$ at $x=0$ subject to the global relations~\eqref{eq:2.30} and~\eqref{eq:2.31} yields a solution of the IBV problem whose long-time asymptotics feature a two-component soliton with velocity and amplitude ratio distinct from those of the original whole-line soliton (see Figure~\ref{fig:soliton_boundary_surface}).
\end{remark}

\section{Concluding Remarks}

In this paper, we develop a RH characterization of the IBV problem for the 2mCH system on the half-line with a nonzero constant background. Our main results are twofold. First, by introducing a uniformizing spectral parameter, an intermediate unimodular diagonal gauge transformation near $\lambda=\infty$, and a regrouped Lax formulation near $\lambda=0$, we construct the parameterized master RH problem $\mathbf{RH}^{(xt)}$ from the spectral functions associated with the initial and boundary data, and establish the uniqueness of its solution. Second, under the standing assumptions stated below, the solution $(\tilde{u},\tilde{v})$ of the IBV problem is uniquely recovered from $\mathbf{RH}^{(xt)}$ via the dressing method in reciprocal variables: the reconstructed potentials satisfy the 2mCH system, assume the initial data $(\tilde{u}_0,\tilde{v}_0)$ at $t=0$, and match the boundary traces $\{v_j,w_j\}_{j=0}^{2}$ along $x=\eta(t)$, thereby completing the inverse scattering characterization of the IBV problem. Throughout the main text, we treat the regime $\tilde{\omega}(0,t)\le 0$; the complementary regime $\tilde{\omega}(0,t)\ge 0$ is handled analogously in Appendix~A.

Two structural features arising from the two-component coupling distinguish the present construction from the scalar mCH theory. First, whenever $\tilde{m}\not\equiv\tilde{n}$, the loss of off-diagonal antisymmetry in the spatial Lax operator precludes the standard spectral diagonalization at $\lambda=\infty$. This difficulty is overcome by introducing the $(x,t)$-dependent gauge
\[
  G(x,t)=\operatorname{diag}\Bigl((\tilde{n}/\tilde{m})^{1/4},\;(\tilde{m}/\tilde{n})^{1/4}\Bigr).
\]
Since the same gauge would obstruct the analysis near $\lambda=0$, the two singular points are treated asymmetrically, which introduces a left matrix factor $L(x,t,\mu)=D(\lambda)G(x,t)D(\lambda)^{-1}$ in the connection formula \eqref{eq:2.25a}. Crucially, the expansion
\[
  L(0,T,\mu)=G(0,T)+O(\mu-\ii)\qquad\text{as }\mu\to\ii
\]
shows that $L(0,T,\mu)$ is diagonal at leading order, so that the global relations \eqref{eq:2.30} and \eqref{eq:2.31} retain their closed form in terms of the primary spectral functions $\{a,b,A,B\}$. Second, the discrete spectrum is governed not by the zeros of $a(\mu)$ alone, but by those of the combined spectral function
\[
  d(\mu)=a(\mu)A^{*}(\mu)-b(\mu)B^{*}(\mu),
\]
which explicitly couples the initial and boundary data. Consequently, modifying the boundary traces while preserving the global relations yields IBV solutions whose soliton content---velocities and amplitude ratios---differs from that of the restriction of the whole-line soliton (see Figure~\ref{fig:soliton_boundary_surface}). In this sense, the boundary acts as a genuine spectral degree of freedom, a phenomenon with no counterpart in the whole-line problem. To clarify the scope of the results established above, we briefly examine the respective roles of the standing assumptions underlying the direct and inverse analysis. The genericity condition that $a(\mu)$, $A(\mu)$, and $d(\mu)$ possess only simple and mutually disjoint zeros is imposed for technical convenience, simplifying the formulation of the master RH problem $\mathbf{RH}^{(xt)}$ by precluding higher-order or coinciding poles in the associated residue conditions. By contrast, the joint positivity of the momentum densities, $\tilde{m}>0$ and $\tilde{n}>0$, is structural rather than technical. Already required at the level of the direct problem, it guarantees that $\tilde{\rho}=\sqrt{\tilde{m}\tilde{n}}>0$, preserves the reality and nonsingularity of the unimodular diagonal gauge $G(x,t)$ introduced near $\lambda=\infty$, and keeps both the reciprocal coordinate map and the phase factors well defined. In addition, the regularity hypotheses---that the initial data $(\tilde{u}_0,\tilde{v}_0)$ belong to the Schwartz class and that the boundary traces $\{v_j,w_j\}_{j=0}^{2}$ are smooth---ensure the smoothness and rapid decay of the solution of $\mathbf{RH}^{(xt)}$. The solvability of $\mathbf{RH}^{(xt)}$, however, is established here only under a small-norm assumption on the spectral data, which is sufficient for existence but not necessary for uniqueness. Following \cite{DZ1993}, $\mathbf{RH}^{(xt)}$ can be reduced to a regular factorization problem, whose solvability in the small-norm regime follows from standard theory (see, e.g., \cite{Zhou1989}). Removing this small-norm restriction would require an existence theory for the 2mCH system beyond the scope of the present spectral construction. Several questions remain open. The most immediate concerns the long-time asymptotics of the IBV solutions constructed here, which should be accessible by applying the Deift--Zhou nonlinear steepest descent method to $\mathbf{RH}^{(xt)}$, in the spirit of \cite{BS2009,BKS2022} for the scalar CH and mCH equations. A second question concerns boundary regimes in which $\tilde{\omega}(0,t)$ changes sign: the iterative procedure on temporal half-strips described in the Introduction remains heuristic, and a rigorous gluing of the corresponding RH problems would complete the analysis. Finally, the explicit soliton formulas obtained via the dressing procedure suggest a systematic study of $N$-soliton solutions for the half-line problem, including their interactions with boundary-generated radiation, as a natural continuation of this work.

\appendix

\section{}

The present section is devoted to developing the RH framework under the condition $\tilde{\omega}(0, t) \ge 0$. Recall from Sections~1 and~2 that the sign of the boundary quantity $\tilde{\omega}(0, t) = (\tilde{u}(0, t) - \tilde{u}_x(0, t) + 1)(\tilde{v}(0, t) + \tilde{v}_x(0, t) + 1) - 1$ plays a decisive role in governing the analytic behavior of the distinguished Lax-pair solutions from which the associated RH problem is built. Below, we provide a concise discussion of the regime $\tilde{\omega}(0, t) \ge 0$ for the 2mCH system.

In this case, we obtain the following properties of $\hat{\Phi}_{\infty i}^{(j)}(x,t,\mu)$:
\begin{enumerate}
\item $\hat{\Phi}_{\infty 1}^{(1)}(x,t,\mu)$ is analytic in $\CC\setminus\{\pm 1,\pm\ii\}$. Moreover, $\hat{\Phi}_{\infty 1}^{(1)}(x,t,\mu) = \begin{pmatrix} 1 \\ 0 \end{pmatrix} + O\left(\frac{1}{\mu}\right)$ as $\mu\to\infty$ in $\{\im\mu > 0\}$.
\item $\hat{\Phi}_{\infty 1}^{(2)}(x,t,\mu)$ is analytic in $\CC\setminus\{\pm 1,\pm\ii\}$. Moreover, $\hat{\Phi}_{\infty 1}^{(2)}(x,t,\mu) = \begin{pmatrix} 0 \\ 1 \end{pmatrix} + O\left(\frac{1}{\mu}\right)$ as $\mu\to\infty$ in $\{\im\mu < 0\}$.
\item $\hat{\Phi}_{\infty 2}^{(1)}(x,t,\mu)$ is analytic in $\CC\setminus\{\pm 1,\pm\ii\}$. Moreover, $\hat{\Phi}_{\infty 2}^{(1)}(0,t,\mu) = \begin{pmatrix} 1 \\ 0 \end{pmatrix} + O\left(\frac{1}{\mu}\right)$ as $\mu\to\infty$ in $\{\im\mu < 0\}$; $\hat{\Phi}_{\infty 2}^{(1)}(x,0,\mu) = \begin{pmatrix} 1 \\ 0 \end{pmatrix} + O\left(\frac{1}{\mu}\right)$ as $\mu\to\infty$ in $\{\im\mu > 0\}$.
\item $\hat{\Phi}_{\infty 2}^{(2)}(x,t,\mu)$ is analytic in $\CC\setminus\{\pm 1,\pm\ii\}$. Moreover, $\hat{\Phi}_{\infty 2}^{(2)}(0,t,\mu) = \begin{pmatrix} 0 \\ 1 \end{pmatrix} + O\left(\frac{1}{\mu}\right)$ as $\mu\to\infty$ in $\{\im\mu > 0\}$; $\hat{\Phi}_{\infty 2}^{(2)}(x,0,\mu) = \begin{pmatrix} 0 \\ 1 \end{pmatrix} + O\left(\frac{1}{\mu}\right)$ as $\mu\to\infty$ in $\{\im\mu < 0\}$.
\item $\hat{\Phi}_{\infty 3}^{(1)}(x,t,\mu)$ is analytic in $\CC^-\setminus\{-\ii\}$ and continuous up to the boundary except at $\mu=\pm 1,-\ii$. Moreover, $\hat{\Phi}_{\infty 3}^{(1)}(x,t,\mu) = \begin{pmatrix} 1 \\ 0 \end{pmatrix} + O\left(\frac{1}{\mu}\right)$ as $\mu\to\infty$.
\item $\hat{\Phi}_{\infty 3}^{(2)}(x,t,\mu)$ is analytic in $\CC^+\setminus\{\ii\}$ and continuous up to the boundary except at $\mu=\pm 1,\ii$. Moreover, $\hat{\Phi}_{\infty 3}^{(2)}(x,t,\mu) = \begin{pmatrix} 0 \\ 1 \end{pmatrix} + O\left(\frac{1}{\mu}\right)$ as $\mu\to\infty$.
\item In the corresponding half-planes,
\begin{subequations}\label{eq:A1}
\begin{align}
\hat{\Phi}_{\infty j} &= \frac{\ii}{2(\mu-1)}\alpha_j(x,t)\begin{pmatrix} -1 & 1 \\ -1 & 1 \end{pmatrix} + O(1), \qquad \mu\to 1, \label{eq:A1a}\\
\hat{\Phi}_{\infty j} &= -\frac{\ii}{2(\mu+1)}\alpha_j(x,t)\begin{pmatrix} 1 & 1 \\ -1 & -1 \end{pmatrix} + O(1), \qquad \mu\to -1. \label{eq:A1b}
\end{align}
\end{subequations}
\end{enumerate}

In particular, this implies that, in this case, $A(\mu)$ and $B(\mu)$ are analytic in $\CC\setminus\{\pm 1,\pm\ii\}$. Moreover,
\[
A(\mu) = 1 + O\left(\frac{1}{\mu}\right), \qquad B(\mu) = O\left(\frac{1}{\mu}\right), \qquad \mu\to\infty,\ \mu\in\CC^-.
\]
Furthermore, since the factor $\ee^{\frac{\ii(\mu^2-1)}{4\mu}\int_0^T (\tilde{\omega}\tilde{\rho})(0,\tau)\dd\tau}$ is bounded in $\CC^+$ when $\tilde{\omega}(0,t)\ge 0$, the asymptotic relation as $\mu\to\infty$ in $\CC^+$ holds automatically. By contrast, with $\eta(T) = -\int_0^T (\tilde{\rho}\tilde{\omega})(0,\tau)\dd\tau \le 0$ and $L(0,T,\ii) = G(0,T)$, the global relation as $\mu\to\ii$ takes the form
\begin{equation}\label{eq:A2}
\ee^{\frac{\eta(T)}{2}}\bigl(A(\mu)b(\mu) - B(\mu)a(\mu)\bigr)\ee^{\frac{4\ii\mu(\mu^2-1)}{(\mu^2+1)^2}T} = O(\mu-\ii), \qquad \mu\to\ii,\ \mu\in\CC^+.
\end{equation}

The formulation of the RH problem $\mathbf{RH}^{(x)}$ is independent of the sign of $\tilde{\omega}(0,t)$, whereas the constructions of $\mathbf{RH}^{(t)}$ and $\mathbf{RH}^{(xt)}$ depend on this sign. Since the local behavior of $\hat{\Phi}_{\infty j}(x,t,\mu)$ near $\mu=\pm\ii$ is governed by the term $\frac{4\mu^2}{(\mu^2+1)^2}t$ in $p(x,t,\mu)$ independently of $\operatorname{sign}(\tilde{\omega}(0,t))$, we may define the RH matrices inside the small disks $\{|\mu\pm\ii|<\epsilon\}$ directly using $\hat{\Phi}_{\infty j}$ multiplied by the diagonal exponential factors $\ee^{\frac{\ii(\mu^2-1)}{4\mu}\eta(T)\sigma_3}$ (for $\mathbf{RH}^{(t)}$) and $\ee^{\frac{\ii(\mu^2-1)}{4\mu}\nu(0)\sigma_3}$ (for $\mathbf{RH}^{(xt)}$), which are constant with respect to $(x,t)$. This coincides with using $\Psi_{0j}$ in the scalar reduction $\tilde{m}\equiv\tilde{n}$, while avoiding the $(x,t)$-dependent left factor $L(x,t,\mu)$ in the jump matrices across $\{|\mu\pm\ii|=\epsilon\}$ for the 2mCH system. For brevity, we omit the intermediate steps and state the resulting RH problems.

\subsection{Formulation of $\mathbf{RH}^{(t)}$}

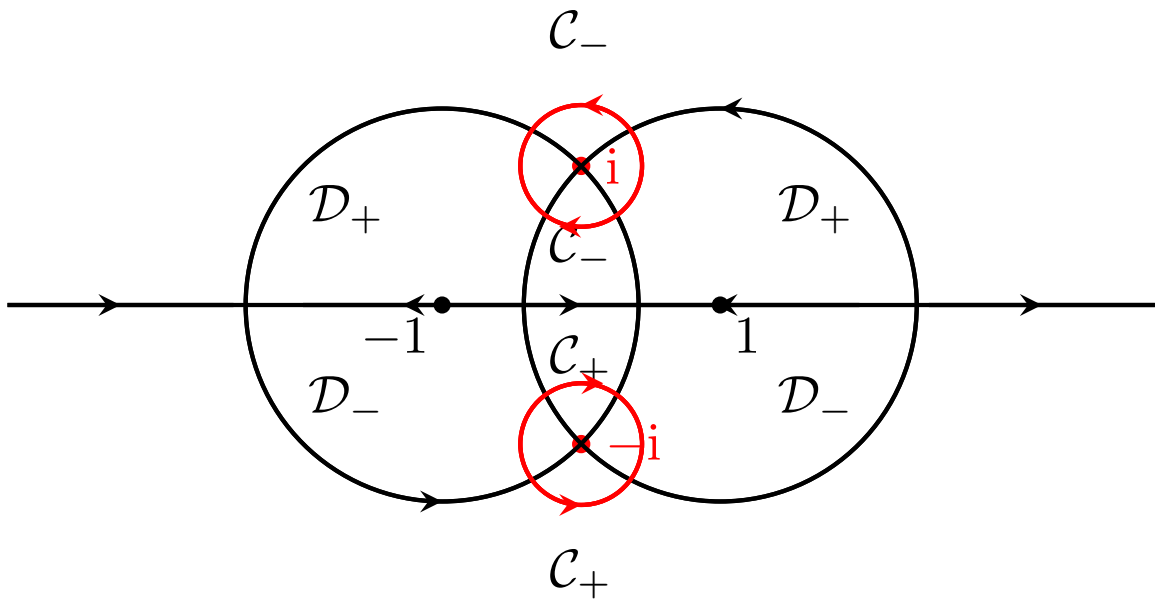
\begin{figure}[htbp]
\centering
\begin{tikzpicture}[scale=1.15,>=stealth]
  \draw[thick] (-3.3,0) -- (3.3,0);
  \draw[thick] (0.8,0) circle (1.13);
  \draw[thick] (-0.8,0) circle (1.13);
  \draw[thick,red] (0,0.8) circle (0.35);
  \draw[thick,red] (0,-0.8) circle (0.35);
  \fill (0.8,0) circle (1.4pt) node[below right=-1pt] {$1$};
  \fill (-0.8,0) circle (1.4pt) node[below left=-1pt] {$-1$};
  \fill[red] (0,0.8) circle (1.5pt) node[right=1pt] {$\ii$};
  \fill[red] (0,-0.8) circle (1.5pt) node[right=1pt] {$-\ii$};
  \node at (0,1.55) {$\cC_-$};
  \node at (0,0.32) {$\cC_-$};
  \node at (1.35,0.55) {$\DD_+$};
  \node at (-1.35,0.55) {$\DD_+$};
  \node at (0,-1.55) {$\cC_+$};
  \node at (0,-0.32) {$\cC_+$};
  \node at (1.35,-0.55) {$\DD_-$};
  \node at (-1.35,-0.55) {$\DD_-$};
  \draw[thick,decoration={markings, mark=at position 0.5 with {\arrow{>}}},postaction={decorate}] (-3.3,0) -- (-2.0,0);
  \draw[thick,decoration={markings, mark=at position 0.5 with {\arrow{<}}},postaction={decorate}] (-1.6,0) -- (-0.2,0);
  \draw[thick,decoration={markings, mark=at position 0.5 with {\arrow{>}}},postaction={decorate}] (-0.2,0) -- (0.2,0);
  \draw[thick,decoration={markings, mark=at position 0.5 with {\arrow{<}}},postaction={decorate}] (0.2,0) -- (1.6,0);
  \draw[thick,decoration={markings, mark=at position 0.5 with {\arrow{>}}},postaction={decorate}] (2.0,0) -- (3.3,0);
  \draw[thick,decoration={markings, mark=at position 0.25 with {\arrow{>}}},postaction={decorate}] (0.8,0) circle (1.13);
  \draw[thick,decoration={markings, mark=at position 0.75 with {\arrow{>}}},postaction={decorate}] (-0.8,0) circle (1.13);
  \draw[thick,red,decoration={markings, mark=at position 0.25 with {\arrow{>}}},postaction={decorate}] (0,0.8) circle (0.35);
  \draw[thick,red,decoration={markings, mark=at position 0.75 with {\arrow{<}}},postaction={decorate}] (0,0.8) circle (0.35);
  \draw[thick,red,decoration={markings, mark=at position 0.25 with {\arrow{<}}},postaction={decorate}] (0,-0.8) circle (0.35);
  \draw[thick,red,decoration={markings, mark=at position 0.75 with {\arrow{>}}},postaction={decorate}] (0,-0.8) circle (0.35);
\end{tikzpicture}
\caption{The oriented contour $\check{\Sigma}$ for the RH problems $\mathbf{RH}^{(t)}$ and $\mathbf{RH}^{(xt)}$ in the case $\tilde{\omega}(0,t)\ge 0$.}
\label{fig:contour_app}
\end{figure}

Select a positive constant $\epsilon$ so small that neither $A(\mu)$ nor $A^*(\mu)$ vanishes in $\{|\mu \pm \mathrm{i}| \le \epsilon\}$. Drawing on the analytic behavior of the eigenfunctions and scattering coefficients, we set up the matrix-valued map $M^{(t)}(t, \mu)$ over the subdomains divided by the directed curve $\check{\Sigma} = \Sigma \cup \{|\mu - \mathrm{i}| = \epsilon\} \cup \{|\mu + \mathrm{i}| = \epsilon\}$ (shown in Figure~\ref{fig:contour_app}) as follows:
\begin{equation}\label{eq:A3}
M^{(t)}(t,\mu) = \begin{cases}
\left(\hat{\Phi}_{\infty 1}^{(1)}(0,t,\mu), \ \dfrac{\hat{\Phi}_{\infty 2}^{(2)}(0,t,\mu)}{A^*(\mu)}\right), & \mu\in(\cC_-\cup\DD_-)\cap\{|\mu\pm\ii|>\epsilon\}, \\[10pt]
\left(\dfrac{\hat{\Phi}_{\infty 2}^{(1)}(0,t,\mu)}{A(\mu)}, \ \hat{\Phi}_{\infty 1}^{(2)}(0,t,\mu)\right)\ee^{\frac{\ii(\mu^2-1)}{4\mu}\eta(T)\sigma_3}, & \mu\in(\cC_-\cup\DD_-)\cap\{|\mu\pm\ii|<\epsilon\}, \\[10pt]
\left(\dfrac{\hat{\Phi}_{\infty 2}^{(1)}(0,t,\mu)}{A(\mu)}, \ \hat{\Phi}_{\infty 1}^{(2)}(0,t,\mu)\right), & \mu\in(\cC_+\cup\DD_+)\cap\{|\mu\pm\ii|>\epsilon\}, \\[10pt]
\left(\hat{\Phi}_{\infty 1}^{(1)}(0,t,\mu), \ \dfrac{\hat{\Phi}_{\infty 2}^{(2)}(0,t,\mu)}{A^*(\mu)}\right)\ee^{\frac{\ii(\mu^2-1)}{4\mu}\eta(T)\sigma_3}, & \mu\in(\cC_+\cup\DD_+)\cap\{|\mu\pm\ii|<\epsilon\}.
\end{cases}
\end{equation}

Adapting the arguments from the regime $\tilde{\omega}(0, t) \le 0$ and setting the auxiliary parameter $z(t) = \eta(t)$, we deduce that $\hat{M}^{(t)}(z, t, \mu)$ is governed by the RH problem stated below:

Given the data $A(\mu), B(\mu)$ on $\mathcal{C} \setminus \{\pm \mathrm{i}, \pm 1\}$ together with $\{\nu_j\}_{j=1}^K \subset (\mathcal{C}_+ \cup \mathcal{D}_+) \cap \{|\mu \pm \mathrm{i}| > \epsilon\}$, one seeks a matrix-valued mapping $\hat{M}^{(t)}(z, t, \mu)$ of dimension $2 \times 2$, piecewise meromorphic in $\mu$, that adheres to the properties enumerated below:

\begin{enumerate}
\item \emph{Jump relation across $\check{\Sigma} = \Sigma\cup\{|\mu-\ii|=\epsilon\}\cup\{|\mu+\ii|=\epsilon\}$:}
\begin{subequations}\label{eq:A4}
\begin{equation}\label{eq:A4a}
\hat{M}_-^{(t)}(z,t,\mu) = \hat{M}_+^{(t)}(z,t,\mu)\hat{J}^{(t)}(z,t,\mu), \qquad \mu\in\check{\Sigma},
\end{equation}
where
\begin{equation}\label{eq:A4b}
\hat{J}^{(t)}(z,t,\mu) = \ee^{-\frac{\ii}{2}\frac{\mu^2-1}{\mu}\left(\frac{1}{2}z - \frac{4\mu^2}{(\mu^2+1)^2}t\right)\sigma_3}J_0^{(t)}(\mu)\ee^{\frac{\ii}{2}\frac{\mu^2-1}{\mu}\left(\frac{1}{2}z - \frac{4\mu^2}{(\mu^2+1)^2}t\right)\sigma_3}
\end{equation}
with
\begin{equation}\label{eq:A4c}
J_0^{(t)}(\mu) = \begin{cases}
\begin{pmatrix} 1 - R(\mu)R^*(\mu) & R(\mu) \\ -R^*(\mu) & 1 \end{pmatrix}, & \mu\in\Sigma\cap\{|\mu\pm\ii|>\epsilon\}, \\[12pt]
\begin{pmatrix} 1 - R(\mu)R^*(\mu) & R(\mu)\ee^{-\frac{\ii(\mu^2-1)}{2\mu}\eta(T)} \\ -R^*(\mu)\ee^{\frac{\ii(\mu^2-1)}{2\mu}\eta(T)} & 1 \end{pmatrix}, & \mu\in\Sigma\cap\{|\mu\pm\ii|<\epsilon\}, \\[12pt]
\begin{pmatrix} 1 - R(\mu)R^*(\mu) & R(\mu) \\ -R^*(\mu) & 1 \end{pmatrix}\ee^{\frac{\ii(\mu^2-1)}{4\mu}\eta(T)\sigma_3}, & \mu\in(\DD_-\cup\cC_-)\cap\{|\mu\pm\ii|=\epsilon\}, \\[12pt]
\ee^{-\frac{\ii(\mu^2-1)}{4\mu}\eta(T)\sigma_3}\begin{pmatrix} 1 - R(\mu)R^*(\mu) & R(\mu) \\ -R^*(\mu) & 1 \end{pmatrix}, & \mu\in(\DD_+\cup\cC_+)\cap\{|\mu\pm\ii|=\epsilon\},
\end{cases}
\end{equation}
\end{subequations}
and $R(\mu) := \frac{B(\mu)}{A^*(\mu)}$.
\item \emph{Behavior at $\infty$:}
\begin{equation}\label{eq:A5}
\hat{M}^{(t)}(z,t,\mu) = I + O\left(\frac{1}{\mu}\right), \qquad \mu\to\infty.
\end{equation}
\item \emph{Behavior at $\pm 1$:}
\begin{equation}\label{eq:A6}
\hat{M}^{(t)}(z,t,\mu) = \begin{cases}
\dfrac{\ii\hat{\beta}_+(z,t)}{2(\mu-1)}\begin{pmatrix} -C & 1 \\ -C & 1 \end{pmatrix} + O(1), & \mu\to 1,\ \im\mu > 0, \\[10pt]
-\dfrac{\ii\hat{\beta}_+(z,t)}{2(\mu+1)}\begin{pmatrix} C & 1 \\ -C & -1 \end{pmatrix} + O(1), & \mu\to -1,\ \im\mu > 0,
\end{cases}
\end{equation}
with some $\hat{\beta}_+(z,t)\in\RR$ and
\begin{equation}\label{eq:A7}
C := \begin{cases}
0, & \text{if }\Gamma\neq 0\text{ (generic case)}, \\[6pt]
\dfrac{A_1+B_1}{A_1}, & \text{if }\Gamma = 0,
\end{cases}
\end{equation}
where $A_1 = A(1)$, $B_1 = B(1)$, and $\Gamma := -2\ii\lim\limits_{\mu\to 1}(\mu-1)A(\mu)$.
\item \emph{Symmetry properties:}
\begin{equation}\label{eq:A8}
\hat{M}^{(t)}(\bar{\mu}) = \sigma_1\overline{\hat{M}^{(t)}(\mu)}\sigma_1, \qquad
\hat{M}^{(t)}(-\mu) = \sigma_2\hat{M}^{(t)}(\mu)\sigma_2, \qquad
\hat{M}^{(t)}(\mu^{-1}) = \sigma_1\hat{M}^{(t)}(\mu)\sigma_1.
\end{equation}
\item \emph{Residue conditions: for $j=1,\dots,K$,}
\begin{align}
\Res_{\nu_j} \hat{M}^{(t)(1)}(z,t,\mu) &= \frac{\ee^{\frac{\ii(\nu_j^2-1)}{\nu_j}\left(\frac{1}{2}z - \frac{4\nu_j^2}{(\nu_j^2+1)^2}t\right)}}{\dot{A}(\nu_j)B(\nu_j)}\hat{M}^{(t)(2)}(z,t,\nu_j), \label{eq:A9}\\
\Res_{\bar{\nu}_j} \hat{M}^{(t)(2)}(z,t,\mu) &= \frac{\ee^{-\frac{\ii(\bar{\nu}_j^2-1)}{\bar{\nu}_j}\left(\frac{1}{2}z - \frac{4\bar{\nu}_j^2}{(\bar{\nu}_j^2+1)^2}t\right)}}{\dot{A}^*(\bar{\nu}_j)B^*(\bar{\nu}_j)}\hat{M}^{(t)(1)}(z,t,\bar{\nu}_j). \label{eq:A10}
\end{align}
\end{enumerate}

\subsection{Formulation of $\mathbf{RH}^{(xt)}$}

Guided by the analytic structure of the eigenfunctions and scattering coefficients, we define the matrix function below:
\begin{equation}\label{eq:A11}
M^{(xt)}(x,t,\mu) = \begin{cases}
\left(\dfrac{\hat{\Phi}_{\infty 1}^{(1)}(x,t,\mu)}{d(\mu)}, \ \hat{\Phi}_{\infty 3}^{(2)}(x,t,\mu)\right), & \mu\in\cC_-\cap\{|\mu\pm\ii|>\epsilon\}, \\[10pt]
\left(\dfrac{\hat{\Phi}_{\infty 2}^{(1)}(x,t,\mu)}{a(\mu)}, \ \hat{\Phi}_{\infty 3}^{(2)}(x,t,\mu)\right)\ee^{\frac{\ii(\mu^2-1)}{4\mu}\nu(0)\sigma_3}, & \mu\in\cC_-\cap\{|\mu\pm\ii|<\epsilon\}, \\[10pt]
\left(\dfrac{\hat{\Phi}_{\infty 2}^{(1)}(x,t,\mu)}{a(\mu)}, \ \hat{\Phi}_{\infty 3}^{(2)}(x,t,\mu)\right), & \mu\in\DD_+\cap\{|\mu\pm\ii|>\epsilon\}, \\[10pt]
\left(\dfrac{\hat{\Phi}_{\infty 1}^{(1)}(x,t,\mu)}{d(\mu)}, \ \hat{\Phi}_{\infty 3}^{(2)}(x,t,\mu)\right)\ee^{\frac{\ii(\mu^2-1)}{4\mu}\nu(0)\sigma_3}, & \mu\in\DD_+\cap\{|\mu\pm\ii|<\epsilon\}, \\[10pt]
\left(\hat{\Phi}_{\infty 3}^{(1)}(x,t,\mu), \ \dfrac{\hat{\Phi}_{\infty 1}^{(2)}(x,t,\mu)}{d^*(\mu)}\right), & \mu\in\cC_+\cap\{|\mu\pm\ii|>\epsilon\}, \\[10pt]
\left(\hat{\Phi}_{\infty 3}^{(1)}(x,t,\mu), \ \dfrac{\hat{\Phi}_{\infty 2}^{(2)}(x,t,\mu)}{a^*(\mu)}\right)\ee^{\frac{\ii(\mu^2-1)}{4\mu}\nu(0)\sigma_3}, & \mu\in\cC_+\cap\{|\mu\pm\ii|<\epsilon\}, \\[10pt]
\left(\hat{\Phi}_{\infty 3}^{(1)}(x,t,\mu), \ \dfrac{\hat{\Phi}_{\infty 2}^{(2)}(x,t,\mu)}{a^*(\mu)}\right), & \mu\in\DD_-\cap\{|\mu\pm\ii|>\epsilon\}, \\[10pt]
\left(\hat{\Phi}_{\infty 3}^{(1)}(x,t,\mu), \ \dfrac{\hat{\Phi}_{\infty 1}^{(2)}(x,t,\mu)}{d^*(\mu)}\right)\ee^{\frac{\ii(\mu^2-1)}{4\mu}\nu(0)\sigma_3}, & \mu\in\DD_-\cap\{|\mu\pm\ii|<\epsilon\}.
\end{cases}
\end{equation}

Once again, by following the procedure for $\tilde{\omega}(0, t) \le 0$ and passing to the spatial coordinate $y(x, t) = \int_0^x \tilde{\rho}(s, t)\,\mathrm{d}s - \int_0^t \tilde{\rho}(0, r)\tilde{\omega}(0, r)\,\mathrm{d}r$, we establish that $\hat{M}^{(xt)}(y, t, \mu)$ solves the RH problem detailed below:

\medskip
\noindent\textbf{The RH problem for $\hat{M}^{(xt)}(y,t,\mu)$ ($\mathbf{RH}^{(xt)}$):} Given $a(\mu)$, $b(\mu)$ for $\mu\in\CC^+$, $A(\mu)$, $B(\mu)$ for $\mu\in\CC\setminus\{\pm 1,\pm\ii\}$, and the sets of simple zeros $\{\kappa_j\}_{j=1}^J \subset \cC_-\cap\{|\mu+\ii|>\epsilon\}$ (zeros of $d(\mu)$) and $\{\mu_j\}_{j=1}^N \subset \CC^+$ with $|\mu_j|=1$ (zeros of $a(\mu)$), find a $2\times 2$ meromorphic matrix $\hat{M}^{(xt)}(y,t,\mu)$ that satisfies the following conditions:
\begin{enumerate}
\item \emph{Jump relation across $\check{\Sigma}$ depicted in Figure~\ref{fig:contour_app}:}
\begin{subequations}\label{eq:A12}
\begin{equation}\label{eq:A12a}
\hat{M}_-^{(xt)}(y,t,\mu) = \hat{M}_+^{(xt)}(y,t,\mu)\hat{J}^{(xt)}(y,t,\mu), \qquad \mu\in\check{\Sigma},
\end{equation}
where
\begin{equation}\label{eq:A12b}
\hat{J}^{(xt)}(y,t,\mu) = \ee^{-\hat{\tilde{p}}(y,t,\mu)\sigma_3}J_0^{(xt)}(\mu)\ee^{\hat{\tilde{p}}(y,t,\mu)\sigma_3}
\end{equation}
with $\hat{\tilde{p}}(y,t,\mu) = \frac{\ii(\mu^2-1)}{2\mu}\left(\frac{1}{2}y - \frac{4\mu^2}{(\mu^2+1)^2}t\right)$,
\begin{equation}\label{eq:A12c}
J_0^{(xt)}(\mu) = \begin{cases}
\begin{pmatrix} 1 & \dfrac{aB-bA}{d^*} \\[8pt] -\dfrac{a^*B^*-b^*A^*}{d} & \dfrac{1}{dd^*} \end{pmatrix}, & \mu\in\RR\setminus\bigl(\{|\mu-1|\le\sqrt{2}\}\triangle\{|\mu+1|\le\sqrt{2}\}\bigr), \\[14pt]
\begin{pmatrix} 1 - r(\mu)r^*(\mu) & r(\mu) \\ -r^*(\mu) & 1 \end{pmatrix}, & \mu\in\RR\cap\bigl(\{|\mu-1|<\sqrt{2}\}\triangle\{|\mu+1|<\sqrt{2}\}\bigr), \\[12pt]
\begin{pmatrix} 1 & 0 \\ -\dfrac{B^*}{ad} & 1 \end{pmatrix}, & \mu\in\CC^+\cap\{|\mu-\ii|>\epsilon\}\cap\bigl(\{|\mu-1|=\sqrt{2}\}\cup\{|\mu+1|=\sqrt{2}\}\bigr), \\[12pt]
\begin{pmatrix} 1 & \dfrac{B}{a^*d^*} \\ 0 & 1 \end{pmatrix}, & \mu\in\CC^-\cap\{|\mu+\ii|>\epsilon\}\cap\bigl(\{|\mu-1|=\sqrt{2}\}\cup\{|\mu+1|=\sqrt{2}\}\bigr), \\[12pt]
\begin{pmatrix} 1 & 0 \\ -\dfrac{B^*}{ad}\ee^{\frac{\ii(\mu^2-1)}{2\mu}\nu(0)} & 1 \end{pmatrix}, & \mu\in\CC^+\cap\{|\mu-\ii|<\epsilon\}\cap\bigl(\{|\mu-1|=\sqrt{2}\}\cup\{|\mu+1|=\sqrt{2}\}\bigr),
\end{cases}
\end{equation}
\begin{equation}\label{eq:A12d}
J_0^{(xt)}(\mu) = \begin{cases}
\begin{pmatrix} 1 & \dfrac{B}{a^*d^*}\ee^{-\frac{\ii(\mu^2-1)}{2\mu}\nu(0)} \\ 0 & 1 \end{pmatrix}, & \mu\in\CC^-\cap\{|\mu+\ii|<\epsilon\}\cap\bigl(\{|\mu-1|=\sqrt{2}\}\cup\{|\mu+1|=\sqrt{2}\}\bigr), \\[12pt]
\begin{pmatrix} 1 & 0 \\ -\dfrac{B^*}{ad} & 1 \end{pmatrix}\ee^{\frac{\ii(\mu^2-1)}{4\mu}\nu(0)\sigma_3}, & \mu\in\cC_-\cap\{|\mu-\ii|=\epsilon\}, \\[12pt]
\ee^{-\frac{\ii(\mu^2-1)}{4\mu}\nu(0)\sigma_3}\begin{pmatrix} 1 & \dfrac{B}{a^*d^*} \\ 0 & 1 \end{pmatrix}, & \mu\in\cC_+\cap\{|\mu+\ii|=\epsilon\}, \\[12pt]
\ee^{-\frac{\ii(\mu^2-1)}{4\mu}\nu(0)\sigma_3}\begin{pmatrix} 1 & 0 \\ -\dfrac{B^*}{ad} & 1 \end{pmatrix}, & \mu\in\DD_+\cap\{|\mu-\ii|=\epsilon\}, \\[12pt]
\begin{pmatrix} 1 & \dfrac{B}{a^*d^*} \\ 0 & 1 \end{pmatrix}\ee^{\frac{\ii(\mu^2-1)}{4\mu}\nu(0)\sigma_3}, & \mu\in\DD_-\cap\{|\mu+\ii|=\epsilon\},
\end{cases}
\end{equation}
\end{subequations}
and $r(\mu) := \frac{b(\mu)}{a^*(\mu)}$.
\item \emph{Behavior at $\infty$:}
\begin{equation}\label{eq:A13}
\hat{M}^{(xt)}(y,t,\mu) = I + O\left(\frac{1}{\mu}\right), \qquad \mu\to\infty.
\end{equation}
\item \emph{Behavior at $\pm 1$:}
\begin{equation}\label{eq:A14}
\hat{M}^{(xt)}(y,t,\mu) = \begin{cases}
\dfrac{\ii\hat{\alpha}_+(y,t)}{2(\mu-1)}\begin{pmatrix} -c & 1 \\ -c & 1 \end{pmatrix} + O(1), & \mu\to 1,\ \im\mu > 0, \\[10pt]
-\dfrac{\ii\hat{\alpha}_+(y,t)}{2(\mu+1)}\begin{pmatrix} c & 1 \\ -c & -1 \end{pmatrix} + O(1), & \mu\to -1,\ \im\mu > 0,
\end{cases}
\end{equation}
with some $\hat{\alpha}_+(y,t)\in\RR$ and
\begin{equation}\label{eq:A15}
c := \begin{cases}
0, & \text{if }\gamma\neq 0\text{ (generic case)}, \\[6pt]
\dfrac{b_1+a_1}{a_1}, & \text{if }\gamma = 0,
\end{cases}
\end{equation}
where $a_1 = a(1)$, $b_1 = b(1)$, and $\gamma := -2\ii\lim_{\mu\to 1}(\mu-1)a(\mu)$.
\item \emph{Symmetry properties:}
\begin{equation}\label{eq:A16}
\hat{M}^{(xt)}(\bar{\mu}) = \sigma_1\overline{\hat{M}^{(xt)}(\mu)}\sigma_1, \qquad
\hat{M}^{(xt)}(-\mu) = \sigma_2\hat{M}^{(xt)}(\mu)\sigma_2, \qquad
\hat{M}^{(xt)}(\mu^{-1}) = \sigma_1\hat{M}^{(xt)}(\mu)\sigma_1.
\end{equation}
\item \emph{Residue properties:}
\begin{align}
\Res_{\mu_j} \hat{M}^{(xt)(1)}(y,t,\mu) &= \frac{\ee^{2\hat{\tilde{p}}(y,t,\mu_j)}}{\dot{a}(\mu_j)b(\mu_j)}\hat{M}^{(xt)(2)}(y,t,\mu_j), \label{eq:A17}\\
\Res_{\kappa_j} \hat{M}^{(xt)(1)}(y,t,\mu) &= \frac{B^*(\kappa_j)\ee^{2\hat{\tilde{p}}(y,t,\kappa_j)}}{\dot{d}(\kappa_j)a(\kappa_j)}\hat{M}^{(xt)(2)}(y,t,\kappa_j), \label{eq:A18}\\
\Res_{\bar{\mu}_j} \hat{M}^{(xt)(2)}(y,t,\mu) &= \frac{\ee^{-2\hat{\tilde{p}}(y,t,\bar{\mu}_j)}}{\dot{a}^*(\bar{\mu}_j)b^*(\bar{\mu}_j)}\hat{M}^{(xt)(1)}(y,t,\bar{\mu}_j), \label{eq:A19}\\
\Res_{\bar{\kappa}_j} \hat{M}^{(xt)(2)}(y,t,\mu) &= \frac{B(\bar{\kappa}_j)\ee^{-2\hat{\tilde{p}}(y,t,\bar{\kappa}_j)}}{\dot{d}^*(\bar{\kappa}_j)a^*(\bar{\kappa}_j)}\hat{M}^{(xt)(1)}(y,t,\bar{\kappa}_j). \label{eq:A20}
\end{align}
\end{enumerate}

\begin{proposition}
Consider a solution $(\tilde{u}(x, t), \tilde{v}(x, t))$ of the 2mCH system on the region $x \in (0, \infty),\, t \in (0, T)$ satisfying $\tilde{\omega}(0, t) \ge 0$. From the initial state $\{\tilde{u}(x, 0), \tilde{v}(x, 0)\}$ and the boundary functions $\{\partial_x^j \tilde{u}(0, t), \partial_x^j \tilde{v}(0, t)\}_{j=0}^2$, the corresponding spectral functions specify the jump matrices and residue relations of the RH problem~\eqref{eq:A12}--\eqref{eq:A20}. Moreover, $(\tilde{u}(x, t), \tilde{v}(x, t))$ is obtained from the uniquely determined solution of~\eqref{eq:A12}--\eqref{eq:A20} by applying the parametric representations~\eqref{eq:5.19}--\eqref{eq:5.25}, with $\nu(0)$ replaced by~$0$ owing to the inner diagonal rescaling $\exp\!\big(\frac{\mathrm{i}}{4}(\mu - \mu^{-1})\nu(0)\sigma_3\big)$ in~\eqref{eq:A11}.
\end{proposition}


\raggedright

\end{document}